\PassOptionsToPackage{unicode}{hyperref}
\PassOptionsToPackage{hyphens}{url}
\documentclass[11pt,letterpaper]{article}
\usepackage{xcolor}
\usepackage{amsmath,amssymb}
\usepackage{iftex}
\ifPDFTeX
  \usepackage[T1]{fontenc}
  \usepackage[utf8]{inputenc}
  \usepackage{textcomp} 
\else 
  \usepackage{unicode-math} 
  \defaultfontfeatures{Scale=MatchLowercase}
  \defaultfontfeatures[\rmfamily]{Ligatures=TeX,Scale=1}
\fi
\usepackage{lmodern}
\ifPDFTeX\else
\fi
\IfFileExists{upquote.sty}{\usepackage{upquote}}{}
\IfFileExists{microtype.sty}{
  \usepackage[]{microtype}
  \UseMicrotypeSet[protrusion]{basicmath} 
}{}
\makeatletter
\@ifundefined{KOMAClassName}{
  \IfFileExists{parskip.sty}{%
    \usepackage{parskip}
  }{
    \setlength{\parindent}{0pt}
    \setlength{\parskip}{6pt plus 2pt minus 1pt}}
}{
  \KOMAoptions{parskip=half}}
\makeatother
\usepackage{longtable,booktabs,array}
\usepackage{caption}

\usepackage{multirow}
\usepackage{calc} 
\usepackage{etoolbox}
\makeatletter
\patchcmd\longtable{\par}{\if@noskipsec\mbox{}\fi\par}{}{}
\makeatother
\usepackage[margin=1in]{geometry}
\usepackage{needspace}
\usepackage{graphicx}
\makeatletter
\newsavebox\pandoc@box
\newcommand*\pandocbounded[1]{
  \sbox\pandoc@box{#1}%
  \Gscale@div\@tempa{\textheight}{\dimexpr\ht\pandoc@box+\dp\pandoc@box\relax}%
  \Gscale@div\@tempb{\linewidth}{\wd\pandoc@box}%
  \ifdim\@tempb\p@<\@tempa\p@\let\@tempa\@tempb\fi
  \ifdim\@tempa\p@<\p@\scalebox{\@tempa}{\usebox\pandoc@box}%
  \else\usebox{\pandoc@box}%
  \fi%
}
\def\fps@figure{htbp}
\makeatother
\usepackage{bookmark}
\IfFileExists{xurl.sty}{\usepackage{xurl}}{} 
\makeatletter
\@ifundefined{xmpquote}{}{}
\makeatother
\hypersetup{
  hidelinks,
  pdfcreator={LaTeX via pandoc}}

\author{}
\date{}

\begin{document}

\begin{center}{\Large\bfseries A Low-Dimensional Interface for Predictive Pitch Control of Vertical-Axis Wind Turbines\par}\end{center}

\begin{center}\small
Fawei He\textsuperscript{a,*}, William Melek\textsuperscript{a}, Fue-Sang Lien\textsuperscript{a}

\textsuperscript{a} \emph{Mechanical and Mechatronics Engineering, University of Waterloo, 200 University Avenue West, Waterloo, ON N2L 3G1, Canada.}

\textsuperscript{*} Corresponding author: \emph{Email address: hfawei@uwaterloo.ca (Fawei He)}.

\end{center}

\textbf{ABSTRACT:} Above-rated power regulation of vertical-axis wind turbines (VAWTs) requires complete azimuth-dependent pitch trajectories, making direct predictive control of the trajectory high dimensional. This study develops a low-dimensional trajectory library interface in which a scalar wind speed input continuously adjusts the azimuth-dependent pitch command through a preoptimized trajectory library. Predicted future normalized power deviation is converted into a scalar adjustment to this input, allowing future information to modify pitch action while the complete azimuth-dependent structure remains encoded offline. A recurrent sequence model is developed using one rotor period of history and control-relevant inflow, power, and compensation states. For the three-bladed rotor, the recurrence of equivalent aerodynamic configurations at 120\ensuremath{^\circ} defines a limiting prediction horizon, while the 60\ensuremath{^\circ} midpoint defines the upper boundary of the effective prediction window. Within this window, prediction horizon and predictive compensation strength exhibit a complementary relationship, with longer prediction horizons requiring weaker predictive compensation. Properly matched predictive compensation advances trajectory adjustment and reduces delayed, concentrated feedback corrections. Across 50 independent 600 s turbulent wind realizations spanning instantaneous inflow velocities of approximately 13--29 m/s, power standard deviation decreases by 20.5\%, while the fractions of time above 1.05 and 1.10 rated power decrease by 45\% and 72\%, respectively. Mean power remains near rated and pitch actuator activity also decreases. The proposed interface provides an implementable low-dimensional architecture for introducing predictive information into complete azimuth-dependent pitch control while retaining periodicity and actuator feasibility.


\section*{1. Introduction}

VAWTs feature omnidirectional acceptance of horizontal inflow, reducing reliance on active yaw systems under varying wind directions \hyperref[_Ref14837]{{[}1},\hyperref[_Ref14840]{2{]}}. Their low centers of aerodynamic loading can improve floating stability \hyperref[_Ref14846]{{[}3},\hyperref[_Ref14853]{4{]}}, while H-type rotors use straight blades and relatively simple support structures, reducing manufacturing complexity \hyperref[_Ref14863]{{[}5{]}}. However, realizing these advantages in large grid-connected applications requires VAWTs to progress beyond small-scale or low-power operation \hyperref[_Ref14873]{{[}6}--\hyperref[_Ref14882]{8{]}}. This transition expands the control objective from energy capture below rated wind speed to stable power regulation above rated wind speed \hyperref[_Ref14889]{{[}9},\hyperref[_Ref14892]{10{]}}. Under turbulent inflow, rated power regulation (RPR) must maintain rated output while suppressing power fluctuations and transient overloads. This requirement defines the fundamental control problem addressed in this study.

Existing studies have shown that pitch control can directly affect VAWT aerodynamic response and power output by modifying angle-of-attack (AOA) evolution, dynamic stall, and wake interaction \hyperref[_Ref15264]{{[}11},\hyperref[_Ref25263]{12{]}}. Because the effect of pitch control varies with azimuth, preoptimized azimuth-dependent pitch trajectories provide an important route for realizing this control effect. Li et al. \hyperref[_Ref31686]{{[}13{]}} optimized pitch trajectories using a genetic algorithm combined with CFD, while Xu et al. \hyperref[_Ref15307]{{[}14{]}} further constructed optimized trajectories using a reduced-order aerodynamic model and verified their feasibility through a pitch control device and wind tunnel tests. Beyond numerical optimization, outdoor and individual blade pitching experiments have also demonstrated the effects of pitch control on power regulation, flow structure modification, and load fluctuation mitigation \hyperref[_Ref437]{{[}15},\hyperref[_Ref29976]{16{]}}. Under floating operating conditions, pitch control can regulate the AOA and suppress flow separation to reduce blade loads \hyperref[_Ref15320]{{[}17{]}}, and its potential to reduce system-level loads in a multi-megawatt floating VAWT has also been demonstrated \hyperref[_Ref15297]{{[}18{]}}. These studies establish a basis for regulating VAWT power output and aerodynamic loads using pitch control. However, previous studies have mainly focused on aerodynamic performance enhancement, local load reduction, and predefined pitch laws, while closed-loop RPR under above-rated turbulent inflow remains limited. In this context, He et al. \hyperref[_Ref30110]{{[}19{]}} proposed a framework for coordinated variable speed and variable pitch (VSVP) control over the full operating region. The framework organizes preoptimized rated-power pitch trajectories into a trajectory library and adjusts its input using compensation based on power feedback, enabling RPR under unsteady inflow. Because this compensation depends on the current power deviation, trajectory selection changes only after a deviation occurs. This delay limits intervention during rapid turbulence-induced overloads, motivating short horizon prediction within the VSVP framework.

Predictive pitch control has developed a relatively mature technical basis for horizontal-axis wind turbines (HAWTs). Above rated wind speed, HAWTs usually use collective pitch control to regulate aerodynamic power. The representation \emph{C\textsubscript{P}}(\emph{\ensuremath{\lambda}}, \emph{\ensuremath{\beta}}) provides a relatively direct relationship among the operating state, collective pitch angle, and aerodynamic power, where \emph{\ensuremath{\lambda}} is the tip speed ratio (TSR) and \emph{\ensuremath{\beta}} is the collective pitch angle \hyperref[_Ref28118]{{[}20},\hyperref[_Ref28147]{21{]}}. This structure uses a single collective pitch angle as the power regulation variable and has been systematically integrated into standard controllers such as ROSCO \hyperref[_Ref28128]{{[}22{]}}. Within this framework, HAWT predictive pitch control has mainly developed along two routes: LiDAR inflow preview for feedforward collective pitch correction \hyperref[_Ref28160]{{[}23},\hyperref[_Ref28163]{24{]}}, and dynamic-model-based response prediction combined with model predictive control to optimize pitch and other commands \hyperref[_Ref28173]{{[}25},\hyperref[_Ref3956]{26{]}}. These approaches demonstrate that future inflow or response information can provide additional lead time for pitch regulation. For VAWTs, however, an equally direct relationship is difficult to establish because blade aerodynamics evolve with azimuth and are affected by dynamic stall, induced velocity changes, and wake history effects \hyperref[_Ref28183]{{[}27}--\hyperref[_Ref28193]{29{]}}. Applying the HAWT control representation to pitch variables at all azimuthal positions would therefore create a problem of very high dimension, presenting a major obstacle to predictive pitch control for VAWTs.

Compared with HAWTs, predictive control has been applied less extensively to VAWTs, particularly for pitch control. Lao et al. \hyperref[_Ref8558]{{[}30{]}} and Kheshti et al. \hyperref[_Ref8565]{{[}31{]}} used dynamic models to predict rotor responses, with generator torque serving as the control input. These studies focused on the rotor and generator channel and did not address predictive pitch control. In contrast, Kumar et al. \hyperref[_Ref8539]{{[}32{]}} applied predictive repetitive control to update periodic pitch trajectories from one revolution to the next. However, its prediction relies on the repetition of aerodynamic responses between successive revolutions and primarily aims to reduce periodic blade loads while maintaining the mean power in each revolution. Instantaneous power regulation and overload suppression under turbulent inflow are not considered. Therefore, existing VAWT studies have not established a predictive pitch control method that uses future power information over a short horizon to adjust the subsequent azimuth-dependent pitch trajectory within the current revolution without directly predicting or optimizing its high-dimensional trajectory variables. The effective azimuthal prediction range and the coordination between prediction lead and predictive compensation strength also remain unclear.

To address these issues, this study proposes a low-dimensional interface for predictive pitch control within the existing VSVP framework \hyperref[_Ref30110]{{[}19{]}}. As summarized in Fig. 1, a preoptimized rated-power pitch trajectory library encodes the azimuth-dependent pitch distribution, periodic continuity, and pitch rate constraints. A sequence model predicts the future normalized power deviation, which is converted into a scalar adjustment to the library input, thereby linking future power information to complete azimuth-dependent pitch trajectories. The study further identifies the effective azimuthal prediction range, examines the coordination between prediction horizon and predictive compensation ratio, and evaluates closed-loop power regulation and pitch actuator performance across independent turbulent wind realizations.

\par\medskip\noindent\begin{minipage}{\linewidth}
\par\medskip\noindent\makebox[\linewidth][c]{\includegraphics[width=0.90\linewidth,height=0.65\textheight,keepaspectratio]{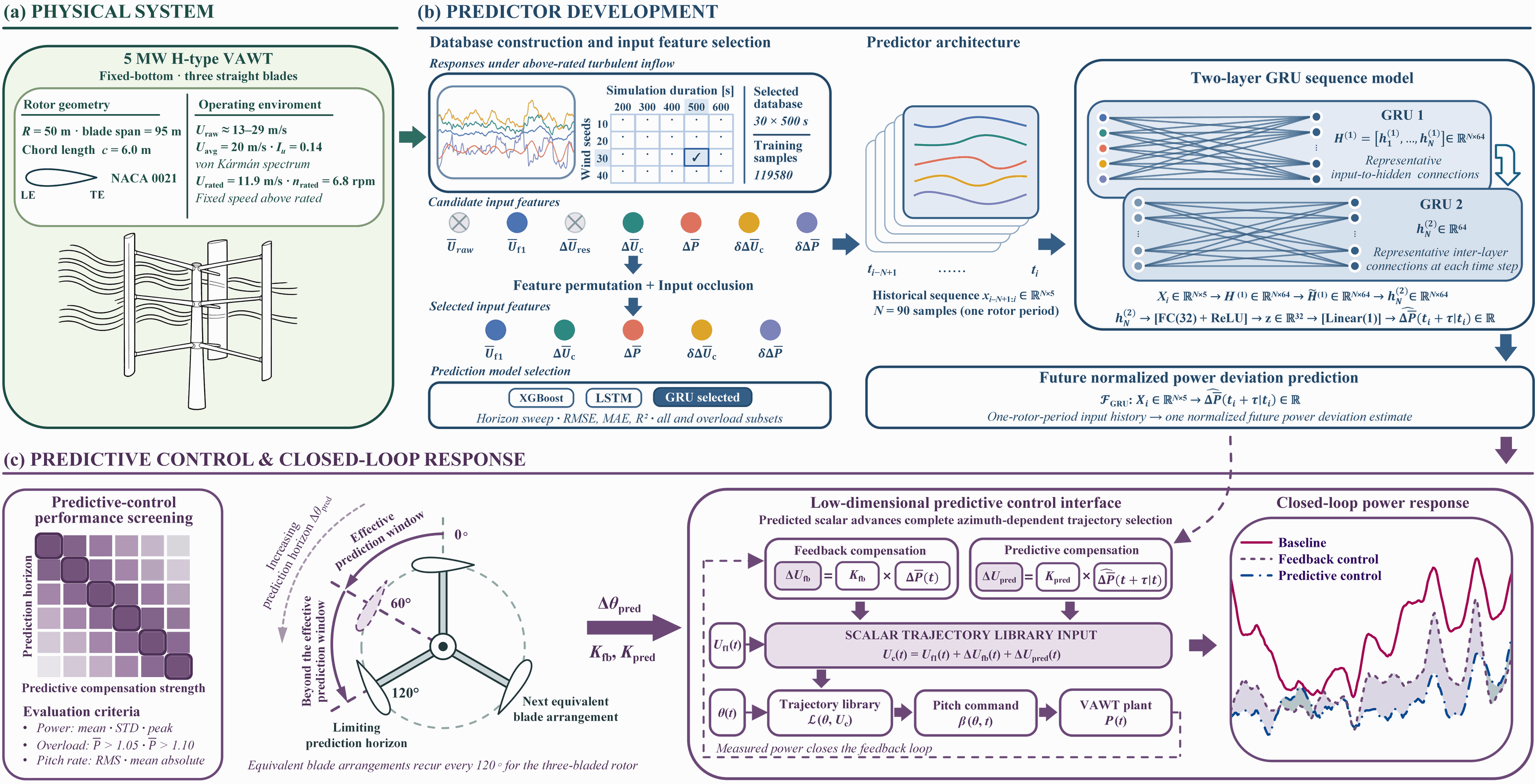}}\par\smallskip

\noindent{\small\textbf{Fig. 1.} Overall framework of the proposed low-dimensional predictive pitch control interface: (a) physical system and operating basis, (b) predictor development, and (c) predictive pitch control and closed-loop evaluation.\par}
\end{minipage}\par\medskip

The remainder of this paper is organized as follows. Section 2 introduces the numerical model of the VAWT, the VSVP control framework, and the preoptimized rated-power pitch trajectory library. Section 3 develops the low-dimensional predictive pitch control interface and determines the prediction model structure and input states. Section 4 analyzes the effective prediction window, the matching between the azimuthal prediction horizon and predictive compensation ratio, the robustness of the selected parameters, and the underlying control mechanism, completing the predictive pitch control screening and closed-loop evaluation. Section 5 summarizes the main conclusions.

\section*{2. Vertical-axis wind turbine system}

\subsection*{2.1. Vertical-axis wind turbine model}

The simulations employ a fixed-bottom 5 MW three-bladed H-type VAWT with a rotor radius of 50 m, a blade span of 95 m, a chord length of 6.0 m, and NACA 0021 blade sections. The tower and blade structural definitions follow the large-scale VAWT configuration used in the preceding studies \hyperref[_Ref4362]{{[}33{]}}. Only the principal geometric and operating parameters required for the present control analysis are retained here.

Aero-servo-elastic simulations are performed using QBlade-CE 2.0.8.1. Aerodynamic loads are evaluated with the lifting-line free vortex wake model (LLFVWM), together with the Incompressible Attached-Flow Gust (IAG) dynamic stall model, lift-drag correction, tower shadow, and wake-history effects. An azimuthal increment of \ensuremath{\Delta}\emph{\ensuremath{\theta}} = 4\ensuremath{^\circ} is used. The rated operating point follows the established trajectory-optimization procedure in Ref. \hyperref[_Ref30110]{{[}19{]}}, giving an optimal variable-pitch TSR of \emph{\ensuremath{\lambda}}\textsubscript{opt,var} = 3.0, a rated wind speed of \emph{U}\textsubscript{rated} = 11.9 m/s, and a rated rotor speed of \emph{n}\textsubscript{rated} = 6.8 rpm.

The aerodynamic model, including its numerical resolution and applicability under both fixed- and variable-pitch operation, has been systematically assessed against two-dimensional Reynolds-averaged Navier--Stokes (2D-RANS) CFD in Ref. \hyperref[_Ref4362]{{[}33{]}}. The comparison shows that the LLFVWM reproduces the overall \emph{C\textsubscript{P}}--\emph{\ensuremath{\lambda}} trend, identifies the same optimal fixed-pitch TSR, and captures the dominant azimuthal variation, principal loading stages, peak locations, and phase characteristics of the torque and blade force responses. Quantitative discrepancies remain in local amplitudes and mean aerodynamic performance, and they become more pronounced under variable-pitch operation because the reduced-order model does not fully resolve viscous dissipation, vortex diffusion, three-dimensional tip effects, or rapid separation and reattachment. Accordingly, the model is used here as a consistent basis for comparative closed-loop control analysis rather than as a high-fidelity prediction of absolute aerodynamic performance.

\subsection*{2.2. Rated-power pitch control}

The control system is derived from the VSVP framework and offline pitch trajectory optimization method established in Ref. \hyperref[_Ref30110]{{[}19{]}}. In the present study, the variable-speed control channel is excluded, and the rotor speed is fixed at \emph{n}\textsubscript{rated} throughout above-rated operation. This configuration isolates lookup table (LUT)-based pitch control and allows differences in the closed-loop response to be attributed to feedback and predictive compensation.

An offline rated-power pitch trajectory library covers steady wind speeds from 12.5 to 35.0 m/s at 0.5 m/s intervals, and each entry is a periodic azimuth-dependent pitch trajectory obtained using the previously established optimization procedure while satisfying the prescribed pitch-rate limit of 10 deg/s. The resulting library defines the mapping \ensuremath{\mathcal{L}}(\emph{\ensuremath{\theta}}(\emph{t}), \emph{U}(\emph{t})) from blade azimuth and a scalar wind-speed input to a complete pitch trajectory. At the 4\ensuremath{^\circ} azimuthal resolution used here, each stored trajectory contains 90 pitch values over one revolution; the library therefore represents this 90-point trajectory through a single scalar input. The scheduled, feedback, and predictive cases use the same library and differ only in the input supplied to it. Fig. 2 is retained to provide the trajectory family required to interpret the subsequent low-dimensional control interface, while detailed trajectory construction and numerical validation are available in Ref. \hyperref[_Ref30110]{{[}19{]}} and Ref. \hyperref[_Ref4362]{{[}33{]}}.

\par\medskip\noindent\begin{minipage}{\linewidth}
\par\medskip\noindent\makebox[\linewidth][c]{\includegraphics[width=0.90\linewidth,height=0.65\textheight,keepaspectratio]{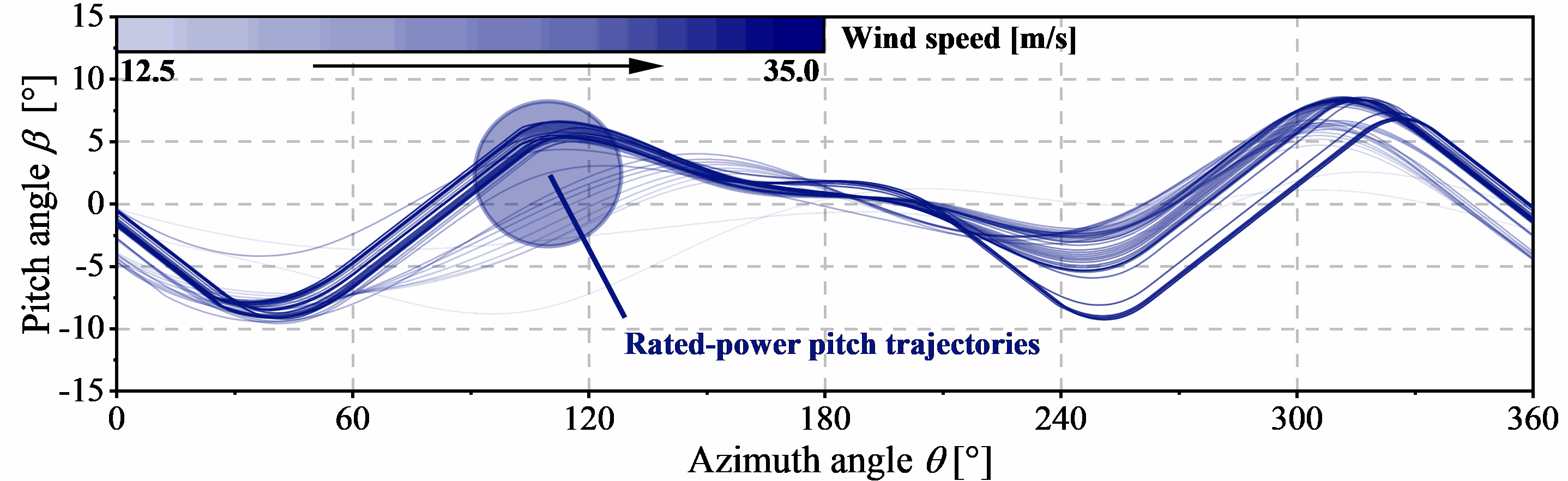}}\par\smallskip

\noindent{\small\textbf{Fig. 2.} Optimized rated-power pitch trajectories at different wind speeds. (Reproduced from He et al. \hyperref[_Ref4362]{{[}33{]}})\par}
\end{minipage}\par\medskip

Online RPR is subsequently formulated as a trajectory selection problem. The filtered wind speed \emph{U}\textsubscript{f1} provides the scheduled library input, while a scalar wind speed compensation term \ensuremath{\Delta}\emph{U}\textsubscript{c}(\emph{t}) shifts this input according to the current control state. The resulting azimuth-dependent pitch trajectory is defined by Eqs. (1) and (2):

\begin{equation}
\beta(t) = \mathcal{L}(\theta(t),{ U}_{\mathrm{c}}(t))
\end{equation}
\begin{equation}
U_{\mathrm{c}}(t) ={ U}_{\mathrm{f1}}(t) + \Delta{}U_{\mathrm{c}}(t)
\end{equation}
where \emph{\ensuremath{\theta}}(\emph{t}) is the blade azimuth, \(\mathcal{L}\) denotes the pitch trajectory library, and \emph{U}\textsubscript{c}(\emph{t}) is the compensated wind speed input. The scheduled case directly uses the filtered wind speed, giving \emph{U}\textsubscript{c}(\emph{t}) = \emph{U}\textsubscript{f1}(\emph{t}).

The feedback case shifts the library input according to the current normalized power deviation. The compensated wind speed input \(U_{\mathrm{c}}^{\mathrm{fb}}\)(\emph{t}) is given by Eqs. (3) and (4):

\begin{equation}
U_{\mathrm{c}}^{\mathrm{fb}}(t) = U_{\mathrm{f1}}(t) + \Delta{}U_{\mathrm{fb}}(t)
\end{equation}
\begin{equation}
\Delta{}U_{\mathrm{fb}}(t) = K_{\mathrm{fb}} \times \Delta\overline{P}(t)
\end{equation}
where \(\Delta\overline{P}(t) = \left( P(t) -{ P}_{\mathrm{rated}} \right)/P_{\mathrm{rated}}\), and \emph{K}\textsubscript{fb} is the feedback compensation gain. This compensation shifts the library input toward a pitch trajectory that counteracts the current power deviation.

Under feedback-only operation, the total compensation gain is \emph{K}\textsubscript{c} = \emph{K}\textsubscript{fb}. \emph{K}\textsubscript{c} is calibrated before database generation and subsequently held constant when predictive compensation is introduced. Fig. 3 compares the power regulation and pitch actuation metrics obtained using different values of \emph{K}\textsubscript{c}. Each metric is averaged over three turbulent wind seeds. Each simulation lasts 600 s, and the first 100 s are removed to exclude the initial transient. The metrics are normalized by their corresponding values at \emph{K}\textsubscript{c} = 0, so the vertical axis represents the relative changes introduced by feedback compensation.

The average power \emph{P}\textsubscript{avg} remains close to the target value over the tested range of \emph{K}\textsubscript{c}, indicating that the compensation gain has limited influence on the mean power level. In contrast, the power standard deviation \emph{P}\textsubscript{STD} and peak power \emph{P}\textsubscript{peak} are more sensitive to \emph{K}\textsubscript{c}. Both metrics decrease as \emph{K}\textsubscript{c} increases from zero and remain relatively low at approximately 120--160 m/s. At higher gains, their partial increase indicates that excessive feedback compensation degrades regulation.

The pitch actuation metrics increase with \emph{K}\textsubscript{c}. Here, \({\dot{\beta}}_{\mathrm{RMS}}\) denotes the root mean square (RMS) of the pitch rate, while \(|\dot{\beta}|_{\mathrm{avg}}\) represents the mean absolute pitch rate. At larger values of \emph{K}\textsubscript{c}, further improvements in power regulation become limited, while both pitch rate metrics continue to increase. Therefore, \emph{K}\textsubscript{c} = 140 m/s is selected because it maintains relatively low power fluctuations and peak power without the rapid increase in actuator demand observed at higher gains. The feedback case is used as the non-predictive baseline for evaluating the additional effect of predictive compensation.

\par\medskip\noindent\begin{minipage}{\linewidth}
\par\medskip\noindent\makebox[\linewidth][c]{\includegraphics[width=0.55\linewidth,height=0.65\textheight,keepaspectratio]{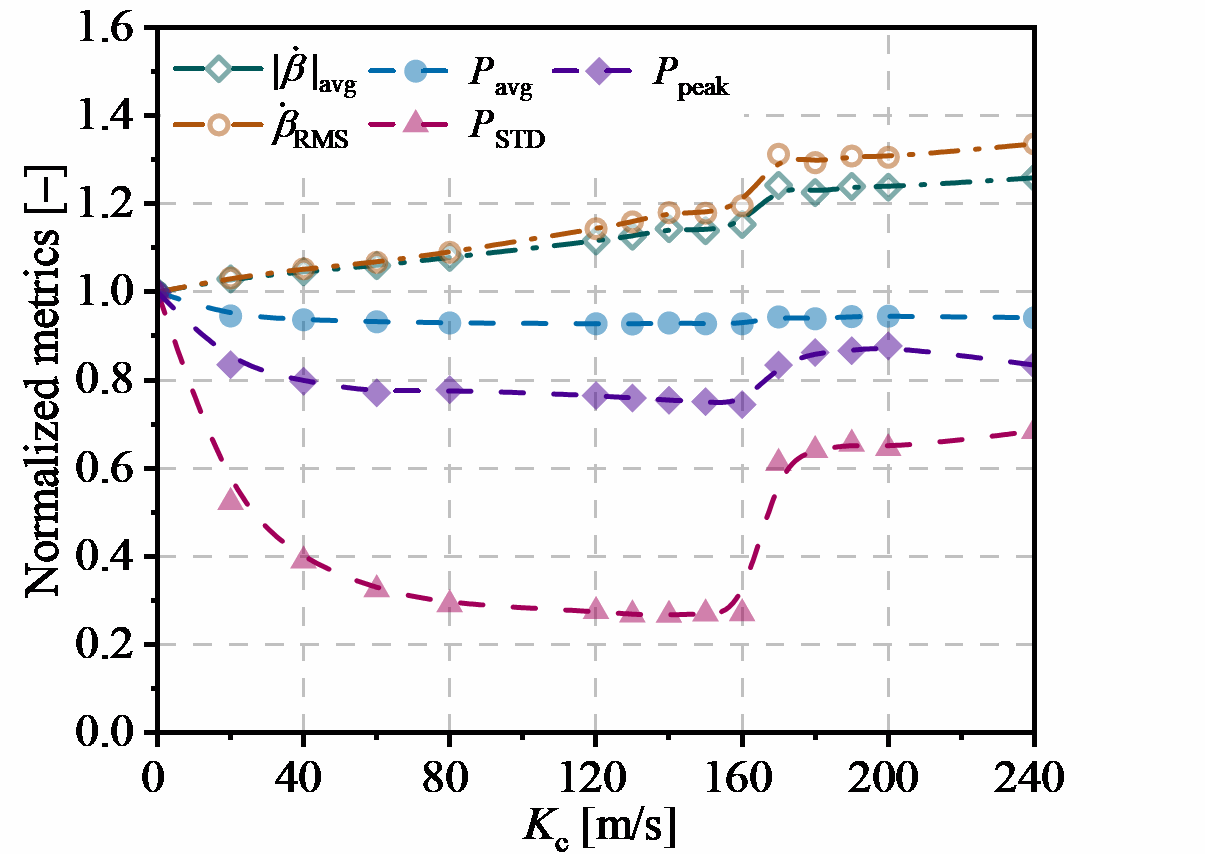}}\par\smallskip

\noindent{\small\textbf{Fig. 3.} Variation of normalized power and pitch rate metrics with the pitch compensation gain \emph{K}\textsubscript{c}.\par}
\end{minipage}\par\medskip

\section*{3. Low-dimensional predictive pitch control interface}

\subsection*{3.1. Low-dimensional interface formulation}

Building on the trajectory library and control formulation in Section 2.2, the scalar library input is used as a one-dimensional coordinate for the family of feasible rated-power pitch trajectories. The predicted future power deviation is converted into a scalar wind speed compensation term that advances trajectory selection. The resulting predictive wind speed input is denoted as \(U_{\mathrm{c}}^{\mathrm{pred}}(t)\) and is given by Eqs. (5)--(7):

\begin{equation}
U_{\mathrm{c}}^{\mathrm{pred}}(t) ={ U}_{\mathrm{f1}}(t) + \Delta{}U_{\mathrm{fb}}(t) + \Delta{}U_{\mathrm{pred}}(t)
\end{equation}
\begin{equation}
\Delta{}U_{\mathrm{pred}}(t) = K_{\mathrm{pred}} \times \widehat{\Delta\overline{P}}(t + \tau | t)
\end{equation}
\begin{equation}
K_{\mathrm{c}} = K_{\mathrm{pred}} +{ K}_{\mathrm{fb}}
\end{equation}
where \(\widehat{\Delta\overline{P}}(t + \tau | t)\) denotes the future normalized power deviation predicted at the current time \emph{t} with the prediction target corresponding to \emph{t} + \emph{\ensuremath{\tau}}. Here, \emph{\ensuremath{\tau}} is the temporal prediction horizon. \emph{K}\textsubscript{c} denotes the total compensation gain. Without predictive pitch control, the whole compensation action is provided by the feedback term, so \emph{K}\textsubscript{c} = \emph{K}\textsubscript{fb}. After predictive compensation is introduced, \emph{K}\textsubscript{c} remains unchanged and is divided between the feedback gain \emph{K}\textsubscript{fb} and predictive compensation gain \emph{K}\textsubscript{pred}.

Eqs. (5)--(7) separate power deviation prediction from pitch trajectory generation. Through the low-dimensional interface, the predictor estimates only the future normalized power deviation, while the preoptimized library maps the scalar compensated input to the complete azimuth-dependent pitch trajectory. The online predictive pitch control problem is therefore reduced to a scalar trajectory selection adjustment, while the high-dimensional azimuthal pitch structure remains encoded in the offline library. A pitch rate saturation block is applied during online execution to keep the final pitch command within the prescribed actuator rate limit of 10 deg/s when the compensated wind speed input changes. The closed-loop architecture is shown in Fig. 4, where the predicted power deviation is converted into a predictive wind speed compensation term and added to the feedback compensation to form the compensated wind speed input.

\par\medskip\noindent\begin{minipage}{\linewidth}
\par\medskip\noindent\makebox[\linewidth][c]{\includegraphics[width=0.90\linewidth,height=0.65\textheight,keepaspectratio]{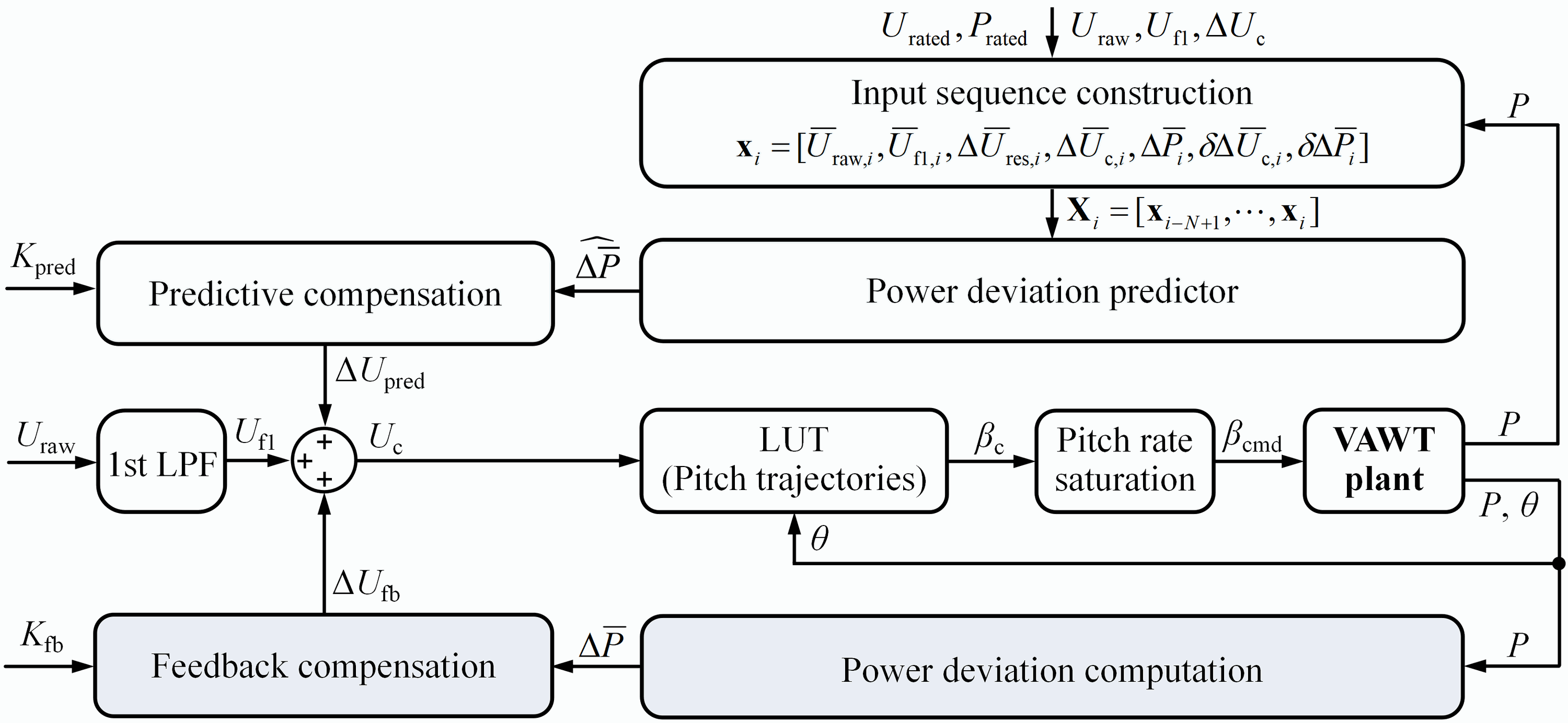}}\par\smallskip

\noindent{\small\textbf{Fig. 4.} Closed-loop architecture of predictive pitch control through the low-dimensional trajectory library interface.\par}
\end{minipage}\par\medskip

\subsection*{3.2. Predictor development}

\subsubsection*{3.2.1. Prediction problem definition}

The prediction module is formulated as a short-term time-series forecasting problem with supervised training. Let \emph{t\textsubscript{i}} denote the current discrete time. The predictor uses the historical input sequence available up to \emph{t\textsubscript{i}} to estimate the future normalized power deviation at \emph{t\textsubscript{i}} + \emph{\ensuremath{\tau}}, as given by Eq. (8):

\begin{equation}
\widehat{\Delta\overline{P}}(t_{i} + \tau |{ t}_{i}) = \mathcal{M}\left( x_{i-N+1:i} \right)
\end{equation}
where \(\mathcal{M}\) denotes the prediction model, \emph{N} is the input history length, and \emph{\ensuremath{\tau}} is the temporal prediction horizon. The historical input sequence is defined as Eq. (9):

\begin{equation}
x_{i-N+1:i} = \left\lbrack x_{i-N+1},{ x}_{i-N+2}, \ldots{}, x_{i} \right\rbrack
\end{equation}
The notation \(t_{i} + \tau |{ t}_{i}\) indicates that the prediction is issued at \emph{t\textsubscript{i}} for the future target \(t_{i} + \tau\).

The candidate input features are selected according to the main sources of power deviation during above-rated operation. The short-term power response of a VAWT is affected by wind speed, wind speed offset, power deviation, and their recent temporal variations. The candidate input vector is therefore defined as Eq. (10):

\begin{equation}
x_{i}=\left[\overline{U}_{\mathrm{raw},i},\ \overline{U}_{\mathrm{f1},i},\ \Delta\overline{U}_{\mathrm{c},i},\ \Delta\overline{U}_{\mathrm{res},i},\ \Delta\overline{P}_{i},\ \delta\Delta\overline{P}_{i},\ \delta\Delta\overline{U}_{\mathrm{c},i}\right],
\end{equation}

where\(\ {\overline{U}}_{\mathrm{raw}}\) and \({\overline{U}}_{\mathrm{f1}}\) are the raw inflow velocity and filtered inflow velocity normalized by the rated wind speed \emph{U}\textsubscript{rated}, respectively. \(\Delta{\overline{U}}_{\mathrm{c}}\) denotes the normalized wind speed compensation term. \(\Delta{\overline{U}}_{\mathrm{res}}\) is the normalized residual between the raw and filtered inflow velocities, calculated from \(U_{\mathrm{raw}} -{ U}_{\mathrm{f1}}\) and normalized by \emph{U}\textsubscript{rated}. This variable represents the short-term inflow variation. \(\Delta\overline{P}\) denotes the normalized power deviation. The first-order differences \(\delta\Delta\overline{P}\) and \(\delta\Delta{\overline{U}}_{\mathrm{c}}\) characterize the recent variation trends of power deviation and wind speed compensation, respectively.

Prediction performance is evaluated using the root mean square error, mean absolute error, and coefficient of determination, denoted as RMSE, MAE, and \emph{R}\textsuperscript{2}, respectively. All-sample error is used as the primary measure of overall prediction performance. Errors are also evaluated over the overload subsets \(\overline{P} > 1.05\) and \(\overline{P} > 1.10\), where \(\overline{P}\) = \emph{P}/\emph{P}\textsubscript{rated}, because these regions are more critical to RPR.

\subsubsection*{3.2.2. Prediction database construction}

The simulations are performed under above-rated turbulent inflow with a turbulence intensity of 0.14 and a von Kármán spectrum. Across the independent turbulent wind realizations, the instantaneous raw inflow velocity spans approximately 13--29 m/s, with a nominal mean wind speed of 20 m/s. The wind speed used for control input and feature construction is sampled at the blade mid-span as the raw inflow velocity \emph{U}\textsubscript{raw} and then low-pass filtered to obtain \emph{U}\textsubscript{f1}. The prediction database therefore covers a broad instantaneous above-rated wind-speed envelope and its temporal evolution. Through multiple wind seeds and simulation records extending to 600 s, the model is exposed to diverse relationships among the evolving inflow, control state, and future power deviation. This coverage supports the reliability of the database-based analysis over the sampled wind speed envelope under the prescribed turbulent inflow condition.

For model comparison, the training datasets comprise 20, 30, or 40 independent wind seeds with original simulation durations of 400, 500, or 600 s, excluding the first 100 s to remove initial transients. The fixed validation and test datasets each contain 5 independent 600 s wind seeds. All three datasets use distinct wind seeds to prevent data leakage, and their input features and prediction targets are standardized using training-set statistics.

\subsubsection*{3.2.3. Prediction model selection}

Long short-term memory (LSTM), gated recurrent unit (GRU), and extreme gradient boosting (XGBoost) are compared to determine whether explicit sequence modeling improves short-term VAWT power deviation prediction and whether the more complex LSTM structure provides an advantage over GRU. The three models represent different assumptions regarding temporal dependence:

\begin{itemize}
\item
  \textbf{LSTM} uses input, forget, and output gates to regulate the storage and release of historical information, making it suitable for sequences with longer temporal dependence.
\item
  \textbf{GRU} uses update and reset gates, providing a simpler recurrent structure for capturing the dominant temporal dependence over a short prediction horizon.
\item
  \textbf{XGBoost} provides a non-recurrent baseline that learns nonlinear mappings from flattened lagged features to the future target.
\end{itemize}

All three models use the same data source, candidate features, one-rotor-period input history, and normalized power deviation target at an azimuthal prediction horizon of 16\ensuremath{^\circ}. The multiple training configurations defined in Section 3.2.2 prevent model selection from depending on a single database size.

The main input forms and training settings are summarized in Table 1. For LSTM and GRU, the input history is provided as a sequence tensor with the dimension {[}\emph{N}\textsubscript{s}, \emph{N}, \emph{N}\textsubscript{f}{]}, where \emph{N}\textsubscript{s}, \emph{N}, and \emph{N}\textsubscript{f} denote the numbers of samples, time steps, and input features, respectively. The two recurrent models use the same network size and training settings so that their comparison mainly reflects the difference in internal state updating. Both models consist of two recurrent layers with 64 hidden units. Dropout regularization with a ratio of 0.2 is applied between the recurrent layers. The final recurrent output is passed through a fully connected layer with 32 neurons and a ReLU activation function, followed by a scalar output layer. The models are trained for 100 epochs using the Adam optimizer and mean squared error loss, with a batch size of 128 and a learning rate of 0.001. A random seed of 42 is fixed to control model initialization, data shuffling, and other stochastic operations. During training, the checkpoint with the lowest validation loss is retained and subsequently evaluated on the independent test set. All prescribed epochs are completed without early stopping.

For XGBoost, the same history and candidate features are reshaped into a two-dimensional matrix with dimensions {[}\emph{N}\textsubscript{s}, \emph{N} \ensuremath{\times} \emph{N}\textsubscript{f}{]}. The model uses 500 trees, a maximum tree depth of 5, a learning rate of 0.03, subsample and column subsampling ratios of 0.8, a minimum child weight of 5, and an L2 regularization coefficient of 1.0. Training uses the squared-error regression objective and histogram-based tree construction, with the random seed fixed at 42. The complete 500-tree model is retained without early stopping and evaluated on the same independent test set as the recurrent models. These settings provide a nonlinear tabular baseline for evaluating the contribution of recurrent sequence modeling.

\textbf{Table 1}\\
Main settings of the candidate prediction models.

{\small\renewcommand{\arraystretch}{1.18}\setlength{\tabcolsep}{4pt}\def\LTcaptype{none} 
\begin{longtable}[]{@{}
  >{\raggedright\arraybackslash}p{(\linewidth - 6\tabcolsep) * \real{0.2500}}
  >{\raggedright\arraybackslash}p{(\linewidth - 6\tabcolsep) * \real{0.2500}}
  >{\raggedright\arraybackslash}p{(\linewidth - 6\tabcolsep) * \real{0.2500}}
  >{\raggedright\arraybackslash}p{(\linewidth - 6\tabcolsep) * \real{0.2500}}@{}}
\toprule\noalign{}

Item
 & 
LSTM
 & 
GRU
 & 
XGBoost
 \\
\midrule
Input form
 & 
Sequence\newline 
({[}\emph{N}\textsubscript{s}, \emph{N}, \emph{N}\textsubscript{f}{]})
 & 
Sequence\newline 
({[}\emph{N}\textsubscript{s}, \emph{N}, \emph{N}\textsubscript{f}{]})
 & 
Flattened lag features\newline 
({[}\emph{N}\textsubscript{s}, \emph{N} \ensuremath{\times} \emph{N}\textsubscript{f}{]})
 \\

Input features
 & 
Same candidates
 & 
Same candidates
 & 
Same candidates
 \\

Target
 & 
Future \(\widehat{\Delta\overline{P}}\) at 16\ensuremath{^\circ} azimuthal prediction horizon
 & 
Future \(\widehat{\Delta\overline{P}}\) at 16\ensuremath{^\circ} azimuthal prediction horizon
 & 
Future \(\widehat{\Delta\overline{P}}\) at 16\ensuremath{^\circ} azimuthal prediction horizon
 \\

Training objective
 & 
MSE loss
 & 
MSE loss
 & 
Squared error
 \\

Sequence length
 & 
Same (\emph{N})
 & 
Same (\emph{N})
 & 
Same (\emph{N}), flattened
 \\

Recurrent layers
 & 
2
 & 
2
 & 
Not applicable
 \\

Hidden units
 & 
64
 & 
64
 & 
Not applicable
 \\

Dropout
 & 
0.2
 & 
0.2
 & 
Not applicable
 \\

Batch size
 & 
128
 & 
128
 & 
Not applicable
 \\

Learning rate
 & 
0.001
 & 
0.001
 & 
0.03
 \\

Main model parameters
 & 
LSTM gates
 & 
GRU gates
 & 
500 trees, depth 5
 \\

Model selection
 & 
Lowest validation loss
 & 
Lowest validation loss
 & 
Fixed configuration
 \\

Random seed
 & 
42
 & 
42
 & 
42
 \\
\bottomrule
\end{longtable}
}

Table A.1 and Fig. A.1 compare LSTM, GRU, and XGBoost across multiple training dataset configurations. LSTM and GRU consistently achieve lower RMSE and MAE than XGBoost, and higher \emph{R}\textsuperscript{2} than XGBoost, indicating that recurrent sequence modeling better represents the temporal evolution of short-term VAWT power deviation. XGBoost shows less sensitivity to database configuration, but its error remains higher, suggesting that flattened lagged features extract the relevant temporal information less effectively.

Between the two recurrent models, GRU gives lower all-sample errors and higher \emph{R}\textsuperscript{2} in most dataset configurations, although its advantage over LSTM is moderate. For example, under the 30 seeds \ensuremath{\times} 500 s configuration, GRU gives an all-sample RMSE of 0.0101, MAE of 0.0076, and \emph{R}\textsuperscript{2} = 0.9531. The corresponding values are 0.0105, 0.0078, and 0.9487 for LSTM and 0.0118, 0.0087, and 0.9354 for XGBoost. The overload-subset results show the same overall trend. Under the 30 seeds \ensuremath{\times} 500 s configuration, the GRU RMSE values are 0.0105 and 0.0136 for \(\overline{P} > 1.05\) and \(\overline{P} > 1.10\), respectively. These values are lower than the XGBoost values of 0.0120 and 0.0158 and slightly lower than the LSTM values of 0.0110 and 0.0138. GRU is therefore selected for the subsequent analyses because recurrent sequence modeling clearly outperforms XGBoost, while GRU generally provides slightly higher accuracy than LSTM with a simpler recurrent structure.

\subsubsection*{3.2.4. Training database size}

To determine an effective database size, the number of training seeds is varied among 10, 20, 30, and 40, while the original simulation duration of each seed is varied from 200 to 600 s. Table A.2 reports the GRU prediction performance under different training database sizes, including the all-sample errors, overload-subset errors, and \emph{R}\textsuperscript{2}. Fig. 5 further maps the all-sample RMSE, the RMSE for \(\overline{P}\) \textgreater{} 1.10, and \emph{R}\textsuperscript{2} over the parameter space defined by seed number and simulation duration.

Table A.2 and Fig. 5 show that small training databases are insufficient for stable short-term power deviation prediction. With 10 seeds \ensuremath{\times} 200 s, the all-sample RMSE is 0.0143, the RMSE for \(\overline{P} > 1.10\) is 0.0203, and \emph{R}\textsuperscript{2} is 0.9050. Increasing both the seed number and simulation duration generally reduces prediction error and increases \emph{R}\textsuperscript{2}, indicating that the model requires sufficient turbulent realizations and response histories.

Prediction performance becomes relatively stable around the 30 seeds \ensuremath{\times} 500 s configuration, which provides 119580 training samples, an all-sample RMSE of 0.0101, an RMSE of 0.0136 for \(\overline{P} > 1.10\), and \emph{R}\textsuperscript{2} = 0.9531. Increasing the database to 40 seeds \ensuremath{\times} 600 s nearly doubles the number of samples to 200240, while reducing the all-sample RMSE only to 0.0095 and increasing \emph{R}\textsuperscript{2} to 0.9580. Therefore, 30 seeds \ensuremath{\times} 500 s is selected for the subsequent analyses because further database expansion provides only limited improvement.

\par\medskip\noindent\begin{minipage}{\linewidth}
\par\medskip\noindent\makebox[\linewidth][c]{\includegraphics[width=0.325\linewidth,height=0.65\textheight,keepaspectratio]{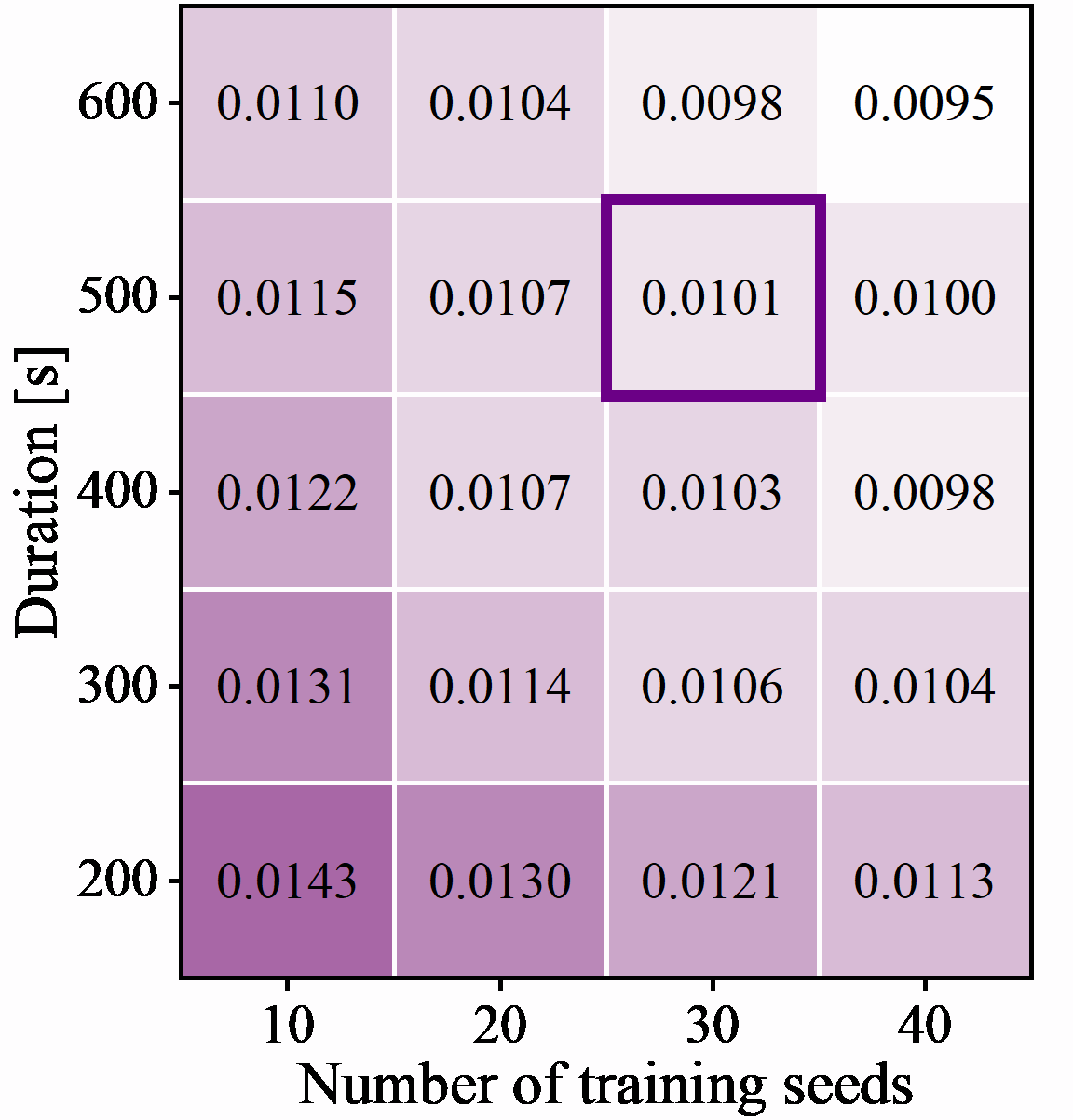}\hfill
\includegraphics[width=0.325\linewidth,height=0.65\textheight,keepaspectratio]{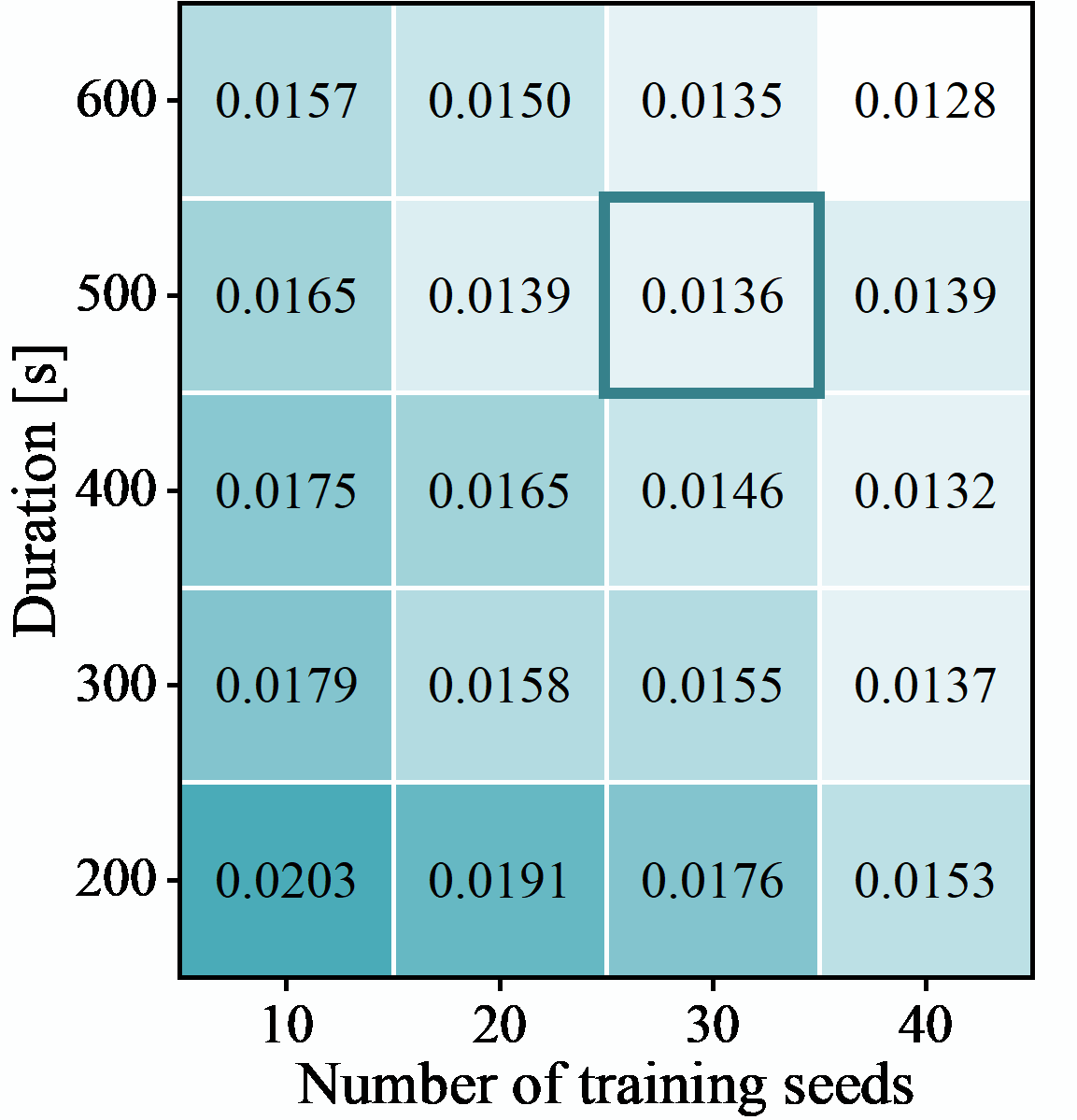}\hfill
\includegraphics[width=0.325\linewidth,height=0.65\textheight,keepaspectratio]{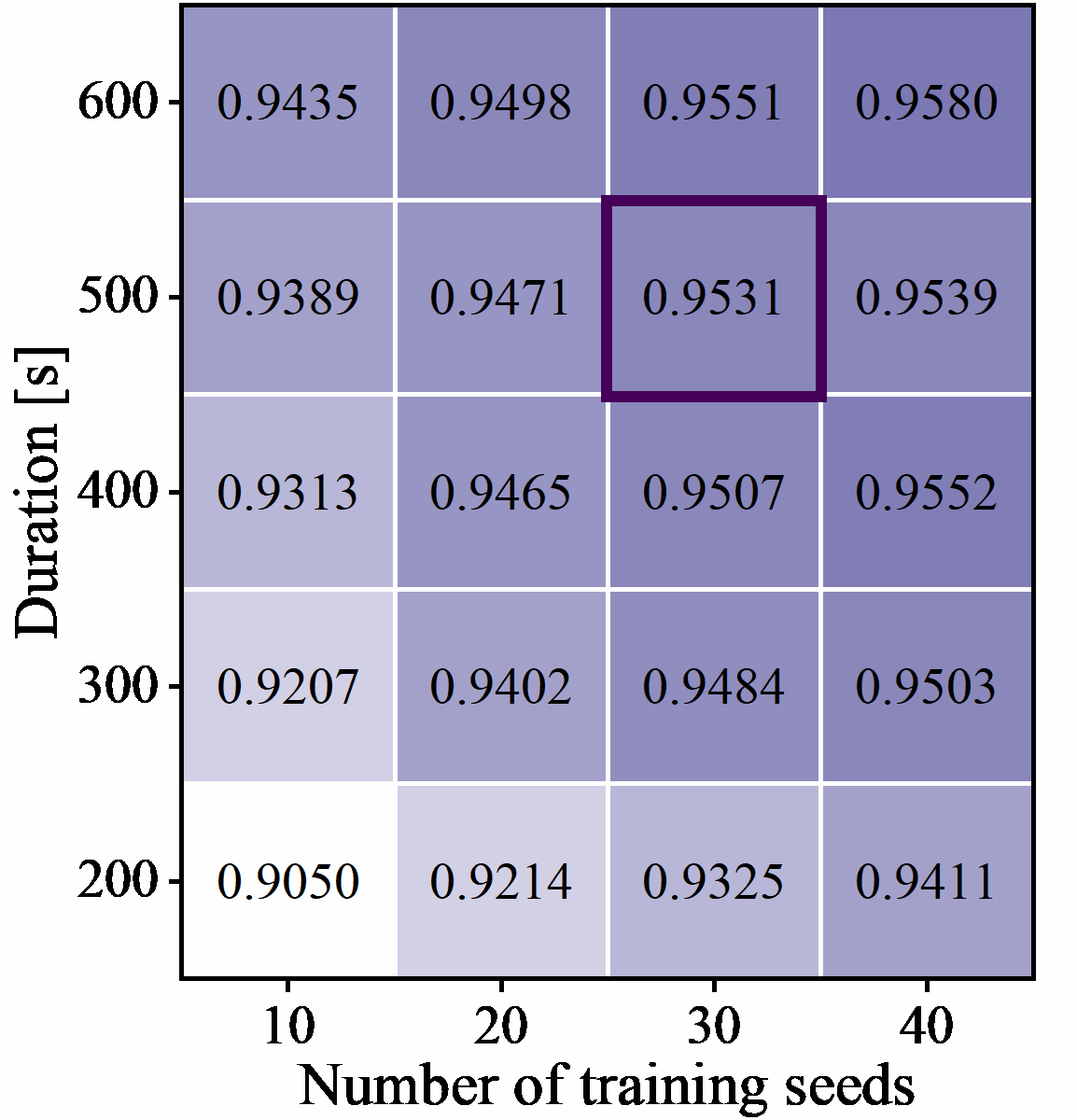}}\par\smallskip

\noindent \makebox[0.325\linewidth][c]{(a)}\hfill\makebox[0.325\linewidth][c]{(b)}\hfill\makebox[0.325\linewidth][c]{(c)}\par

\noindent{\small\textbf{Fig. 5.} Effect of training dataset size on GRU prediction performance. (a) RMSE for all samples, (b) RMSE for \(\overline{P}\) \textgreater{} 1.10, and (c) \emph{R}\textsuperscript{2}.\par}
\end{minipage}\par\medskip

\subsubsection*{3.2.5. Input history length}

For VAWTs, a short input history may not cover the complete azimuthal evolution, whereas an excessively long history may introduce redundant information and increase training cost. The history length is therefore defined in rotor periods and varied from 0.25 to 2.00 periods. The nominal lengths in Table 2 are converted to the nearest integer number of simulation time steps during sample construction.

When the history is shorter than one rotor period, prediction accuracy is clearly limited. At 0.25 rotor periods, the all-sample RMSE is 0.0131 and \emph{R}\textsuperscript{2} is 0.9212. Increasing the history to 0.50 and 0.75 periods reduces the RMSE to 0.0123 and 0.0120 and increases \emph{R}\textsuperscript{2} to 0.9297 and 0.9336, respectively. These results remain weaker than those obtained with a complete rotor period. At one rotor period, the all-sample RMSE decreases to 0.0101, the MAE decreases to 0.0076, and \emph{R}\textsuperscript{2} increases to 0.9531. The RMSE values for \(\overline{P}\) \textgreater{} 1.05 and \(\overline{P}\) \textgreater{} 1.10 also decrease to 0.0105 and 0.0136, respectively. This improvement indicates that one rotor period captures the principal azimuth-dependent power response. Further increasing the history length provides limited and inconsistent improvement. At 1.25 rotor periods, the all-sample RMSE decreases slightly to 0.0099 and \emph{R}\textsuperscript{2} increases to 0.9541, while the RMSE for \(\overline{P}\) \textgreater{} 1.10 does not improve. At 1.50--2.00 rotor periods, the all-sample metrics no longer improve consistently, and the overload subset errors increase.

One rotor period is therefore selected because it captures a complete azimuthal cycle, provides stable performance for both the full dataset and overload subsets, and avoids the redundancy introduced by longer histories.

\Needspace{0.35\textheight}\textbf{Table 2\\
}Prediction performance of the GRU model under different input history lengths.

{\small\renewcommand{\arraystretch}{1.18}\setlength{\tabcolsep}{4pt}\def\LTcaptype{none} 
\begin{longtable}[]{@{}
  >{\raggedright\arraybackslash}p{(\linewidth - 10\tabcolsep) * \real{0.1666667}}
  >{\raggedright\arraybackslash}p{(\linewidth - 10\tabcolsep) * \real{0.1666667}}
  >{\raggedright\arraybackslash}p{(\linewidth - 10\tabcolsep) * \real{0.1666667}}
  >{\raggedright\arraybackslash}p{(\linewidth - 10\tabcolsep) * \real{0.1666667}}
  >{\raggedright\arraybackslash}p{(\linewidth - 10\tabcolsep) * \real{0.1666667}}
  >{\raggedright\arraybackslash}p{(\linewidth - 10\tabcolsep) * \real{0.1666667}}@{}}
\toprule\noalign{}
\endhead
\bottomrule\noalign{}
\endlastfoot
Rotor period & All samples\newline RMSE & \(\overline{P}>1.05\)\newline RMSE & \(\overline{P}>1.10\)\newline RMSE & MAE & \(R^2\) \\

\midrule
0.25 & 0.0131 & 0.0135 & 0.0172 & 0.0096 & 0.9212 \\
0.50 & 0.0123 & 0.0126 & 0.0165 & 0.0091 & 0.9297 \\
0.75 & 0.0120 & 0.0125 & 0.0159 & 0.0089 & 0.9336 \\
1.00 & 0.0101 & 0.0105 & 0.0136 & 0.0076 & 0.9531 \\
1.25 & 0.0099 & 0.0102 & 0.0137 & 0.0074 & 0.9541 \\
1.50 & 0.0100 & 0.0105 & 0.0148 & 0.0074 & 0.9530 \\
1.75 & 0.0102 & 0.0113 & 0.0144 & 0.0077 & 0.9503 \\
2.00 & 0.0107 & 0.0112 & 0.0144 & 0.0079 & 0.9454 \\
\end{longtable}
}

\subsubsection*{3.2.6. Input feature assessment}

Feature permutation is first used to evaluate the contribution of each candidate input feature. For the \emph{j}-th feature, its complete history is permuted across test samples while preserving the temporal order within each window. The resulting RMSE increase is defined by Eq. (11):

\begin{equation}
\Delta\mathrm{RMSE}_{j} ={ \mathrm{RMSE}}_{\mathrm{perm},j} -\mathrm{RMSE}_{\mathrm{base}}
\end{equation}
where \(\mathrm{RMSE}_{\mathrm{base}}\) is the prediction error on the original test set and \(\mathrm{RMSE}_{\mathrm{perm},j}\) is the prediction error after permuting the \emph{j}-th feature. Each feature is permuted 20 times to reduce randomness, and its contribution is evaluated for all samples and the two overload subsets.

Fig. 6 shows that permuting \(\Delta\overline{P}\), \(\Delta{\overline{U}}_{\mathrm{c}}\), \(\delta\Delta\overline{P}\), and \(\delta\Delta{\overline{U}}_{\mathrm{c}}\) produces the largest RMSE increases. The current power deviation \(\Delta\overline{P}\) is the dominant feature, followed by the wind speed compensation state \(\Delta{\overline{U}}_{\mathrm{c}}\). Their first-order differences provide additional information on recent response trends. The weaker effects of \({\overline{U}}_{\mathrm{raw}}\), \({\overline{U}}_{\mathrm{f1}}\), and \(\Delta{\overline{U}}_{\mathrm{res}}\) indicate smaller independent contributions. In the overload subsets, \(\Delta\overline{P}\) and \(\Delta{\overline{U}}_{\mathrm{c}}\) remain dominant.

\par\medskip\noindent\begin{minipage}{\linewidth}
\par\medskip\noindent\makebox[\linewidth][c]{\includegraphics[width=0.55\linewidth,height=0.65\textheight,keepaspectratio]{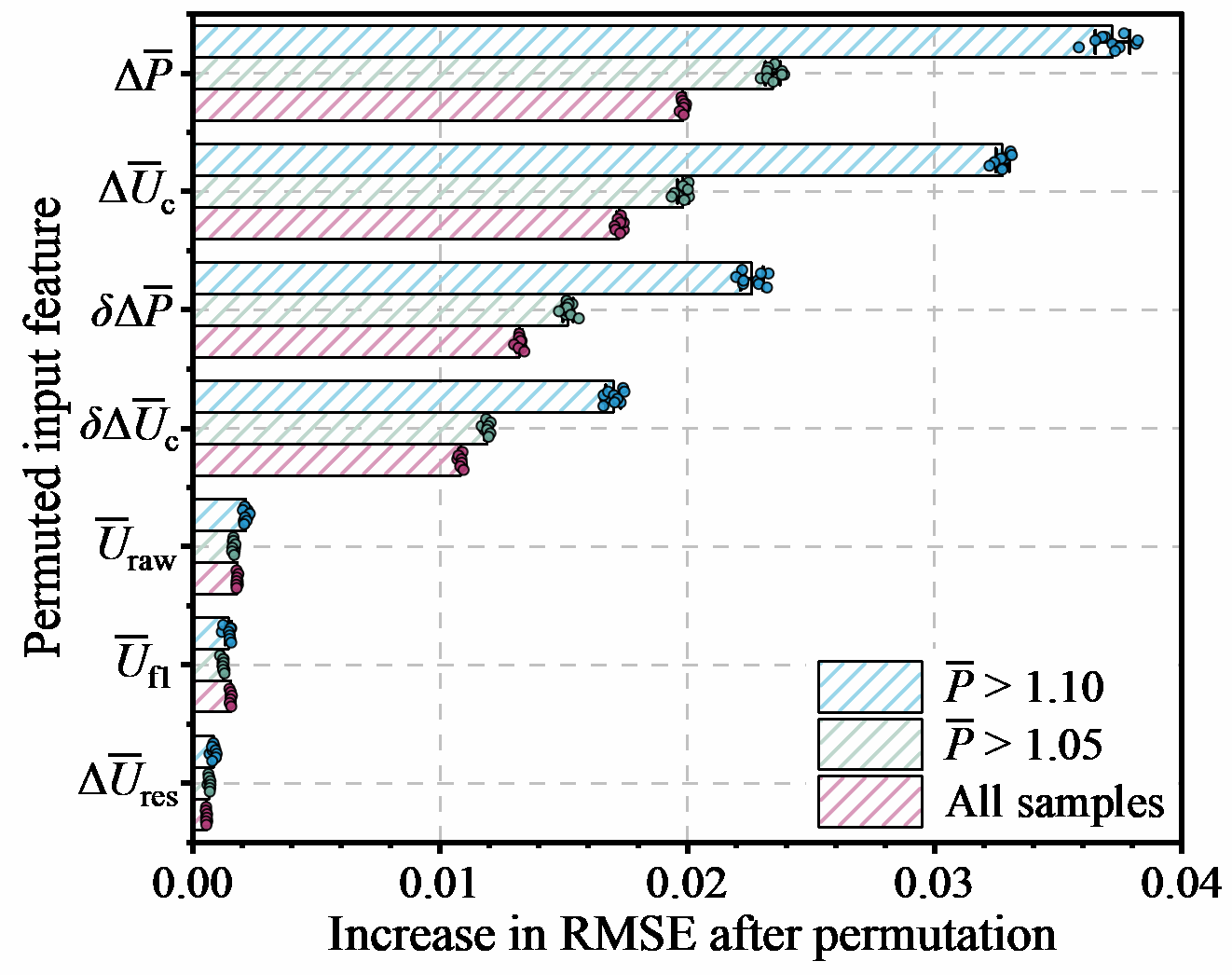}}\par\smallskip

\noindent{\small\textbf{Fig. 6.} Input importance of the GRU predictor from feature permutation. Changes in RMSE are reported for all samples and the subsets \(\overline{P}\) \textgreater{} 1.05, \(\overline{P}\) \textgreater{} 1.10, together with the corresponding change in \emph{R}\textsuperscript{2}.\par}
\end{minipage}\par\medskip

Permutation analysis quantifies the contribution of each input feature to prediction error but does not indicate the direction of its influence on model output. Input occlusion is therefore also applied. For the \emph{j}-th feature, its complete history is replaced by zero in the standardized input space. Because standardization uses the training-set statistics, zero corresponds to the training-set mean. Occlusion therefore removes the historical variation of the selected feature while retaining all other inputs. The resulting prediction shift is defined by Eq. (12):

\begin{equation}
\Delta{\widehat{\Delta\overline{P}}}_{\mathrm{occ},j} ={\widehat{ \Delta\overline{P}}}_{\mathrm{base}} - {\widehat{\Delta\overline{P}}}_{\mathrm{occ},j}
\end{equation}
where\({\widehat{ \Delta\overline{P}}}_{\mathrm{base}}\) is the prediction obtained from the original input, and \({\widehat{\Delta\overline{P}}}_{\mathrm{occ},j}\) is the prediction after occluding the \emph{j}-th input feature.

Fig. 7 shows the distribution of the prediction shift caused by occluding each feature. The horizontal axis denotes the prediction shift. For visualization, the color of each point denotes the standardized value of the occluded feature at the final time step of the input history, as defined by Eq. (13):

\begin{equation}
c_{i,j}=x_{i,j}^{\mathrm{std}}=\frac{x_{i,j}-\mu_{j,\mathrm{train}}}{\sigma_{j,\mathrm{train}}},
\end{equation}

where \(x_{i,j}\) is the current value of the \emph{j}-th feature, and \(\mu_{j,\mathrm{train}}\) and \(\sigma_{j,\mathrm{train}}\) are its mean and STD calculated from the training set. The color therefore links the prediction shift to the current state of the occluded feature.

Occluding \(\Delta\overline{P}\), \(\Delta{\overline{U}}_{\mathrm{c}}\), \(\delta\Delta\overline{P}\), and \(\delta\Delta{\overline{U}}_{\mathrm{c}}\) produces wider prediction shift distributions, confirming their stronger contributions to the GRU output. In contrast, the effects of \({\overline{U}}_{\mathrm{raw}}\), \({\overline{U}}_{\mathrm{f1}}\), and \(\Delta{\overline{U}}_{\mathrm{res}}\) remain concentrated near zero. For \(\Delta\overline{P}\) and \(\Delta{\overline{U}}_{\mathrm{c}}\), larger standardized values are generally associated with positive prediction shifts, and this dependence becomes more concentrated in the overload subsets. Input occlusion characterizes the dependence of the trained predictor on each feature and does not establish an independent causal effect on the aerodynamic response.

\par\medskip\noindent\begin{minipage}{\linewidth}
\par\medskip\noindent\makebox[\linewidth][c]{\includegraphics[width=0.90\linewidth,height=0.65\textheight,keepaspectratio]{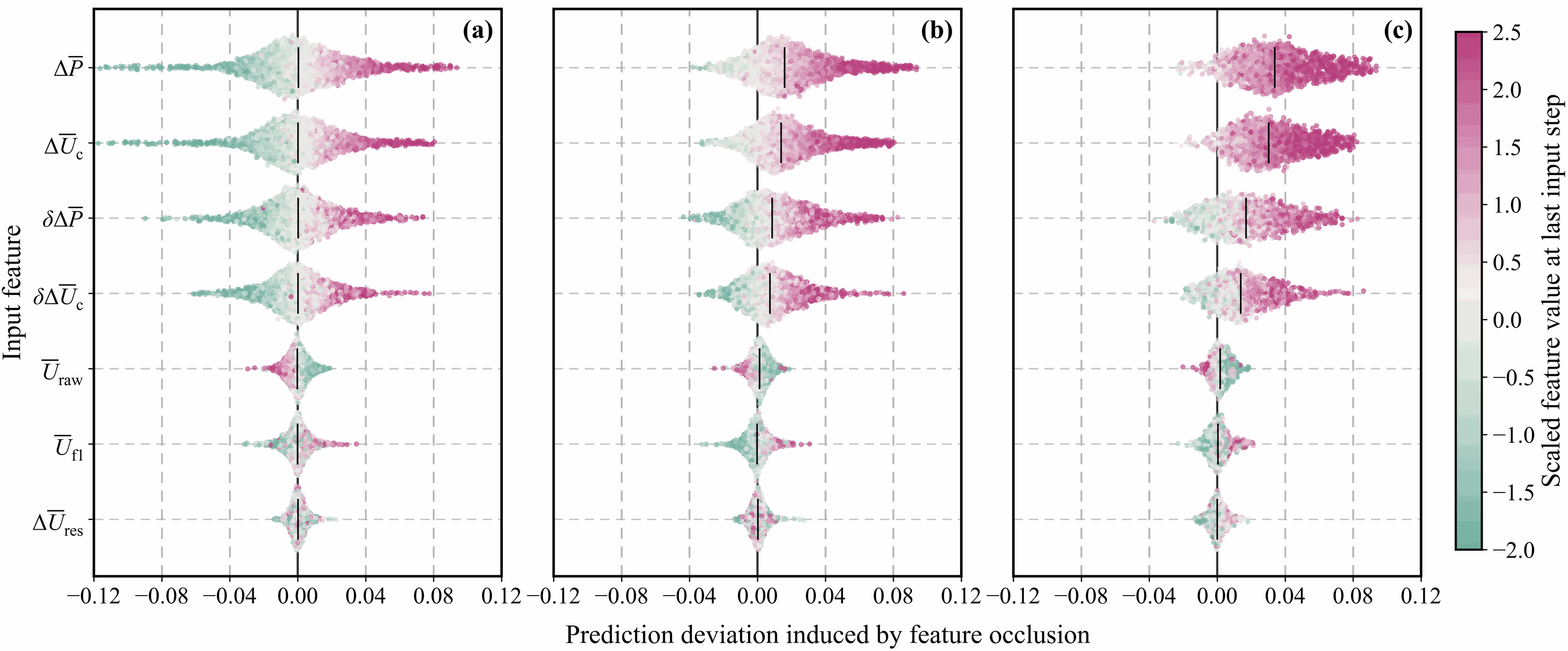}}\par\smallskip

\noindent{\small\textbf{Fig. 7.} Feature contribution of the GRU predictor from input occlusion. (a) All samples, (b) \(\overline{P} > 1.05\), and (c) \(\overline{P} > 1.10\).\par}
\end{minipage}\par\medskip

Based on the feature diagnosis, three nested input sets are constructed. The second set removes \({\overline{U}}_{\mathrm{raw}}\) and \(\Delta{\overline{U}}_{\mathrm{res}}\), which show weaker contributions. The third set further removes \({\overline{U}}_{\mathrm{f1}}\). The full candidate set and the two reduced sets are:

\[
\begin{aligned}
\text{Full set:}\quad & \bigl[{\overline{U}}_{\mathrm{raw}},\,{\overline{U}}_{\mathrm{f1}},\,\Delta{\overline{U}}_{\mathrm{res}},\,\Delta{\overline{U}}_{\mathrm{c}},\,\Delta\overline{P},\,\delta\Delta{\overline{U}}_{\mathrm{c}},\,\delta\Delta\overline{P}\bigr] \\[0.6em]
\text{Second set:}\quad & \bigl[{\overline{U}}_{\mathrm{f1}},\,\Delta{\overline{U}}_{\mathrm{c}},\,\Delta\overline{P},\,\delta\Delta{\overline{U}}_{\mathrm{c}},\,\delta\Delta\overline{P}\bigr] \\[0.6em]
\text{Third set:}\quad & \bigl[\Delta{\overline{U}}_{\mathrm{c}},\,\Delta\overline{P},\,\delta\Delta{\overline{U}}_{\mathrm{c}},\,\delta\Delta\overline{P}\bigr]
\end{aligned}
\]

These sets distinguish the contributions of inflow state, compensation state, and power response state.

Table 3 reports the prediction performance under the three input sets. The full set gives an all-sample RMSE of 0.0101, an MAE of 0.0076, and \emph{R}\textsuperscript{2} = 0.9531. After removing \({\overline{U}}_{\mathrm{raw}}\) and \(\Delta{\overline{U}}_{\mathrm{res}}\), the RMSE becomes 0.0100, the MAE remains 0.0076, and \emph{R}\textsuperscript{2} increases slightly to 0.9533. The overload subset errors also remain nearly unchanged. These two features therefore provide limited independent improvement. Further removing \({\overline{U}}_{\mathrm{f1}}\) increases the all-sample RMSE to 0.0109 and the MAE to 0.0082, decreases \emph{R}\textsuperscript{2} to 0.9452, and increases the overload subset errors. The filtered inflow velocity must therefore be retained because it provides low-frequency inflow information associated with the background state of the compensated library input.

The second input set is adopted for the subsequent analyses. It retains three types of information: \({\overline{U}}_{\mathrm{f1}}\) represents the low-frequency inflow state; \(\Delta{\overline{U}}_{\mathrm{c}}\) and \(\delta\Delta{\overline{U}}_{\mathrm{c}}\) represent the compensation state and its recent variation; and \(\Delta\overline{P}\) and \(\delta\Delta\overline{P}\) represent the current power deviation and its short-term trend.

\Needspace{0.30\textheight}\textbf{Table 3\\
}Effect of input feature selection on GRU prediction performance.

{\small\renewcommand{\arraystretch}{1.18}\setlength{\tabcolsep}{4pt}\def\LTcaptype{none} 
\begin{longtable}[]{@{}
  >{\raggedright\arraybackslash}p{(\linewidth - 10\tabcolsep) * \real{0.3863}}
  >{\raggedright\arraybackslash}p{(\linewidth - 10\tabcolsep) * \real{0.12274}}
  >{\raggedright\arraybackslash}p{(\linewidth - 10\tabcolsep) * \real{0.12274}}
  >{\raggedright\arraybackslash}p{(\linewidth - 10\tabcolsep) * \real{0.12274}}
  >{\raggedright\arraybackslash}p{(\linewidth - 10\tabcolsep) * \real{0.12274}}
  >{\raggedright\arraybackslash}p{(\linewidth - 10\tabcolsep) * \real{0.12274}}@{}}
\toprule\noalign{}
\endhead
\bottomrule\noalign{}
\endlastfoot
Input features & All samples\newline RMSE & \(\overline{P}>1.05\)\newline RMSE & \(\overline{P}>1.10\)\newline RMSE & MAE & \(R^2\) \\

\midrule
\({\overline{U}}_{\mathrm{raw}},\allowbreak\ {\overline{U}}_{\mathrm{f1}},\allowbreak\ \Delta{\overline{U}}_{\mathrm{res}},\allowbreak\ \Delta{\overline{U}}_{\mathrm{c}},\allowbreak\ \Delta\overline{P},\allowbreak\ \delta\Delta{\overline{U}}_{\mathrm{c}},\allowbreak\ \delta\Delta\overline{P}\) & 0.0101 & 0.0105 & 0.0136 & 0.0076 & 0.9531 \\
\({\overline{U}}_{\mathrm{f1}},\allowbreak\ \Delta{\overline{U}}_{\mathrm{c}},\allowbreak\ \Delta\overline{P},\allowbreak\ \delta\Delta{\overline{U}}_{\mathrm{c}},\allowbreak\ \delta\Delta\overline{P}\) & 0.0100 & 0.0106 & 0.0136 & 0.0076 & 0.9533 \\
\(\Delta{\overline{U}}_{\mathrm{c}},\allowbreak\ \Delta\overline{P},\allowbreak\ \delta\Delta{\overline{U}}_{\mathrm{c}},\allowbreak\ \delta\Delta\overline{P}\) & 0.0109 & 0.0114 & 0.0141 & 0.0082 & 0.9452 \\
\end{longtable}
}

\subsection*{3.3. Prediction performance assessment}

The final predictor uses the GRU model, the 30 seeds \ensuremath{\times} 500 s training database, a one-rotor-period history, and the selected input features. Fig. 8 evaluates its performance on the independent test dataset through prediction scatter, residual distributions, and a representative time-series comparison.

Fig. 8(a) shows that the predicted and true power deviations are generally distributed along the 1:1 line. Over all test samples, the RMSE is 0.0100, the MAE is 0.0076, and \emph{R}\textsuperscript{2} = 0.9533. The scatter increases toward larger positive and negative deviations, indicating that rapid transients and local extrema remain the main sources of prediction error. Fig. 8(b) shows that the residuals are centered near zero, with no evident systematic bias. The overload subsets have wider residual distributions, particularly for \(\overline{P} > 1.10\). These larger errors are associated with the smaller number of severe overload samples and the stronger local unsteadiness of rapid power peaks. Fig. 8(c) shows that the GRU predictor follows the main fluctuation trend and provides advance estimates of most peaks and troughs. The predicted and true responses remain broadly aligned in phase, indicating that the one-rotor-period history and 16\ensuremath{^\circ} prediction horizon provide useful information for short-term prediction. Some amplitude errors remain during rapid rising and falling stages.

Overall, the selected GRU provides a reliable short-term power deviation estimate for predictive compensation. Its function is to supply an advance control signal, and complete reconstruction of every instantaneous power peak is not required.

\par\medskip\noindent\begin{minipage}{\linewidth}
\par\medskip\noindent\makebox[\linewidth][c]{\includegraphics[width=0.325\linewidth,height=0.65\textheight,keepaspectratio]{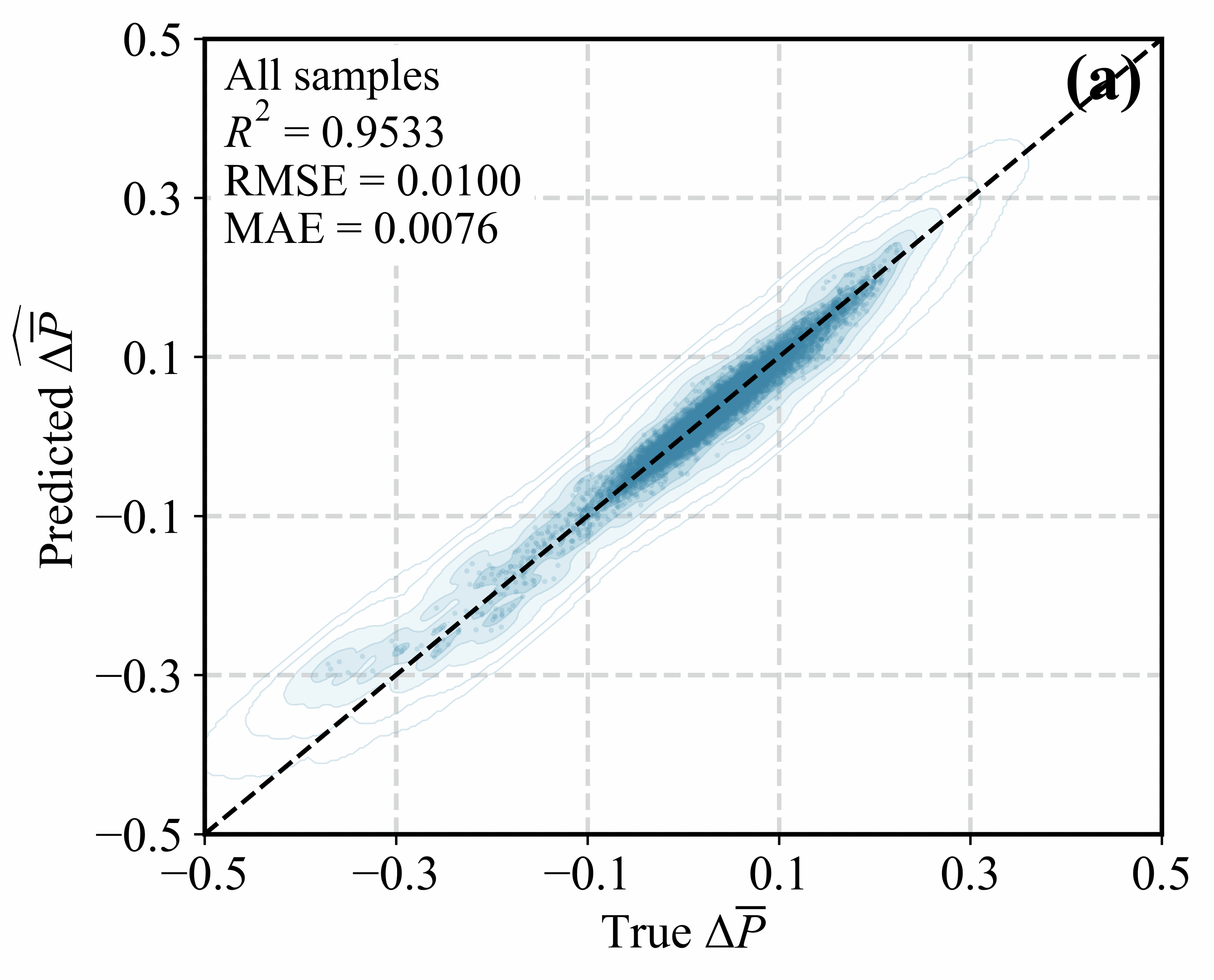}\hfill
\includegraphics[width=0.325\linewidth,height=0.65\textheight,keepaspectratio]{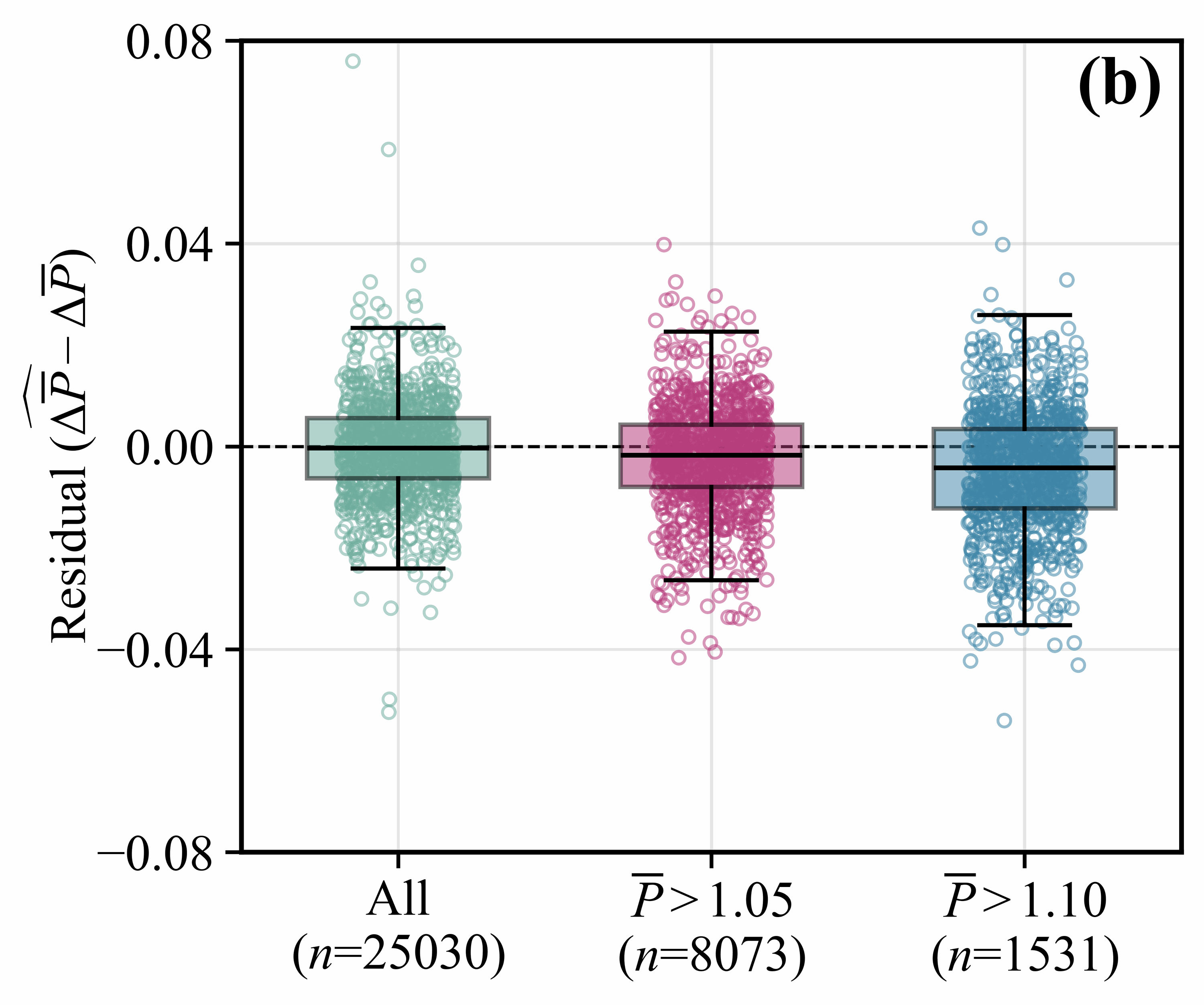}\hfill
\includegraphics[width=0.325\linewidth,height=0.65\textheight,keepaspectratio]{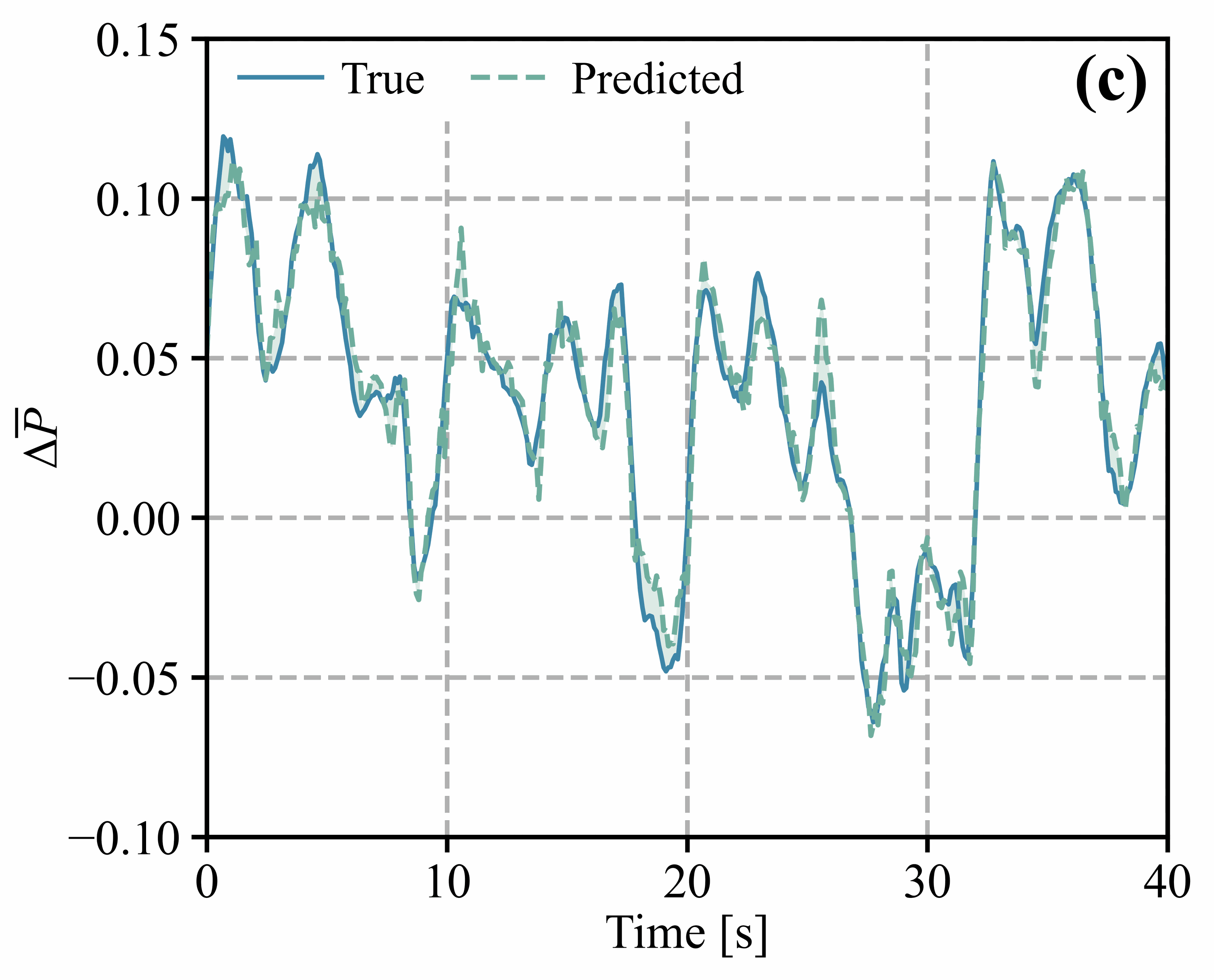}}\par\smallskip

\noindent{\small\textbf{Fig. 8.} GRU prediction performance using the selected input features. (a) Predicted versus true normalized power deviation, (b) residual distributions, and (c) representative time-series comparison.\par}
\end{minipage}\par\medskip

\section*{4. Predictive pitch control evaluation}

\subsection*{4.1. Prediction horizon characterization and predictive control screening}

For the three-bladed rotor considered in this study, adjacent blades are separated by 120\ensuremath{^\circ} in azimuth. After one third of a rotor period, the azimuthal arrangement of the blades repeats under a cyclic permutation of the blade labels. The azimuthal prediction horizon is defined as \ensuremath{\Delta}\emph{\ensuremath{\theta}}\textsubscript{pred} \emph{=} 360\ensuremath{^\circ}\emph{\ensuremath{\tau}}/\emph{T}, which expresses the prediction lead relative to one rotor period. Accordingly, \ensuremath{\Delta}\emph{\ensuremath{\theta}}\textsubscript{pred} \emph{=} 120\ensuremath{^\circ} spans one complete inter-blade phase interval and is taken as the upper bound of the prediction range examined in this study, whereas \ensuremath{\Delta}\emph{\ensuremath{\theta}}\textsubscript{pred} \emph{=} 60\ensuremath{^\circ} is the midpoint between the current and next equivalent blade arrangements. Because the rated-power pitch trajectories vary with the compensated wind speed input, this periodicity applies only to the blade arrangement, while the pitch angles, inflow conditions, and control states continue to evolve and do not repeat exactly. When \ensuremath{\Delta}\emph{\ensuremath{\theta}}\textsubscript{pred} \ensuremath{\leq} 60\ensuremath{^\circ}, the prediction target remains closer in phase to the current blade arrangement, and the recent inflow, power deviation, and compensation states retain a relatively direct relationship with the target. When \ensuremath{\Delta}\emph{\ensuremath{\theta}}\textsubscript{pred} \textgreater{} 60\ensuremath{^\circ}, the target becomes closer in phase to the next equivalent blade arrangement, while its evolution is increasingly affected by intervening wind speed variations, compensation dynamics, and pitch-trajectory adjustments. The rotor periodicity therefore provides two distinct physical scales: 120\ensuremath{^\circ} as the limiting phase-related prediction horizon and 60\ensuremath{^\circ} as a candidate boundary for the effective prediction window.

Table A.3 in Appendix A presents the GRU prediction performance over \ensuremath{\Delta}\emph{\ensuremath{\theta}}\textsubscript{pred} = 0\ensuremath{^\circ}--120\ensuremath{^\circ}. Within \ensuremath{\Delta}\emph{\ensuremath{\theta}}\textsubscript{pred} = 60\ensuremath{^\circ}, all five performance metrics vary systematically and approximately linearly with the prediction horizon, with linear-fit coefficients of determination ranging from 0.969 to 0.992. Beyond 60\ensuremath{^\circ}, the growth rates of the four error metrics decrease to approximately 13\%--18\% of their corresponding values within the first interval, indicating a transition toward a high error plateau. This transition is particularly evident in the overload subsets: the linear-fit coefficients of determination for the RMSE of \(\overline{P} > 1.05\) and \(\overline{P} > 1.10\) decrease from 0.983 and 0.987 over \ensuremath{\Delta}\emph{\ensuremath{\theta}}\textsubscript{pred} = 4\ensuremath{^\circ}--60\ensuremath{^\circ} to 0.345 and 0.384 over \ensuremath{\Delta}\emph{\ensuremath{\theta}}\textsubscript{pred} = 68\ensuremath{^\circ}--120\ensuremath{^\circ}, respectively. Near the 120\ensuremath{^\circ} limit, several metrics exhibit non-monotonic variations, further indicating that prediction performance no longer maintains a stable dependence on the horizon. These results identify two distinct prediction scales. \ensuremath{\Delta}\emph{\ensuremath{\theta}}\textsubscript{pred} = 60\ensuremath{^\circ} marks the transition from the regular prediction regime to the extended prediction range and is therefore taken as the candidate upper boundary of the effective prediction window. \ensuremath{\Delta}\emph{\ensuremath{\theta}}\textsubscript{pred} = 120\ensuremath{^\circ}, corresponding to the next equivalent blade arrangement, is defined as the limiting prediction horizon. The full parameter screening below further evaluates whether the control performance confirms the effective prediction window of \ensuremath{\Delta}\emph{\ensuremath{\theta}}\textsubscript{pred} = 0\ensuremath{^\circ}--60\ensuremath{^\circ}.

To evaluate predictive wind speed compensation, a parameter matrix is constructed using the azimuthal prediction horizon \ensuremath{\Delta}\emph{\ensuremath{\theta}}\textsubscript{pred} and predictive compensation ratio \emph{\ensuremath{\alpha}} = \emph{K}\textsubscript{pred}/\emph{K}\textsubscript{c}. The \ensuremath{\Delta}\emph{\ensuremath{\theta}}\textsubscript{pred} determines how early the predicted power deviation enters the controller, while \emph{\ensuremath{\alpha}} specifies the fraction of the total compensation gain assigned to predictive compensation. The total gain is fixed at \emph{K}\textsubscript{c} = 140 m/s, as determined in Section 2.2, and the remaining fraction is assigned to feedback according to \emph{K}\textsubscript{fb} = (1\ensuremath{-}\emph{\ensuremath{\alpha}})\emph{K}\textsubscript{c}.

Figs. A.2 and A.3 in Appendix A screen the tested prediction horizons over \ensuremath{\Delta}\emph{\ensuremath{\theta}}\textsubscript{pred} = 0\ensuremath{^\circ}--120\ensuremath{^\circ} and the full range of predictive compensation ratios. Within the candidate prediction window of \ensuremath{\Delta}\emph{\ensuremath{\theta}}\textsubscript{pred} = 0\ensuremath{^\circ}--60\ensuremath{^\circ}, continuous parameter regions simultaneously reduce power STD and overload exceedance ratios without increasing pitch actuator demand. As the horizon increases from 40\ensuremath{^\circ} toward 60\ensuremath{^\circ}, the attainable reduction in power STD generally strengthens, and the strongest balanced improvements in power fluctuation and overload mitigation occur around \ensuremath{\Delta}\emph{\ensuremath{\theta}}\textsubscript{pred} = 52\ensuremath{^\circ}--60\ensuremath{^\circ}. Meanwhile, the effective control region shifts toward lower \emph{\ensuremath{\alpha}} and becomes narrower, indicating that a longer prediction lead requires a smaller and more carefully matched predictive compensation ratio. Beyond 60\ensuremath{^\circ}, coordinated improvement does not disappear abruptly. Favorable combinations remain at relatively low \emph{\ensuremath{\alpha}}, but their range becomes progressively restricted and the achievable suppression of power fluctuations generally weakens.

At larger \emph{\ensuremath{\alpha}}, predictions over the longer and less regular horizon account for a dominant share of the compensation, weakening the contribution of current power feedback and causing premature and excessive trajectory adjustment. Some combinations consequently produce substantial apparent reductions in overload exceedance while depressing mean power, increasing power STD, and, in some cases, increasing pitch actuator demand. For example, at \ensuremath{\Delta}\emph{\ensuremath{\theta}}\textsubscript{pred} = 84\ensuremath{^\circ} and \emph{\ensuremath{\alpha}} = 79\%, overload exceedance is completely eliminated, but the mean power decreases to only 70.56\% of rated power (3.53 MW). This reduction reflects excessive power suppression rather than effective RPR. The overall pattern therefore identifies 60\ensuremath{^\circ} as a transition beyond which balanced control improvement becomes increasingly sensitive to \emph{\ensuremath{\alpha}} and is confined to a narrower parameter range. Together with rotor periodicity and the change in prediction regularity, this behavior supports treating 60\ensuremath{^\circ} as the practical upper boundary of the effective prediction window. The subsequent analysis therefore focuses on \ensuremath{\Delta}\emph{\ensuremath{\theta}}\textsubscript{pred} = 0\ensuremath{^\circ}--60\ensuremath{^\circ}.

Fig. 9 further examines the matching between the azimuthal prediction horizon and predictive compensation ratio within \ensuremath{\Delta}\emph{\ensuremath{\theta}}\textsubscript{pred} = 0\ensuremath{^\circ}--60\ensuremath{^\circ}, together with their effects on RPR. Negative values indicate that the corresponding metric is lower than that of the feedback case without predictive compensation. Overall, the effective parameter region shifts toward lower values of \emph{\ensuremath{\alpha}} as \ensuremath{\Delta}\emph{\ensuremath{\theta}}\textsubscript{pred} increases. A short horizon provides limited prediction lead and therefore requires a larger \emph{\ensuremath{\alpha}} to produce sufficient trajectory adjustment before the power deviation develops. As \ensuremath{\Delta}\emph{\ensuremath{\theta}}\textsubscript{pred} increases, the predicted information modifies the compensated wind speed input earlier, and a smaller \emph{\ensuremath{\alpha}} is sufficient to achieve a comparable control effect. The azimuthal prediction horizon and predictive compensation ratio therefore exhibit a complementary relationship, with control performance governed by the matching between prediction lead and compensation strength. All four RPR metrics show a broadly consistent response to this matching. The power STD forms the clearest continuous region of improvement, and the main improvement regions of the two overload exceedance ratios largely overlap with it. This indicates that properly matched predictive compensation can reduce both power fluctuations and overload duration. Changes in peak power are comparatively small and provide less discrimination among candidate parameters. At higher values of \emph{\ensuremath{\alpha}} near the edge of the effective region, the overload exceedance ratios may continue to decrease while the power STD begins to increase markedly. Considering all four metrics, an effective control region is identified in the three-realization parameter screening at \ensuremath{\Delta}\emph{\ensuremath{\theta}}\textsubscript{pred} = 52\ensuremath{^\circ}--60\ensuremath{^\circ} and \emph{\ensuremath{\alpha}} = 29\%--43\%.

\par\medskip\noindent\begin{minipage}{\linewidth}
\par\medskip\noindent\makebox[\linewidth][c]{\includegraphics[width=0.49\linewidth,height=0.65\textheight,keepaspectratio]{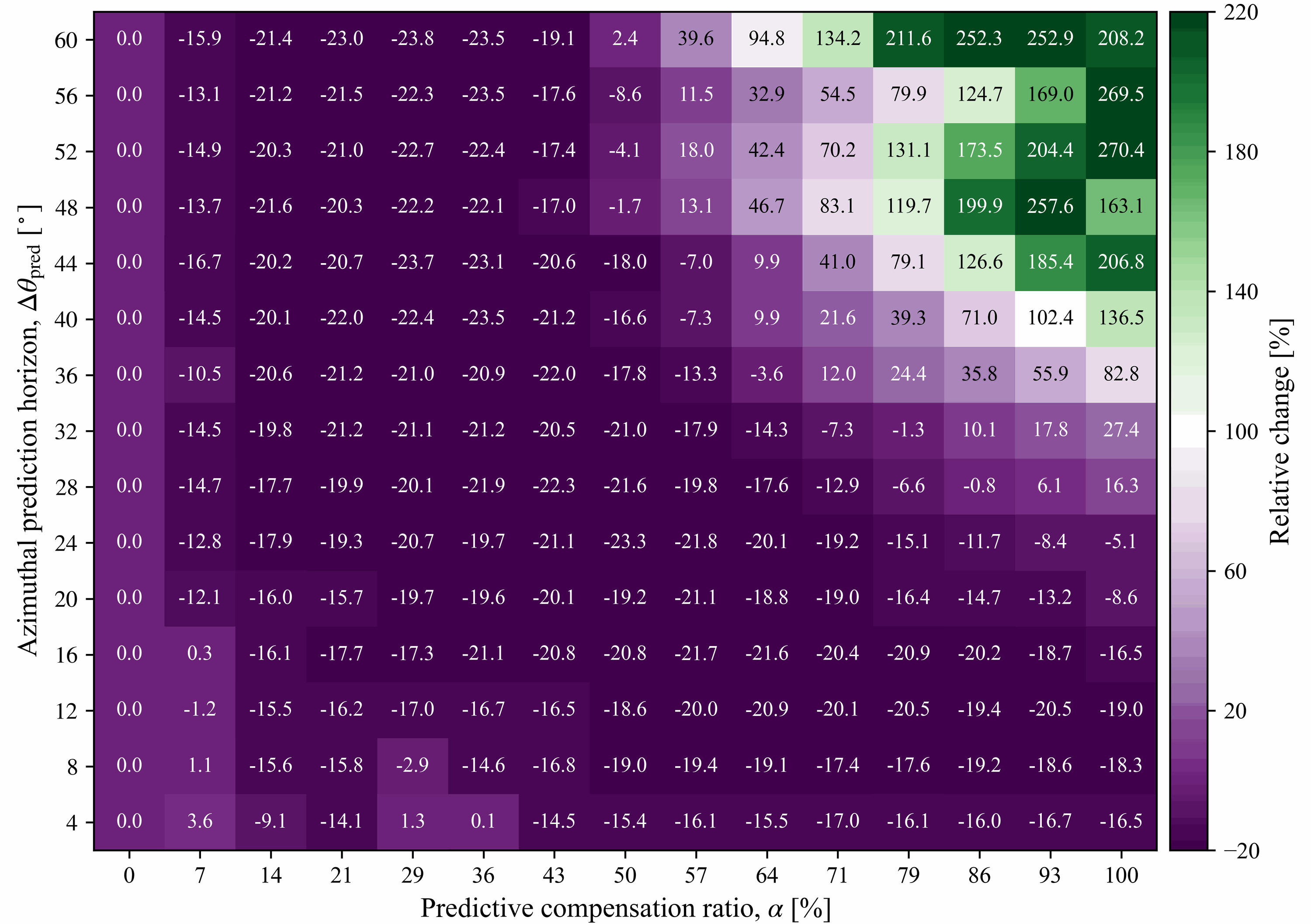}\hfill
\includegraphics[width=0.49\linewidth,height=0.65\textheight,keepaspectratio]{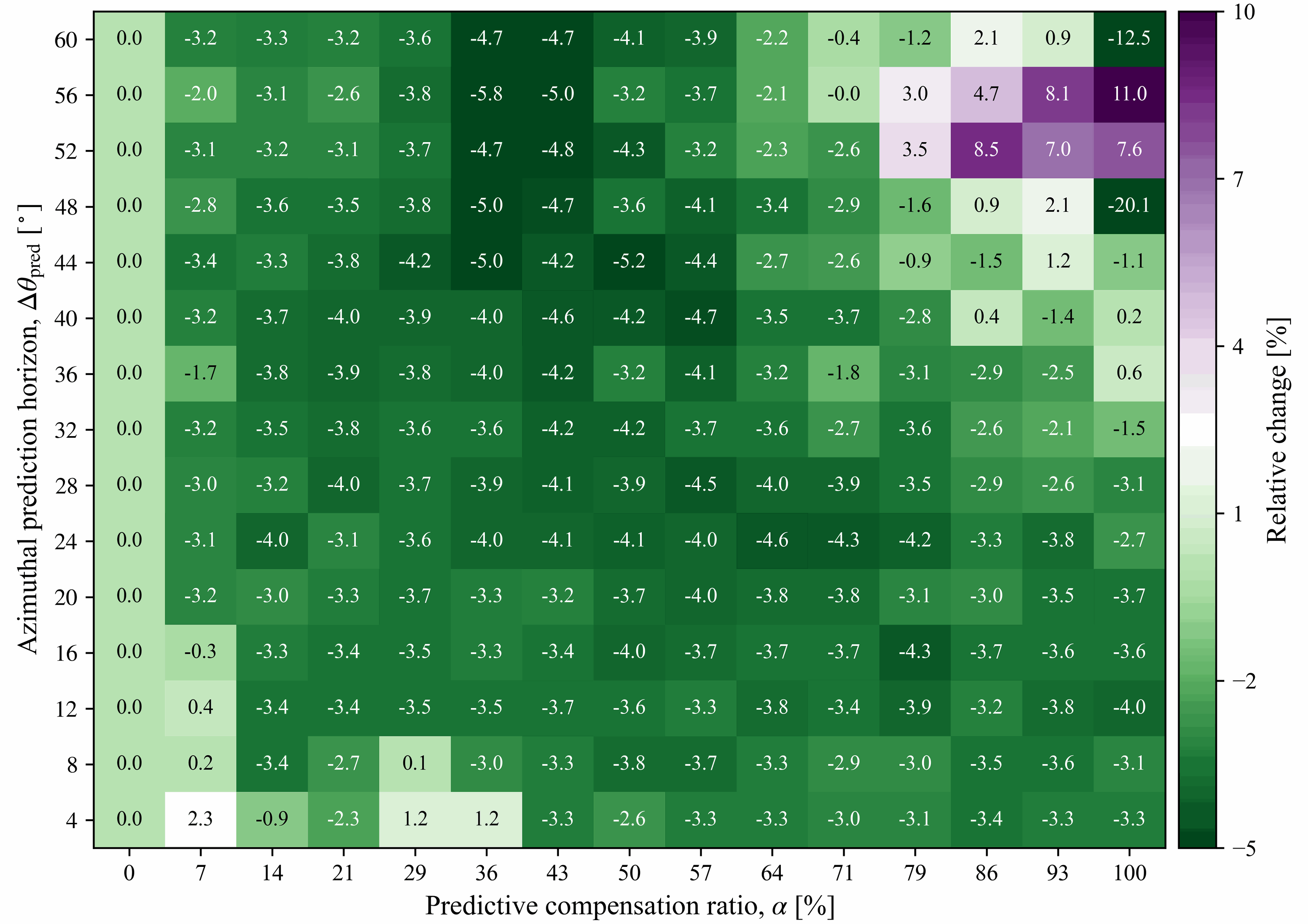}}\par\smallskip

\noindent \makebox[0.49\linewidth][c]{(a)}\hfill\makebox[0.49\linewidth][c]{(b)}\par

\par\medskip\noindent\makebox[\linewidth][c]{\includegraphics[width=0.49\linewidth,height=0.65\textheight,keepaspectratio]{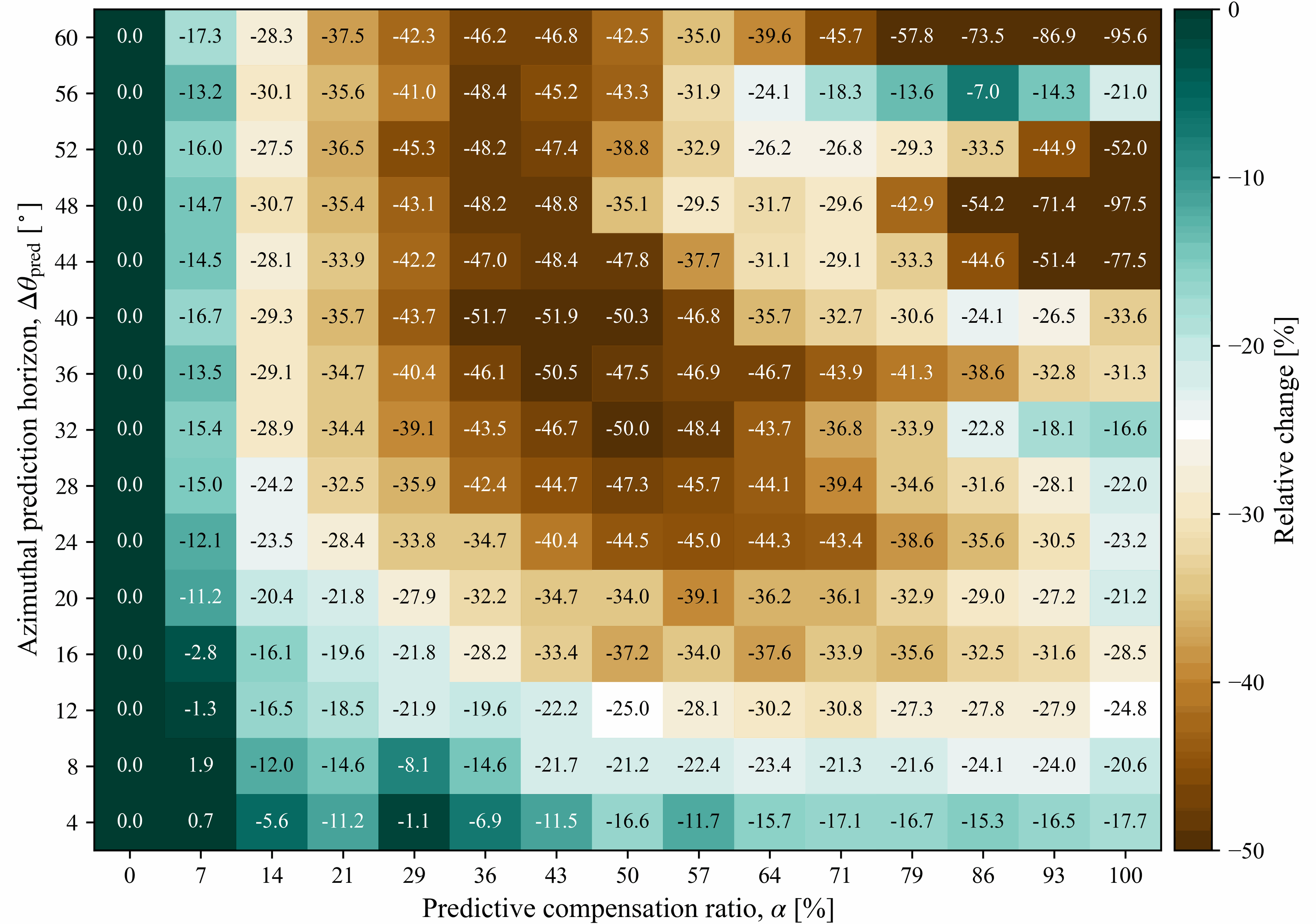}\hfill
\includegraphics[width=0.49\linewidth,height=0.65\textheight,keepaspectratio]{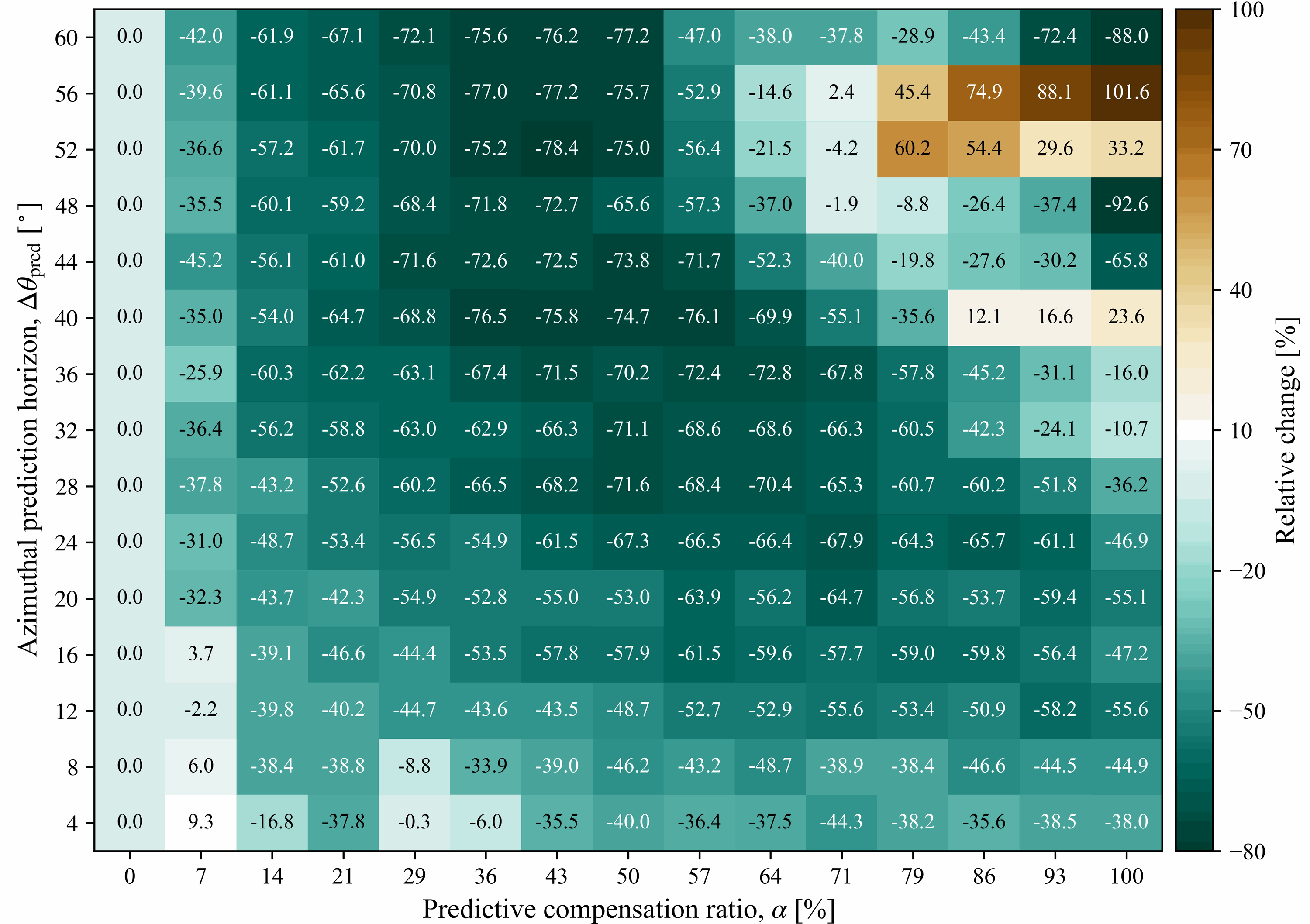}}\par\smallskip

\noindent \makebox[0.49\linewidth][c]{(c)}\hfill\makebox[0.49\linewidth][c]{(d)}\par

\noindent{\small\textbf{Fig. 9.} Relative changes in RPR metrics under different azimuthal prediction horizons and predictive compensation ratios: (a) Power STD, (b) peak power, (c) exceedance ratio for \(\overline{P}\) \textgreater{} 1.05, and (d) exceedance ratio for \(\overline{P}\) \textgreater{} 1.10.\par}
\end{minipage}\par\medskip

Fig. 10 presents the relative changes in pitch rate RMS and mean absolute pitch rate across the parameter space. Within the candidate region, both metrics remain below their feedback values, and their improvement regions broadly coincide with those of power STD and overload exceedance ratios. The improvements in power regulation are therefore achieved without increasing pitch actuator demand.

Fig. 11 presents the joint distribution of the relative changes in power STD and pitch rate RMS. Most parameter combinations lie in the \emph{x} \textless{} 0 region, indicating reductions of approximately 1\%--5\% in pitch rate RMS. The main cluster corresponds to reductions of approximately 10\%--25\% in power STD. In Fig. 11(b), the region where both metrics improve is dominated by markers of moderate size and lighter color, corresponding to moderate azimuthal prediction horizons and low to moderate predictive compensation ratios. In contrast, the isolated points with substantially increased power STD in Fig. 11(a) are mainly represented by larger and darker markers. The pitch rate RMS does not increase substantially for most of these combinations. The deterioration in power regulation is therefore primarily associated with a mismatch between prediction lead and compensation strength.

\par\medskip\noindent\begin{minipage}{\linewidth}
\par\medskip\noindent\makebox[\linewidth][c]{\includegraphics[width=0.49\linewidth,height=0.65\textheight,keepaspectratio]{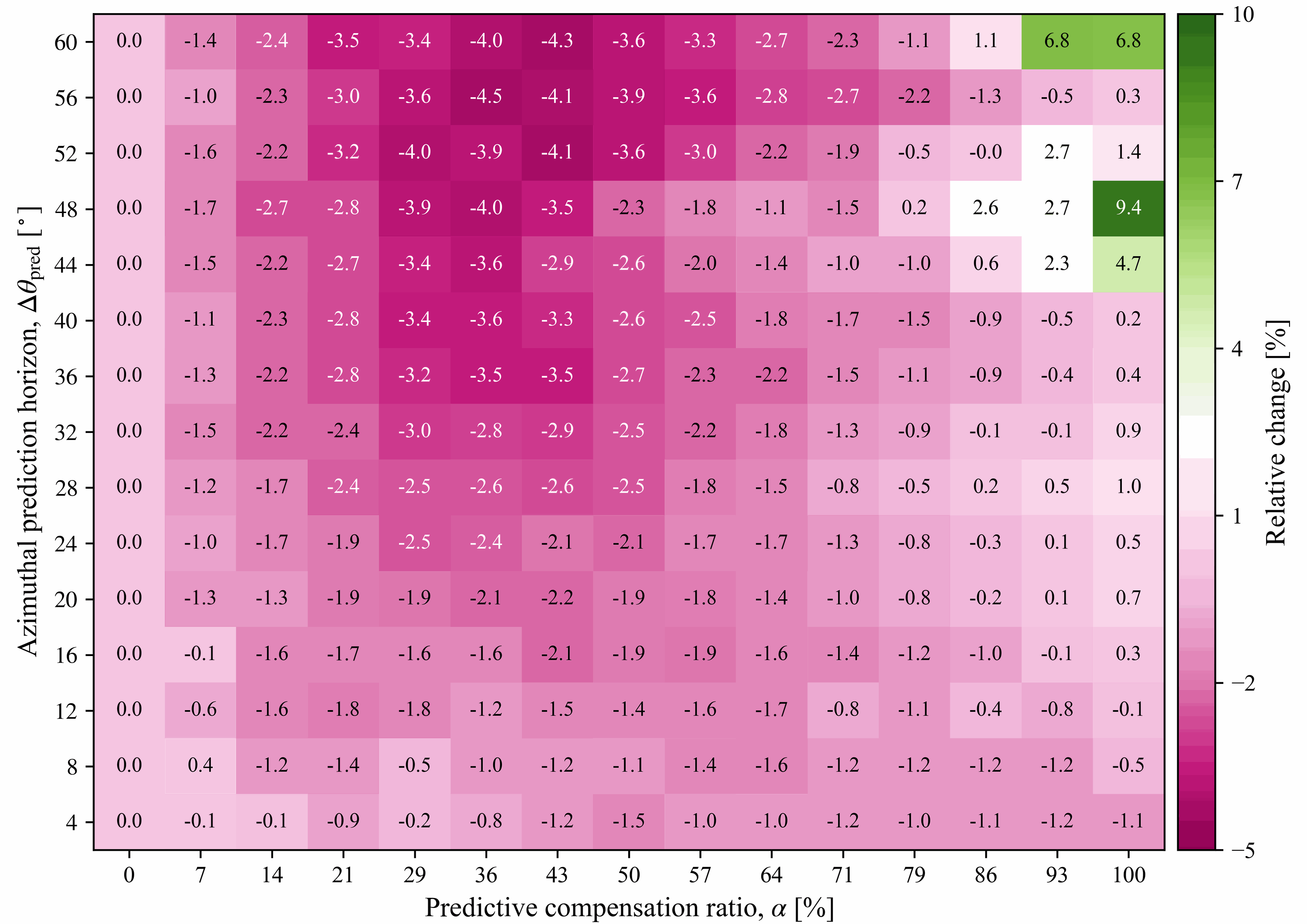}\hfill
\includegraphics[width=0.49\linewidth,height=0.65\textheight,keepaspectratio]{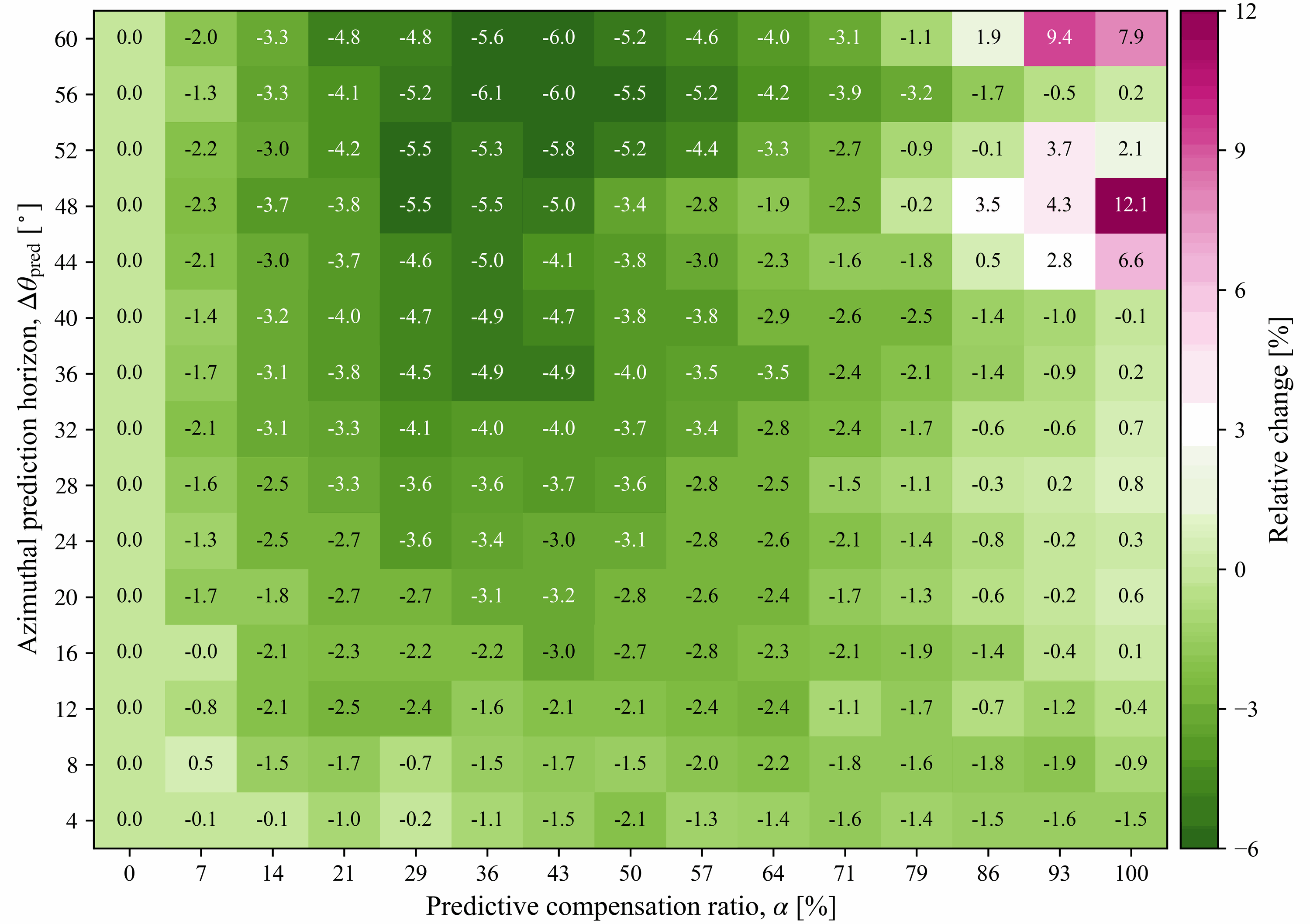}}\par\smallskip

\noindent \makebox[0.49\linewidth][c]{(a)}\hfill\makebox[0.49\linewidth][c]{(b)}\par

\noindent{\small\textbf{Fig. 10.} Relative changes in pitch actuation metrics under different azimuthal prediction horizons and predictive compensation ratios: (a) pitch rate RMS and (b) mean absolute pitch rate.\par}
\end{minipage}\par\medskip

\par\medskip\noindent\begin{minipage}{\linewidth}
\par\medskip\noindent\makebox[\linewidth][c]{\includegraphics[width=0.90\linewidth,height=0.65\textheight,keepaspectratio]{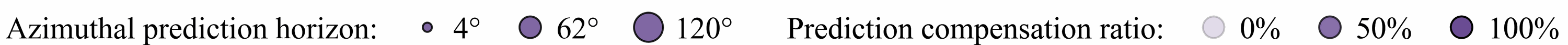}}\par\smallskip

\par\medskip\noindent\makebox[\linewidth][c]{\includegraphics[width=0.90\linewidth,height=0.65\textheight,keepaspectratio]{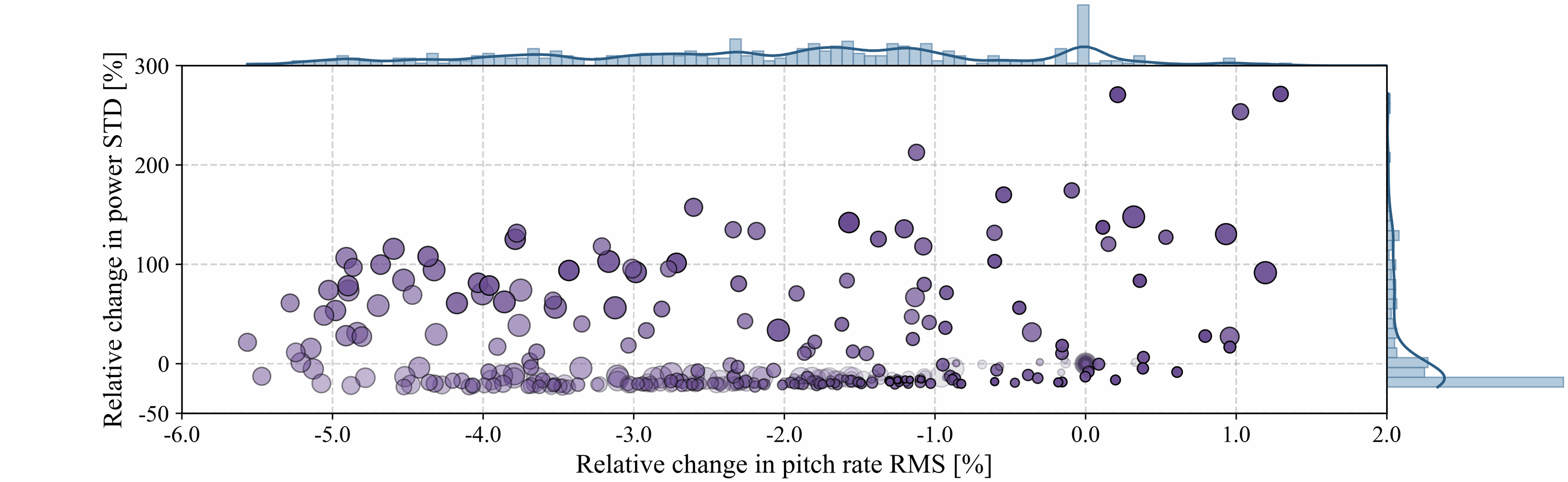}}\par\smallskip

(a)

\par\medskip\noindent\makebox[\linewidth][c]{\includegraphics[width=0.90\linewidth,height=0.65\textheight,keepaspectratio]{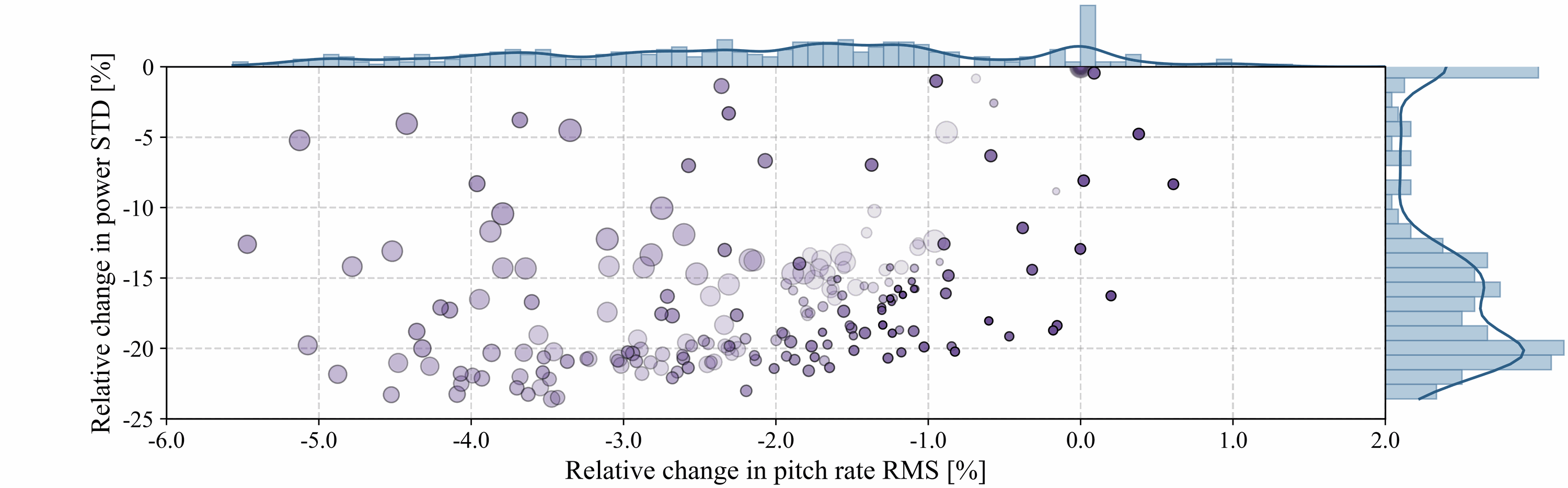}}\par\smallskip

(b)

\noindent{\small\textbf{Fig. 11.} Joint distribution of the relative changes in power STD and pitch rate RMS under different azimuthal prediction horizons and predictive compensation ratios. Marker size denotes the azimuthal prediction horizon, marker opacity denotes the predictive compensation ratio \emph{\ensuremath{\alpha}} = \emph{K}\textsubscript{pred}/\emph{K}\textsubscript{c}, and the marginal histograms show the distributions of the two metrics: (a) full parameter range and (b) enlarged view of the central region.\par}
\end{minipage}\par\medskip

Based on these results, \ensuremath{\Delta}\emph{\ensuremath{\theta}}\textsubscript{pred} = 56\ensuremath{^\circ} and \emph{\ensuremath{\alpha}} = 36\% are selected as the representative parameters for the subsequent analysis. This combination lies within the effective control region and avoids the greater sensitivity to parameter variation near its boundaries. Under this setting, power STD and peak power decrease by 23.3\% and 5.7\%, respectively. The exceedance ratios for \(\overline{P} > 1.05\) and \(\overline{P} > 1.10\) decrease by 48.8\% and 77.0\%, while pitch rate RMS and mean absolute pitch rate decrease by 4.5\% and 6.2\%, respectively. Meanwhile, the mean power remains close to the rated value, reaching 101.70\% of rated power (5.08 MW). The simultaneous maintenance of near-rated mean power and reductions in power fluctuations and overload exposure demonstrate the improved power regulation quality.

\subsection*{4.2. Robustness across turbulent realizations}

To evaluate the robustness of the selected predictive pitch control parameters to variations among turbulent wind realizations, additional simulations of the closed-loop system are conducted using \ensuremath{\Delta}\emph{\ensuremath{\theta}}\textsubscript{pred} = 56\ensuremath{^\circ} and \emph{\ensuremath{\alpha}} = 36\%. A total of 50 independent turbulent wind realizations are considered under a turbulence intensity of 0.14, collectively spanning instantaneous raw inflow velocities of approximately 13--29 m/s. The nominal mean wind speed is 20 m/s. Each simulation lasts 600 s, with the first 100 s removed to exclude the initial transient. The RPR and pitch actuator metrics are calculated over the remaining period. Fig. 12 presents the absolute distributions of six metrics to assess the consistency of the selected predictive setting across turbulent wind realizations.

As shown in Fig. 12, all six metrics exhibit relatively concentrated unimodal distributions without distinct clusters or extreme responses. Power STD, peak power, and overload exceedance ratios vary with the local evolution of turbulence but remain within stable ranges. The higher threshold exceedance ratio shows greater relative dispersion because severe overload events are less frequent and more sensitive to local power peaks. The two pitch rate metrics are the most concentrated, indicating limited sensitivity of actuator response to turbulent wind realizations. Overall, no abnormal power regulation or actuator response is observed across the 50 realizations.

\par\medskip\noindent\begin{minipage}{\linewidth}
\par\medskip\noindent\makebox[\linewidth][c]{\includegraphics[width=0.90\linewidth,height=0.65\textheight,keepaspectratio]{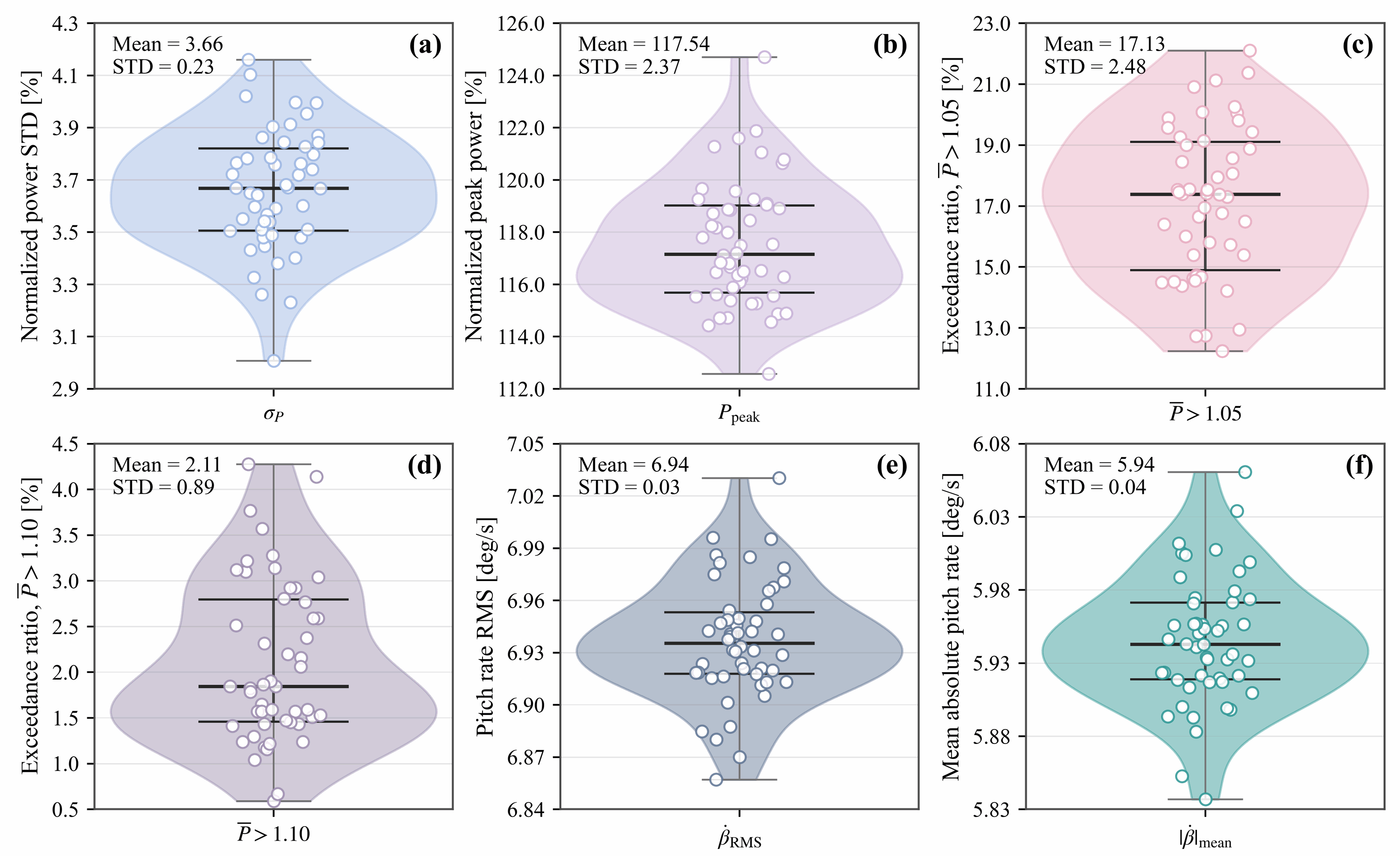}}\par\smallskip

\noindent{\small\textbf{Fig. 12.} Robustness distributions of the selected predictive pitch control setting across 50 independent turbulent wind realizations. (a) Normalized power STD, (b) normalized peak power, (c) exceedance ratio for \(\overline{P} > 1.05\), (d) exceedance ratio for \(\overline{P} > 1.10\), (e) pitch rate RMS, and (f) mean absolute pitch rate.\par}
\end{minipage}\par\medskip

Table 4 compares the three-realization feedback reference used in the parameter screening with the mean performance of the selected predictive setting across 50 turbulent wind realizations. Predictive pitch control reduces power STD by 20.5\%, the exceedance ratios for the two overload thresholds by 45.0\% and 72.0\%, and peak power by 3.6\%. These results show that the principal improvements are reductions in power fluctuations and overload duration. Pitch rate RMS and mean absolute pitch rate decrease by 4.2\% and 5.7\%, confirming that the RPR improvements do not increase actuator demand. In addition, predictive pitch control maintains the mean power closer to the rated value than feedback control, further demonstrating its improved power regulation quality. The directions and overall magnitudes of these changes remain consistent with the three-realization parameter screening. The selected parameters therefore provide representative control performance across a broader set of turbulent wind realizations.

\Needspace{0.4\textheight}\textbf{Table 4}

Comparison of the three-realization feedback reference and the selected predictive setting across 50 realizations.

{\small\renewcommand{\arraystretch}{1.18}\setlength{\tabcolsep}{4pt}\def\LTcaptype{none} 
\begin{longtable}[]{@{}
  >{\raggedright\arraybackslash}p{(\linewidth - 6\tabcolsep) * \real{0.3712}}
  >{\raggedright\arraybackslash}p{(\linewidth - 6\tabcolsep) * \real{0.2096}}
  >{\raggedright\arraybackslash}p{(\linewidth - 6\tabcolsep) * \real{0.2096}}
  >{\raggedright\arraybackslash}p{(\linewidth - 6\tabcolsep) * \real{0.2096}}@{}}
\toprule\noalign{}
\endhead
\bottomrule\noalign{}
\endlastfoot
Metric & Feedback case (3 realizations) & Predictive case (50 realizations) & Relative change {[}\%{]} \\
\midrule
Normalized mean power {[}\%{]} & 103.25 & 101.78 & \ensuremath{-}1.4 \\
Normalized power STD {[}\%{]} & 4.60 & 3.66 & \ensuremath{-}20.5 \\
Normalized peak power {[}\%{]} & 121.93 & 117.54 & \ensuremath{-}3.6 \\
Exceedance ratio for \(\overline{P} > 1.05\) {[}\%{]} & 31.12 & 17.13 & \ensuremath{-}45.0 \\
Exceedance ratio for \(\overline{P} > 1.10\) {[}\%{]} & 7.51 & 2.11 & \ensuremath{-}72.0 \\
Pitch rate RMS {[}deg/s{]} & 7.24 & 6.94 & \ensuremath{-}4.2 \\
Mean absolute pitch rate {[}deg/s{]} & 6.31 & 5.94 & \ensuremath{-}5.7 \\
\end{longtable}
}

\subsection*{4.3. Predictive compensation mechanism}

Fig. 13 compares the closed-loop responses of the scheduled, feedback, and predictive cases for the same turbulent inflow. All three cases use the same rated-power pitch trajectory library and differ only in the wind speed input supplied to it. The scheduled case uses \emph{U}\textsubscript{f1}, the feedback case uses \emph{U}\textsubscript{f1} + \ensuremath{\Delta}\emph{U}\textsubscript{fb}, and the predictive case further includes \emph{U}\textsubscript{f1} + \ensuremath{\Delta}\emph{U}\textsubscript{fb} + \ensuremath{\Delta}\emph{U}\textsubscript{pred}. Their response differences therefore isolate how feedback and predictive information modify trajectory selection and subsequent power evolution.

As shown in Fig. 13(a), the normalized power in the scheduled case repeatedly exceeds 1.2 and reaches a peak of 1.43. Because trajectory selection in this case depends only on the filtered wind speed, the LUT input mainly follows changes in the low frequency component of the inflow. Under turbulent conditions, the selected trajectory may gradually deviate from the current RPR requirement, leading to large power fluctuations and overload peaks. In the feedback case, the normalized power remains mostly within approximately 0.98--1.16, indicating that adjustment of the LUT input based on the current power deviation effectively limits power excursions above the rated value. The predictive case further reduces several local power peaks. The purple shaded regions indicate the reductions relative to the feedback case, with a particularly clear improvement during 330--345 s. The normalized power remains mostly within approximately 0.93--1.11, showing further reductions in both overload peaks and overload duration.

Fig. 13(b) explains how these differences in power response develop. The LUT input in the feedback case contains several large offsets of short duration. These offsets occur after the actual power has deviated substantially from its rated value, requiring rapid changes in trajectory selection to return the power toward the rated operating range. In the predictive case, several of these input peaks are reduced and replaced by more frequent local adjustments of smaller magnitude. Fig. 14 further decomposes the total compensation \ensuremath{\Delta}\emph{U}\textsubscript{c} in the predictive case into \ensuremath{\Delta}\emph{U}\textsubscript{fb} and \ensuremath{\Delta}\emph{U}\textsubscript{pred}. The predictive term contributes throughout the response and moves part of the trajectory selection adjustment to an earlier stage of power deviation development. This redistribution reduces the large and concentrated corrections subsequently required from feedback. The predicted future power deviation therefore advances the library input toward trajectories that reduce the tendency for subsequent overload.

Figs. 13(c) and (d) show that the pitch angles retain similar periodic patterns in all three cases because they are generated from the same preoptimized trajectory library. The pitch rates also remain within the prescribed limit of \ensuremath{\pm}10 deg/s. Consistent with the low-dimensional interface formulation, the predictive case does not directly generate a future pitch angle. It adjusts the wind speed index used for trajectory selection in advance, allowing the controller to change trajectory selection earlier in the direction required to limit a subsequent power increase. The actual pitch response is determined jointly by the selected trajectory and the current blade azimuth. The principal difference between feedback and predictive pitch control is therefore the timing and evolution of local trajectory selection, while the periodic pitch pattern and maximum pitch rate remain unchanged.

Overall, predictive compensation converts the prediction lead associated with future power deviation into a lead in trajectory selection. Advancing the selected rated-power trajectory before the deviation fully develops limits subsequent peak growth and reduces the delayed correction required from feedback. The azimuthal prediction horizon therefore represents the usable phase lead over which trajectory selection can be advanced while future power evolution remains predictable.

\par\medskip\noindent\begin{minipage}{\linewidth}
\par\medskip\noindent\makebox[\linewidth][c]{\includegraphics[width=0.78\linewidth,height=0.65\textheight,keepaspectratio]{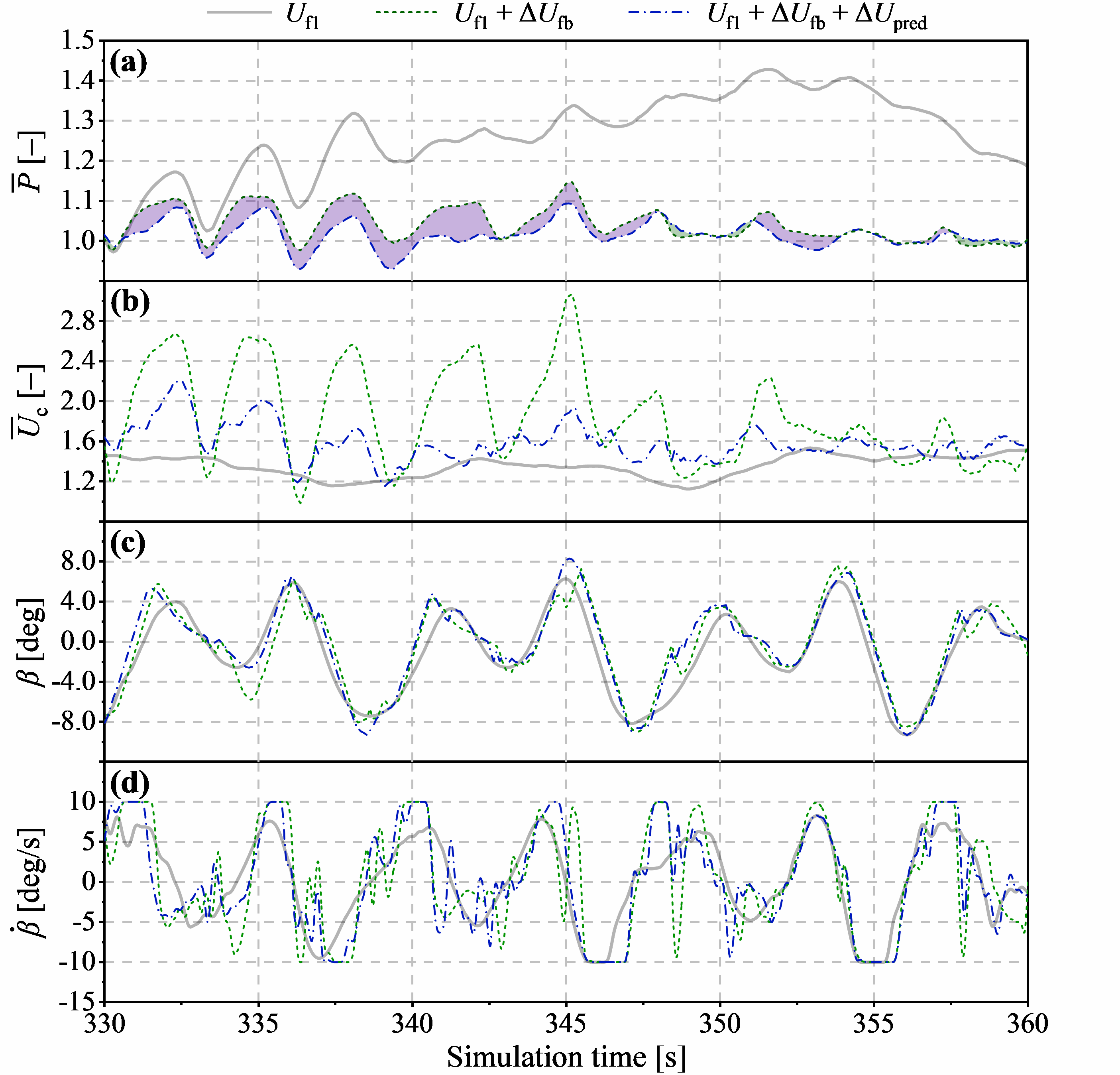}}\par\smallskip

\noindent{\small\textbf{Fig. 13.} Closed-loop responses of the scheduled, feedback, and predictive cases, using the LUT inputs \emph{U}\textsubscript{f1}, \emph{U}\textsubscript{f1} + \ensuremath{\Delta}\emph{U}\textsubscript{fb}, and \emph{U}\textsubscript{f1} + \ensuremath{\Delta}\emph{U}\textsubscript{fb} + \ensuremath{\Delta}\emph{U}\textsubscript{pred}, respectively: (a) normalized power, (b) normalized LUT input, (c) pitch angle, and (d) pitch rate.\par}
\end{minipage}\par\medskip

\par\medskip\noindent\begin{minipage}{\linewidth}
\par\medskip\noindent\makebox[\linewidth][c]{\includegraphics[width=0.78\linewidth,height=0.65\textheight,keepaspectratio]{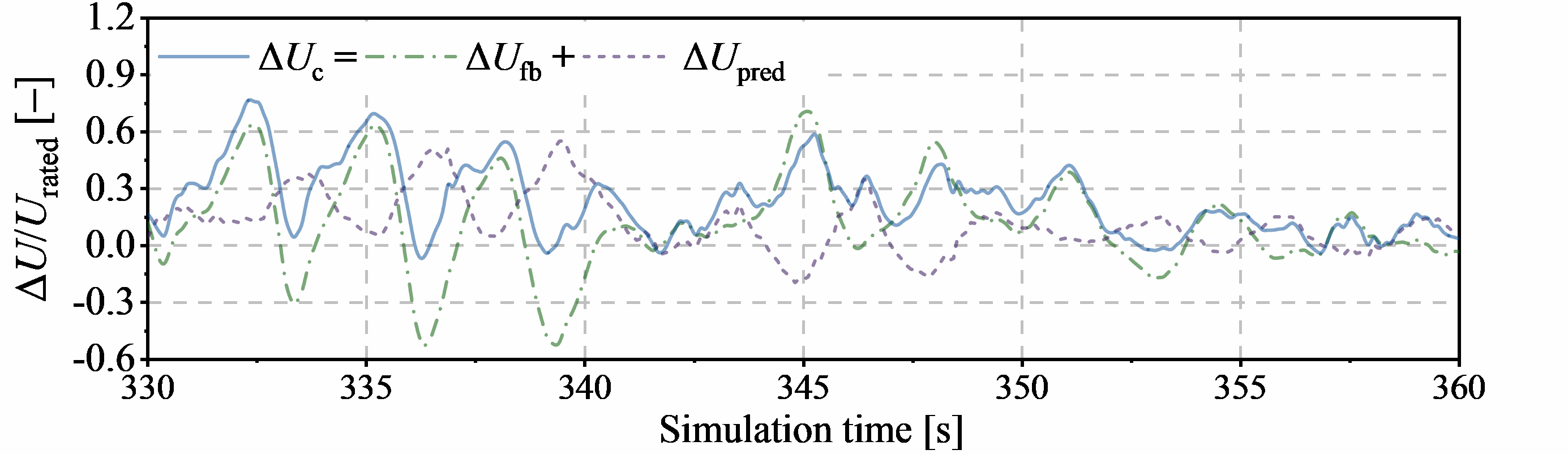}}\par\smallskip

\noindent{\small\textbf{Fig. 14.} Decomposition of the total library input compensation \ensuremath{\Delta}\emph{U}\textsubscript{c} into feedback compensation \ensuremath{\Delta}\emph{U}\textsubscript{fb} and predictive compensation \ensuremath{\Delta}\emph{U}\textsubscript{pred}.\par}
\end{minipage}\par\medskip

\section*{5. Conclusions}

This study develops a low-dimensional predictive pitch control interface for VAWTs to address the high dimensionality of azimuth-dependent pitch trajectories and the delayed response of current power feedback. The proposed method incorporates short-term future power information into the existing trajectory-library control framework to advance pitch adjustment under turbulent above-rated operation. The limiting prediction horizon, effective prediction window, coupled effects of azimuthal prediction horizon and predictive compensation ratio, and robustness across 50 independent turbulent wind realizations are investigated. The main conclusions are as follows.

The rated-power pitch trajectory library provides the low-dimensional interface between predictive information and the complete azimuth-dependent pitch trajectory, reducing online predictive pitch control to scalar adjustment of the trajectory library input. The azimuth-dependent pitch distribution, periodic continuity, and pitch rate constraints are encoded in the library offline. The online model therefore predicts only a scalar future normalized power deviation, which is converted into wind speed compensation to adjust the library input. This provides an implementable route for predictive pitch control within the VSVP framework without directly predicting or optimizing the complete pitch trajectory online.

The periodic aerodynamic configuration of the rotor defines two characteristic prediction scales. For the three-bladed rotor, equivalent blade arrangements recur every 120\ensuremath{^\circ}, which defines the limiting prediction horizon under the present conditions, while the 60\ensuremath{^\circ} midpoint defines the upper boundary of the effective prediction window. Within \ensuremath{\Delta}\emph{\ensuremath{\theta}}\textsubscript{pred} = 0\ensuremath{^\circ}--60\ensuremath{^\circ}, the prediction metrics vary systematically and approximately linearly with the horizon. Between 60\ensuremath{^\circ} and 120\ensuremath{^\circ}, error growth slows toward a relatively high plateau, while the overload subset errors exhibit increasingly irregular variations. Together with the control screening across the full parameter range, these results distinguish the effective prediction window of \ensuremath{\Delta}\emph{\ensuremath{\theta}}\textsubscript{pred} = 0\ensuremath{^\circ}--60\ensuremath{^\circ} from the extended but less regular prediction range up to the limiting horizon of 120\ensuremath{^\circ} and associate both scales with rotor periodicity.

Within the effective prediction window, the azimuthal prediction horizon and predictive compensation ratio jointly determine the timing and intensity of trajectory adjustment. As the horizon increases, the effective control region shifts toward lower predictive compensation ratios, revealing a complementary relationship between prediction lead and compensation strength. An effective control region is identified at \ensuremath{\Delta}\emph{\ensuremath{\theta}}\textsubscript{pred} = 52\ensuremath{^\circ}--60\ensuremath{^\circ} and \emph{\ensuremath{\alpha}} = 29\%--43\%. Combinations of long prediction horizons and high predictive compensation ratios fall outside this effective region, causing premature and excessive trajectory adjustments that weaken the corrective role of current power feedback. Although such combinations may produce apparently lower overload metrics, this apparent improvement results from a depressed mean power level and is accompanied by greater overall power fluctuations, indicating degraded power regulation performance.

Predictive compensation uses the predicted future power deviation to adjust the trajectory library input before the deviation fully develops. This advances corrective trajectory adjustment and reduces both the subsequent power deviation and the need for delayed feedback correction. Across 50 independent turbulent wind realizations of 600 s each, which collectively span instantaneous raw inflow velocities of approximately 13--29 m/s, the selected setting of \ensuremath{\Delta}\emph{\ensuremath{\theta}}\textsubscript{pred} = 56\ensuremath{^\circ} and \emph{\ensuremath{\alpha}} = 36\% reduces power STD by 20.5\% on average, the fractions of time above 1.05 and 1.10 times rated power by 45.0\% and 72.0\%, and peak power by 3.6\%. The substantially greater reductions in exceedance duration than in peak power show that predictive compensation primarily reduces overload exposure. The mean power also remains close to the rated value, confirming that these improvements are not achieved through overall power suppression. Pitch rate RMS and mean absolute pitch rate also decrease by 4.2\% and 5.7\%, respectively, demonstrating that earlier trajectory adjustment improves power regulation while reducing pitch actuator activity. Taken together, the consistency of these improvements across the 50 independent turbulent wind realizations demonstrates the robustness of the proposed method across a broad instantaneous above-rated wind-speed envelope under the prescribed turbulent inflow condition.

Overall, this study establishes a low-dimensional interface through which short-term future power information can be incorporated into azimuth-dependent VAWT pitch control. By acting through the trajectory library input, the proposed method enables predictive pitch adjustment while preserving the existing trajectory structure and actuator constraints. Future work should assess its applicability across broader operating conditions and rotor configurations and validate its performance using higher-fidelity models and experiments.

\textbf{Data availability statement}

Some or all data, models, or code that support the findings of this study are available from the corresponding author upon request.

\textbf{CRediT authorship statement}

\textbf{Fawei He:} Investigation, Formal analysis, Data curation, Methodology, Validation, Visualization, Writing -- original draft; \textbf{William Melek:} Supervision, Conceptualization, Methodology, Formal analysis, Writing -- review and editing; \textbf{Fue-Sang Lien:} Supervision, Conceptualization, Methodology, Formal analysis, Writing -- review and editing, Funding acquisition.

\textbf{Declaration of competing interest}

The authors declare that they have no known competing financial interests or personal relationships that could have appeared to influence the work reported in this paper.

\textbf{Acknowledgments}

This research was funded by the Natural Sciences and Engineering Research Council of Canada (NSERC) through the Discovery Grants Program (Grant Nos. 50503-11688 and 50503-10925). It was made possible by the facilities of the Shared Hierarchical Academic Research Computing Network (sharcnet.ca) and the Digital Research Alliance of Canada (alliancecan.ca).

\section*{Appendix A. Supplementary prediction results}

\par\medskip\noindent\begin{minipage}{\linewidth}
\par\medskip\noindent\makebox[\linewidth][c]{\includegraphics[width=0.90\linewidth,height=0.65\textheight,keepaspectratio]{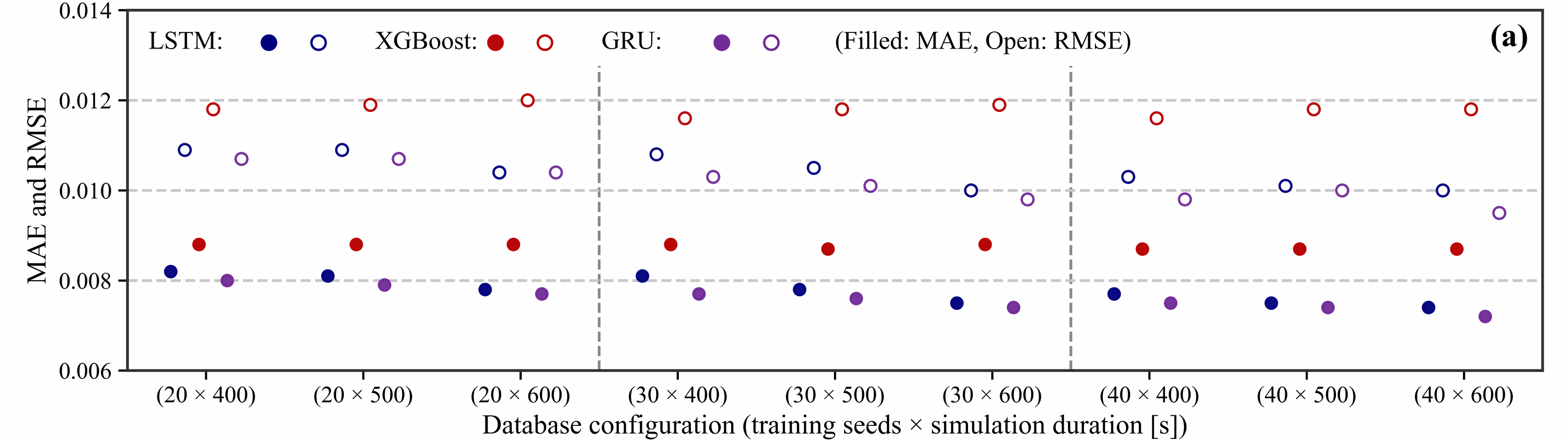}}\par\smallskip

\par\medskip\noindent\makebox[\linewidth][c]{\includegraphics[width=0.90\linewidth,height=0.65\textheight,keepaspectratio]{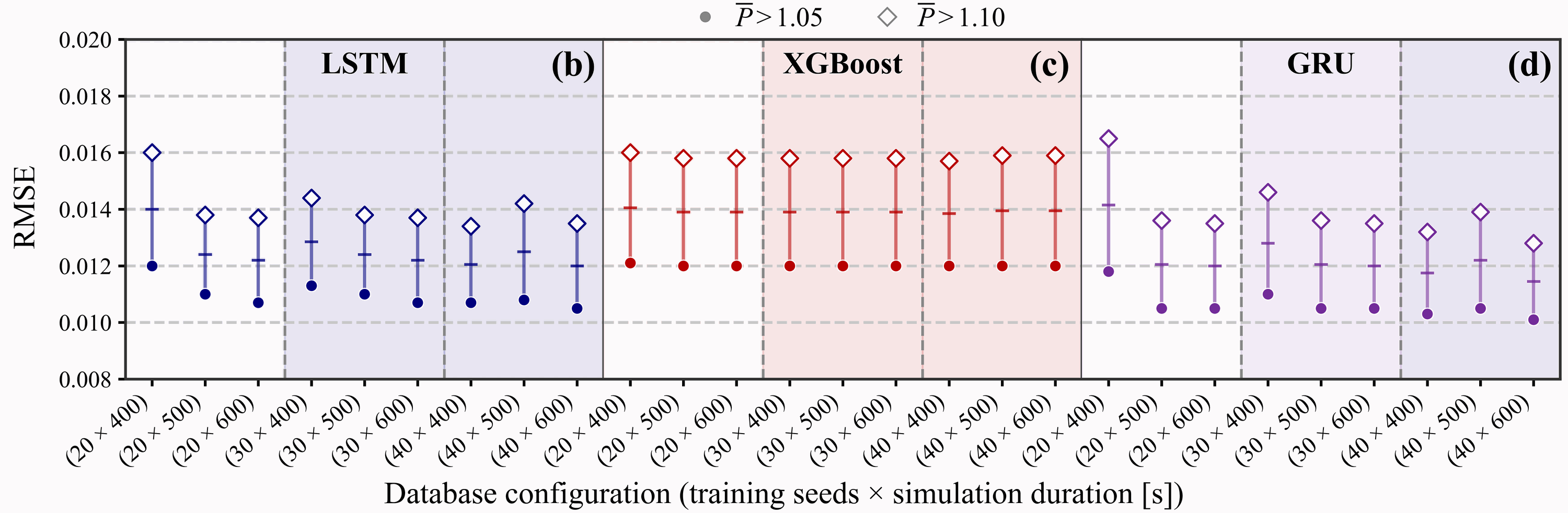}}\par\smallskip

\par\medskip\noindent\makebox[\linewidth][c]{\includegraphics[width=0.90\linewidth,height=0.65\textheight,keepaspectratio]{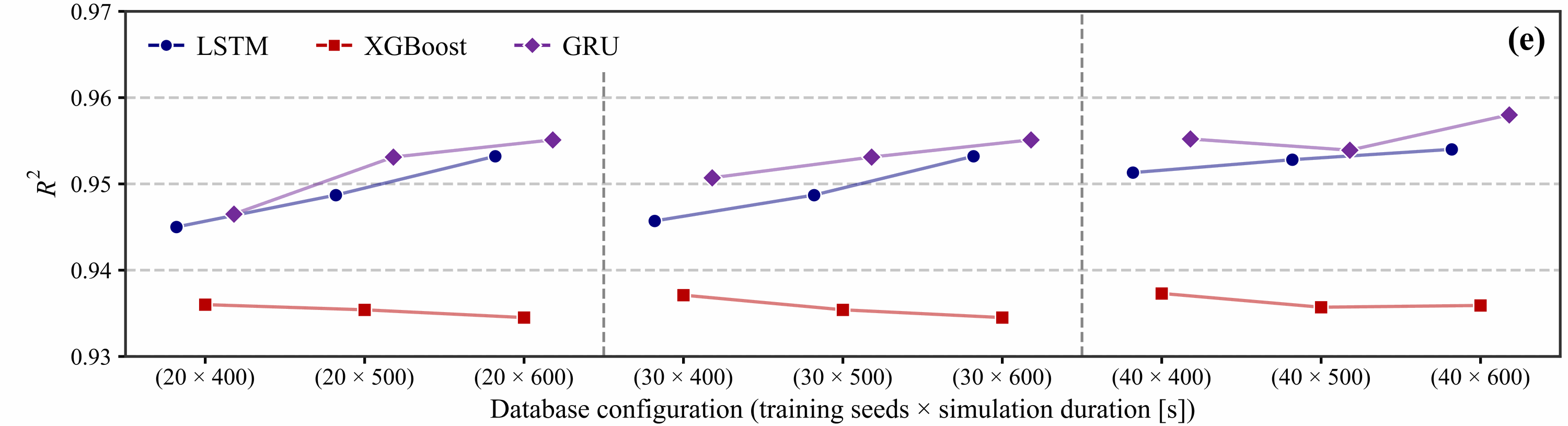}}\par\smallskip

\textbf{Fig. A.1.} Prediction performance of candidate models under different training dataset configurations. (a) All-sample MAE and RMSE, (b--d) high-power subset RMSE for LSTM, XGBoost, and GRU, and (e) all-sample \emph{R}\textsuperscript{2}.
\end{minipage}\par\medskip

\Needspace{0.4\textheight}\textbf{Table A.1}\\
Comparison of candidate prediction models under different training dataset configurations.

{\small\renewcommand{\arraystretch}{1.18}\setlength{\tabcolsep}{4pt}\def\LTcaptype{none} 
\begin{longtable}[]{@{}
  >{\raggedright\arraybackslash}p{(\linewidth - 14\tabcolsep) * \real{0.125}}
  >{\raggedright\arraybackslash}p{(\linewidth - 14\tabcolsep) * \real{0.125}}
  >{\raggedright\arraybackslash}p{(\linewidth - 14\tabcolsep) * \real{0.125}}
  >{\raggedright\arraybackslash}p{(\linewidth - 14\tabcolsep) * \real{0.125}}
  >{\raggedright\arraybackslash}p{(\linewidth - 14\tabcolsep) * \real{0.125}}
  >{\raggedright\arraybackslash}p{(\linewidth - 14\tabcolsep) * \real{0.125}}
  >{\raggedright\arraybackslash}p{(\linewidth - 14\tabcolsep) * \real{0.125}}
  >{\raggedright\arraybackslash}p{(\linewidth - 14\tabcolsep) * \real{0.125}}@{}}
\toprule
Model & Training seeds & Simulation duration [s] & All samples\newline RMSE & \(\overline{P}>1.05\)\newline RMSE & \(\overline{P}>1.10\)\newline RMSE & MAE & \(R^2\) \\

\midrule\endfirsthead
\toprule
Model & Training seeds & Simulation duration [s] & All samples\newline RMSE & \(\overline{P}>1.05\)\newline RMSE & \(\overline{P}>1.10\)\newline RMSE & MAE & \(R^2\) \\

\midrule\endhead
\bottomrule\endfoot\bottomrule\endlastfoot
LSTM & \multirow[t]{9}{=}{20} & \multirow[t]{3}{=}{400} & 0.0109 & 0.0120 & 0.0160 & 0.0082 & 0.9450 \\*
XGBoost & & & 0.0118 & 0.0121 & 0.0160 & 0.0088 & 0.9360 \\*
GRU & & & 0.0107 & 0.0118 & 0.0165 & 0.0080 & 0.9465 \\*
LSTM & & \multirow[t]{3}{=}{500} & 0.0109 & 0.0115 & 0.0155 & 0.0081 & 0.9451 \\*
XGBoost & & & 0.0119 & 0.0121 & 0.0158 & 0.0088 & 0.9340 \\*
GRU & & & 0.0107 & 0.0110 & 0.0139 & 0.0079 & 0.9471 \\*
LSTM & & \multirow[t]{3}{=}{600} & 0.0104 & 0.0112 & 0.0150 & 0.0078 & 0.9502 \\*
XGBoost & & & 0.0120 & 0.0122 & 0.0165 & 0.0088 & 0.9336 \\*
GRU & & & 0.0104 & 0.0113 & 0.0150 & 0.0077 & 0.9498 \\
LSTM & \multirow[t]{9}{=}{30} & \multirow[t]{3}{=}{400} & 0.0108 & 0.0113 & 0.0144 & 0.0081 & 0.9457 \\*
XGBoost & & & 0.0116 & 0.0120 & 0.0158 & 0.0088 & 0.9371 \\*
GRU & & & 0.0103 & 0.0110 & 0.0146 & 0.0077 & 0.9507 \\*
LSTM & & \multirow[t]{3}{=}{500} & 0.0105 & 0.0110 & 0.0138 & 0.0078 & 0.9487 \\*
XGBoost & & & 0.0118 & 0.0120 & 0.0158 & 0.0087 & 0.9354 \\*
GRU & & & 0.0101 & 0.0105 & 0.0136 & 0.0076 & 0.9531 \\*
LSTM & & \multirow[t]{3}{=}{600} & 0.0100 & 0.0107 & 0.0137 & 0.0075 & 0.9532 \\*
XGBoost & & & 0.0119 & 0.0120 & 0.0158 & 0.0088 & 0.9345 \\*
GRU & & & 0.0098 & 0.0105 & 0.0135 & 0.0074 & 0.9551 \\

LSTM & \multirow[t]{9}{=}{40} & \multirow[t]{3}{=}{400} & 0.0103 & 0.0107 & 0.0134 & 0.0077 & 0.9513 \\*
XGBoost & & & 0.0116 & 0.0120 & 0.0157 & 0.0087 & 0.9373 \\*
GRU & & & 0.0098 & 0.0103 & 0.0132 & 0.0075 & 0.9552 \\*
LSTM & & \multirow[t]{3}{=}{500} & 0.0101 & 0.0108 & 0.0142 & 0.0075 & 0.9528 \\*
XGBoost & & & 0.0118 & 0.0120 & 0.0159 & 0.0087 & 0.9357 \\*
GRU & & & 0.0100 & 0.0105 & 0.0139 & 0.0074 & 0.9539 \\*
LSTM & & \multirow[t]{3}{=}{600} & 0.0100 & 0.0105 & 0.0135 & 0.0074 & 0.9540 \\*
XGBoost & & & 0.0118 & 0.0120 & 0.0159 & 0.0087 & 0.9359 \\*
GRU & & & 0.0095 & 0.0101 & 0.0128 & 0.0072 & 0.9580 \\
\end{longtable}
}

\Needspace{0.4\textheight}\textbf{Table A.2\\
}GRU prediction performance under different training dataset sizes. The bold row indicates the selected training dataset for subsequent configuration analyses.

{\small\renewcommand{\arraystretch}{1.18}\setlength{\tabcolsep}{4pt}\def\LTcaptype{none} 
\begin{longtable}[]{@{}
  >{\raggedright\arraybackslash}p{(\linewidth - 14\tabcolsep) * \real{0.1249}}
  >{\raggedright\arraybackslash}p{(\linewidth - 14\tabcolsep) * \real{0.1249}}
  >{\raggedright\arraybackslash}p{(\linewidth - 14\tabcolsep) * \real{0.1250}}
  >{\raggedright\arraybackslash}p{(\linewidth - 14\tabcolsep) * \real{0.1250}}
  >{\raggedright\arraybackslash}p{(\linewidth - 14\tabcolsep) * \real{0.1250}}
  >{\raggedright\arraybackslash}p{(\linewidth - 14\tabcolsep) * \real{0.1250}}
  >{\raggedright\arraybackslash}p{(\linewidth - 14\tabcolsep) * \real{0.1312}}
  >{\raggedright\arraybackslash}p{(\linewidth - 14\tabcolsep) * \real{0.1189}}@{}}
\toprule
Training seeds & Simulation duration [s] & Training samples & All samples\newline RMSE & \(\overline{P}>1.05\)\newline RMSE & \(\overline{P}>1.10\)\newline RMSE & MAE & \(R^2\) \\

\midrule\endfirsthead
\toprule
Training seeds & Simulation duration [s] & Training samples & All samples\newline RMSE & \(\overline{P}>1.05\)\newline RMSE & \(\overline{P}>1.10\)\newline RMSE & MAE & \(R^2\) \\

\midrule\endhead
\bottomrule\endfoot\bottomrule\endlastfoot
\multirow[t]{5}{=}{10} & 200 & 9270 & 0.0143 & 0.0145 & 0.0203 & 0.0106 & 0.9050 \\*
& 300 & 19460 & 0.0131 & 0.0132 & 0.0179 & 0.0096 & 0.9207 \\*
& 400 & 29660 & 0.0122 & 0.0130 & 0.0175 & 0.0091 & 0.9313 \\*
& 500 & 39860 & 0.0115 & 0.0122 & 0.0165 & 0.0086 & 0.9389 \\*
& 600 & 50060 & 0.0110 & 0.0116 & 0.0157 & 0.0083 & 0.9435 \\
\multirow[t]{5}{=}{20} & 200 & 18540 & 0.0130 & 0.0135 & 0.0191 & 0.0096 & 0.9214 \\*
& 300 & 38920 & 0.0114 & 0.0118 & 0.0158 & 0.0085 & 0.9402 \\*
& 400 & 59320 & 0.0107 & 0.0118 & 0.0165 & 0.0080 & 0.9465 \\*
& 500 & 79720 & 0.0107 & 0.0110 & 0.0139 & 0.0079 & 0.9471 \\*
& 600 & 100120 & 0.0104 & 0.0113 & 0.0150 & 0.0077 & 0.9498 \\

\multirow[t]{5}{=}{\textbf{30}} & 200 & 27810 & 0.0121 & 0.0131 & 0.0176 & 0.0091 & 0.9325 \\*
& 300 & 58380 & 0.0106 & 0.0114 & 0.0155 & 0.0080 & 0.9484 \\*
& 400 & 88980 & 0.0103 & 0.0110 & 0.0146 & 0.0077 & 0.9507 \\*
& \textbf{500} & \textbf{119580} & \textbf{0.0101} & \textbf{0.0105} & \textbf{0.0136} & \textbf{0.0076} & \textbf{0.9531} \\*
& 600 & 150180 & 0.0098 & 0.0105 & 0.0135 & 0.0074 & 0.9551 \\
\multirow[t]{5}{=}{40} & 200 & 37080 & 0.0113 & 0.0120 & 0.0153 & 0.0085 & 0.9411 \\*
& 300 & 77840 & 0.0104 & 0.0111 & 0.0137 & 0.0078 & 0.9503 \\*
& 400 & 118640 & 0.0098 & 0.0103 & 0.0132 & 0.0075 & 0.9552 \\*
& 500 & 159440 & 0.0100 & 0.0105 & 0.0139 & 0.0074 & 0.9539 \\*
& 600 & 200240 & 0.0095 & 0.0101 & 0.0128 & 0.0072 & 0.9580 \\
\end{longtable}
}

\Needspace{0.75\textheight}\textbf{Table A.3\\
}Prediction performance of the GRU model under different azimuthal prediction horizons.

{\small\renewcommand{\arraystretch}{1.18}\setlength{\tabcolsep}{4pt}\def\LTcaptype{none} 
\begin{longtable}[]{@{}
  >{\raggedright\arraybackslash}p{(\linewidth - 10\tabcolsep) * \real{0.1666667}}
  >{\raggedright\arraybackslash}p{(\linewidth - 10\tabcolsep) * \real{0.1666667}}
  >{\raggedright\arraybackslash}p{(\linewidth - 10\tabcolsep) * \real{0.1666667}}
  >{\raggedright\arraybackslash}p{(\linewidth - 10\tabcolsep) * \real{0.1666667}}
  >{\raggedright\arraybackslash}p{(\linewidth - 10\tabcolsep) * \real{0.1666667}}
  >{\raggedright\arraybackslash}p{(\linewidth - 10\tabcolsep) * \real{0.1666667}}@{}}
\toprule\noalign{}
\endhead
\bottomrule\noalign{}
\endlastfoot
Azimuthal prediction horizon [deg] & All samples\newline RMSE & \(\overline{P}>1.05\)\newline RMSE & \(\overline{P}>1.10\)\newline RMSE & MAE & \(R^2\) \\

\midrule
4 & 0.0030 & 0.0029 & 0.0034 & 0.0022 & 0.9959 \\
8 & 0.0051 & 0.0051 & 0.0061 & 0.0038 & 0.9878 \\
12 & 0.0075 & 0.0080 & 0.0098 & 0.0057 & 0.9737 \\
16 & 0.0100 & 0.0106 & 0.0136 & 0.0076 & 0.9533 \\
20 & 0.0123 & 0.0130 & 0.0164 & 0.0092 & 0.9303 \\
24 & 0.0147 & 0.0156 & 0.0203 & 0.0110 & 0.9000 \\
28 & 0.0167 & 0.0182 & 0.0252 & 0.0125 & 0.8701 \\
32 & 0.0185 & 0.0209 & 0.0316 & 0.0137 & 0.8409 \\
36 & 0.0203 & 0.0229 & 0.0337 & 0.0151 & 0.8077 \\
40 & 0.0213 & 0.0235 & 0.0326 & 0.0159 & 0.7866 \\
44 & 0.0228 & 0.0263 & 0.0368 & 0.0172 & 0.7559 \\
48 & 0.0243 & 0.0281 & 0.0407 & 0.0183 & 0.7218 \\
52 & 0.0247 & 0.0289 & 0.0459 & 0.0184 & 0.7135 \\
56 & 0.0257 & 0.0307 & 0.0470 & 0.0193 & 0.6877 \\
60 & 0.0265 & 0.0314 & 0.0484 & 0.0199 & 0.6693 \\
68 & 0.0287 & 0.0337 & 0.0507 & 0.0215 & 0.6112 \\
76 & 0.0302 & 0.0358 & 0.0586 & 0.0227 & 0.5700 \\
84 & 0.0303 & 0.0378 & 0.0608 & 0.0229 & 0.5660 \\
92 & 0.0310 & 0.0366 & 0.0602 & 0.0234 & 0.5452 \\
100 & 0.0311 & 0.0360 & 0.0591 & 0.0235 & 0.5424 \\
108 & 0.0330 & 0.0414 & 0.0670 & 0.0246 & 0.4867 \\
116 & 0.0320 & 0.0385 & 0.0629 & 0.0241 & 0.5171 \\
120 & 0.0326 & 0.0365 & 0.0584 & 0.0248 & 0.4976 \\
\end{longtable}
}

\par\medskip\noindent\begin{minipage}{\linewidth}
\par\medskip\noindent\makebox[\linewidth][c]{\includegraphics[width=0.49\linewidth,height=0.65\textheight,keepaspectratio]{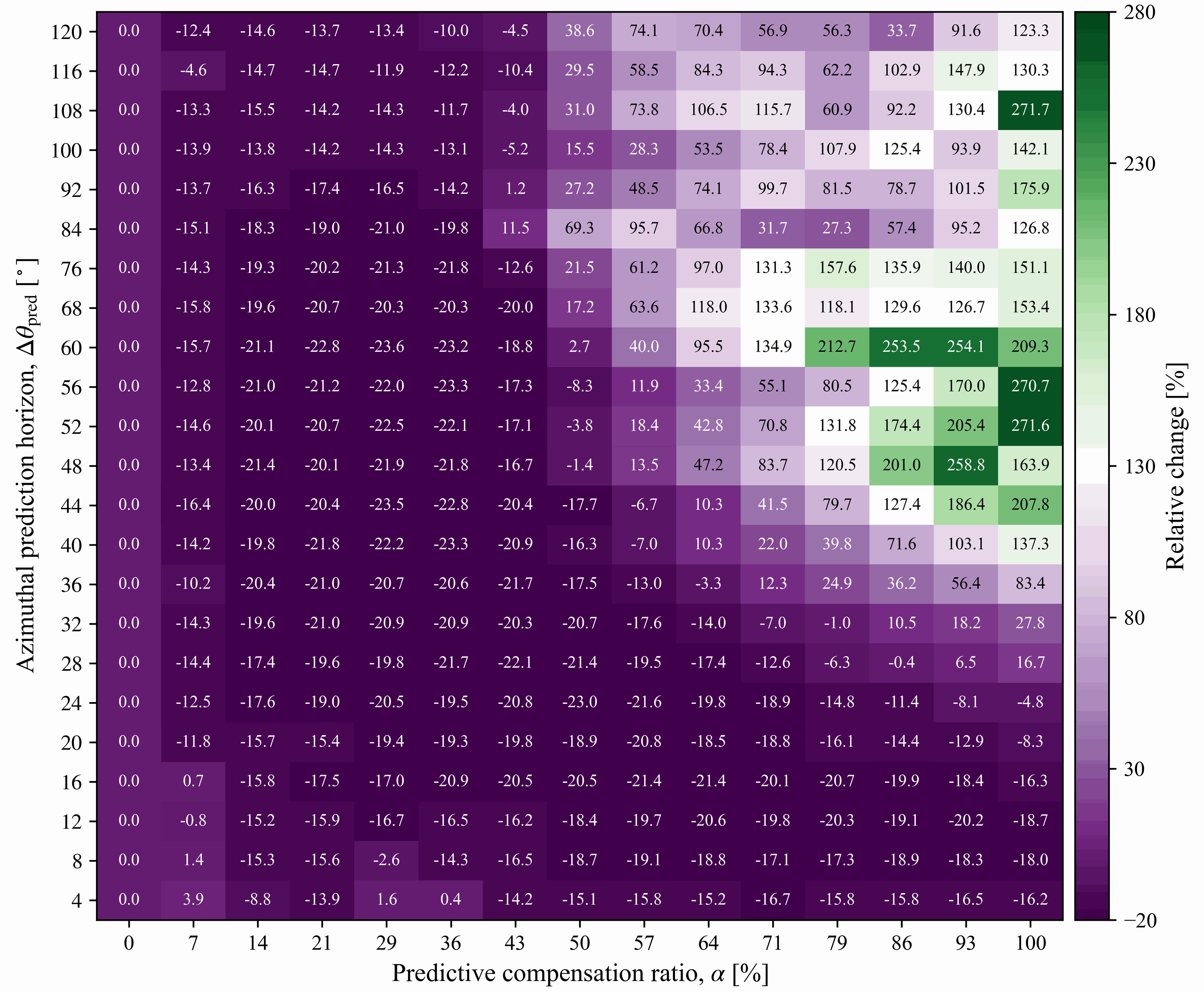}\hfill
\includegraphics[width=0.49\linewidth,height=0.65\textheight,keepaspectratio]{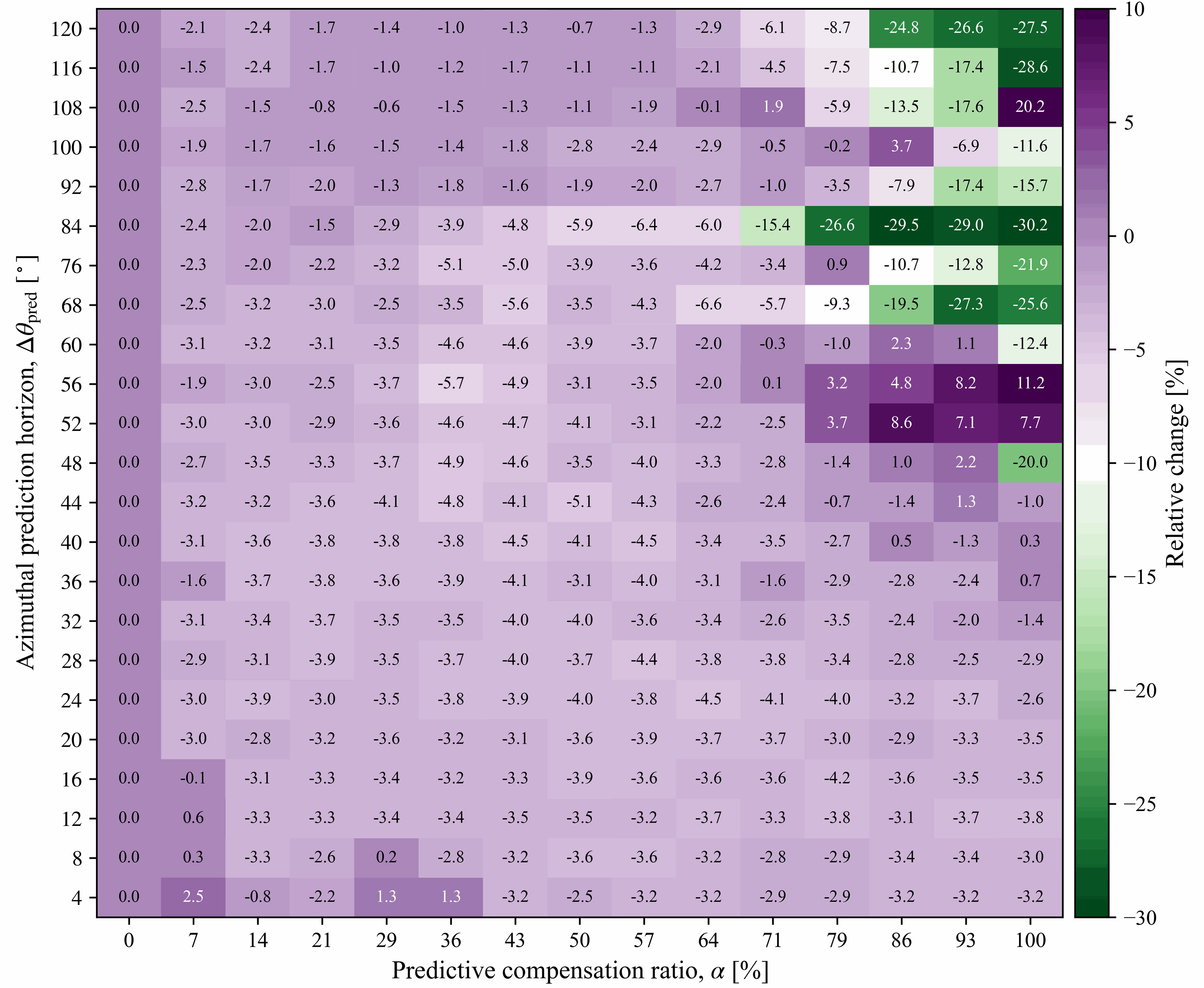}}\par\smallskip

\noindent \makebox[0.49\linewidth][c]{(a)}\hfill\makebox[0.49\linewidth][c]{(b)}\par

\par\medskip\noindent\makebox[\linewidth][c]{\includegraphics[width=0.49\linewidth,height=0.65\textheight,keepaspectratio]{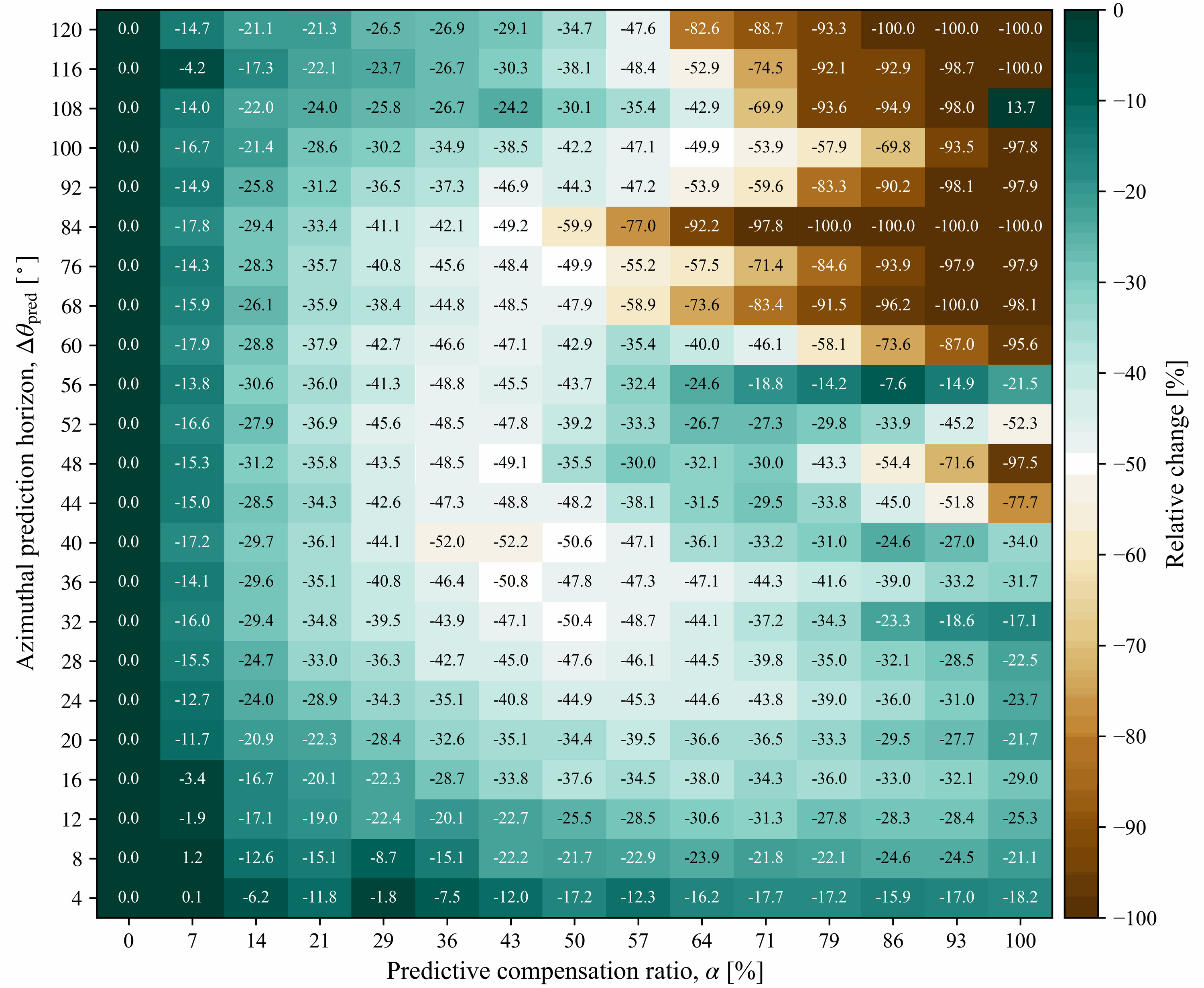}\hfill
\includegraphics[width=0.49\linewidth,height=0.65\textheight,keepaspectratio]{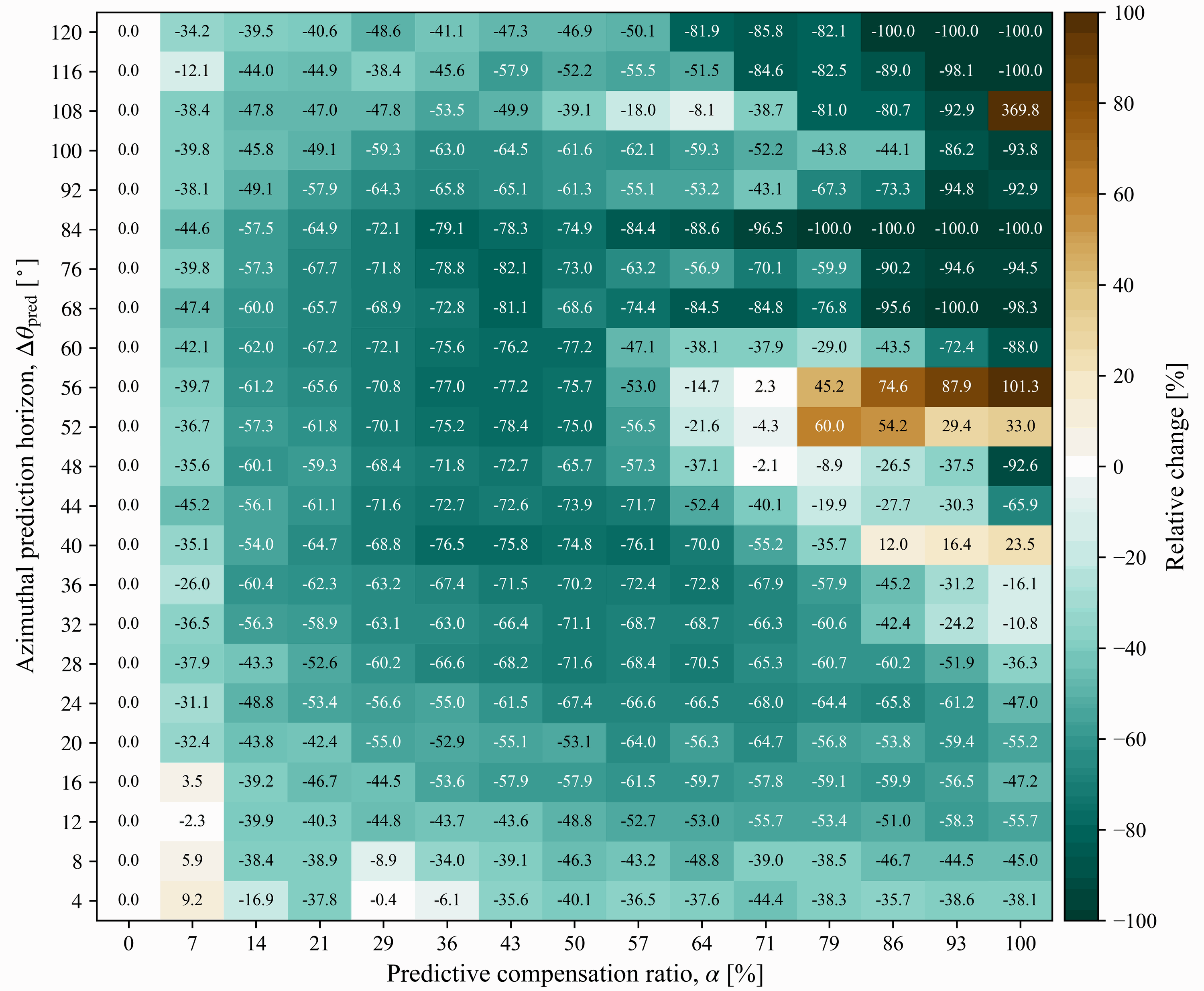}}\par\smallskip

\noindent \makebox[0.49\linewidth][c]{(c)}\hfill\makebox[0.49\linewidth][c]{(d)}\par

\textbf{Fig. A.2.} Relative changes in RPR metrics under different azimuthal prediction horizons and predictive compensation ratios: (a) Power STD, (b) peak power, (c) exceedance ratio for \(\overline{P}\) \textgreater{} 1.05, and (d) exceedance ratio for \(\overline{P}\) \textgreater{} 1.10.
\end{minipage}\par\medskip

\par\medskip\noindent\begin{minipage}{\linewidth}
\par\medskip\noindent\makebox[\linewidth][c]{\includegraphics[width=0.49\linewidth,height=0.65\textheight,keepaspectratio]{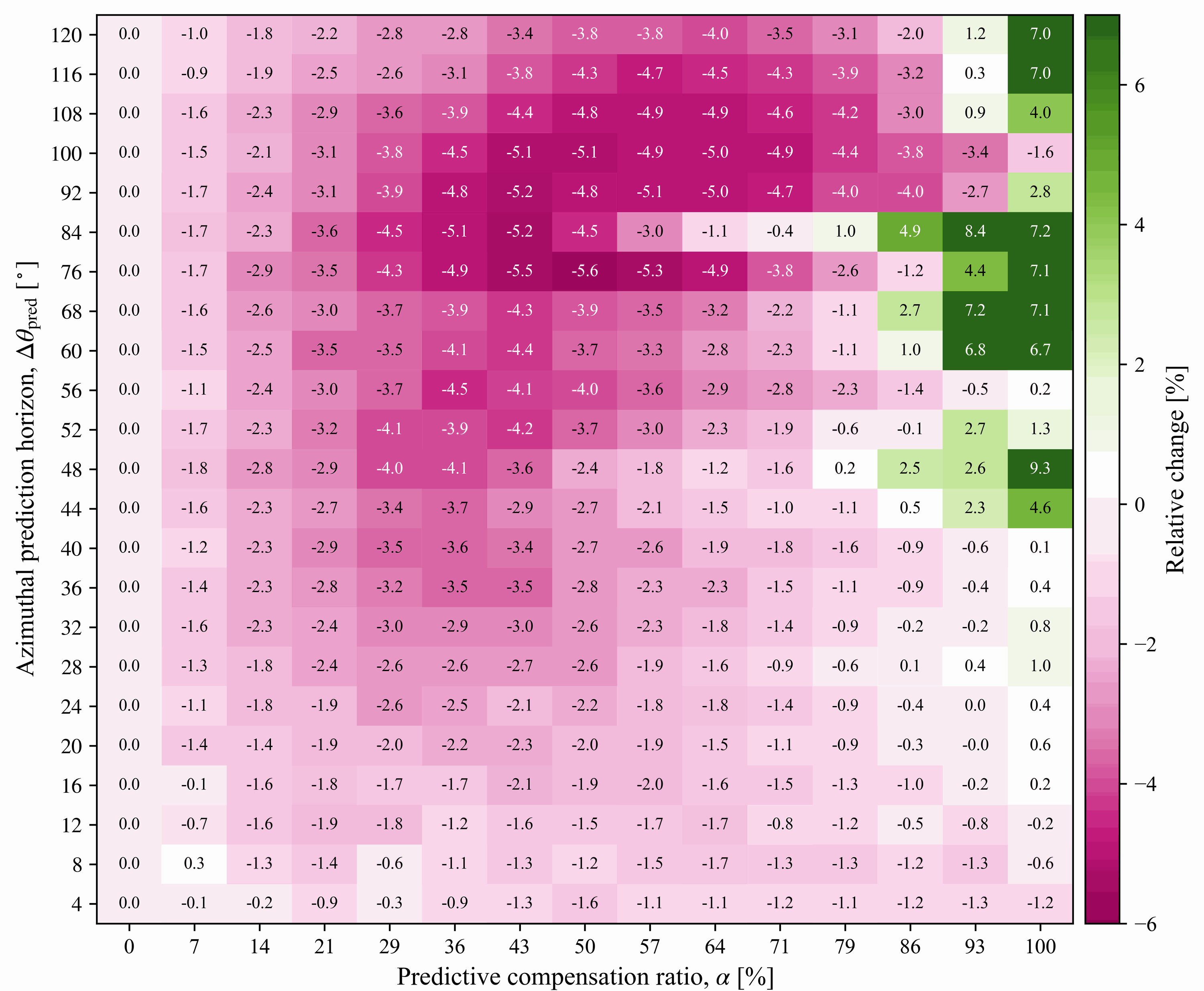}\hfill
\includegraphics[width=0.49\linewidth,height=0.65\textheight,keepaspectratio]{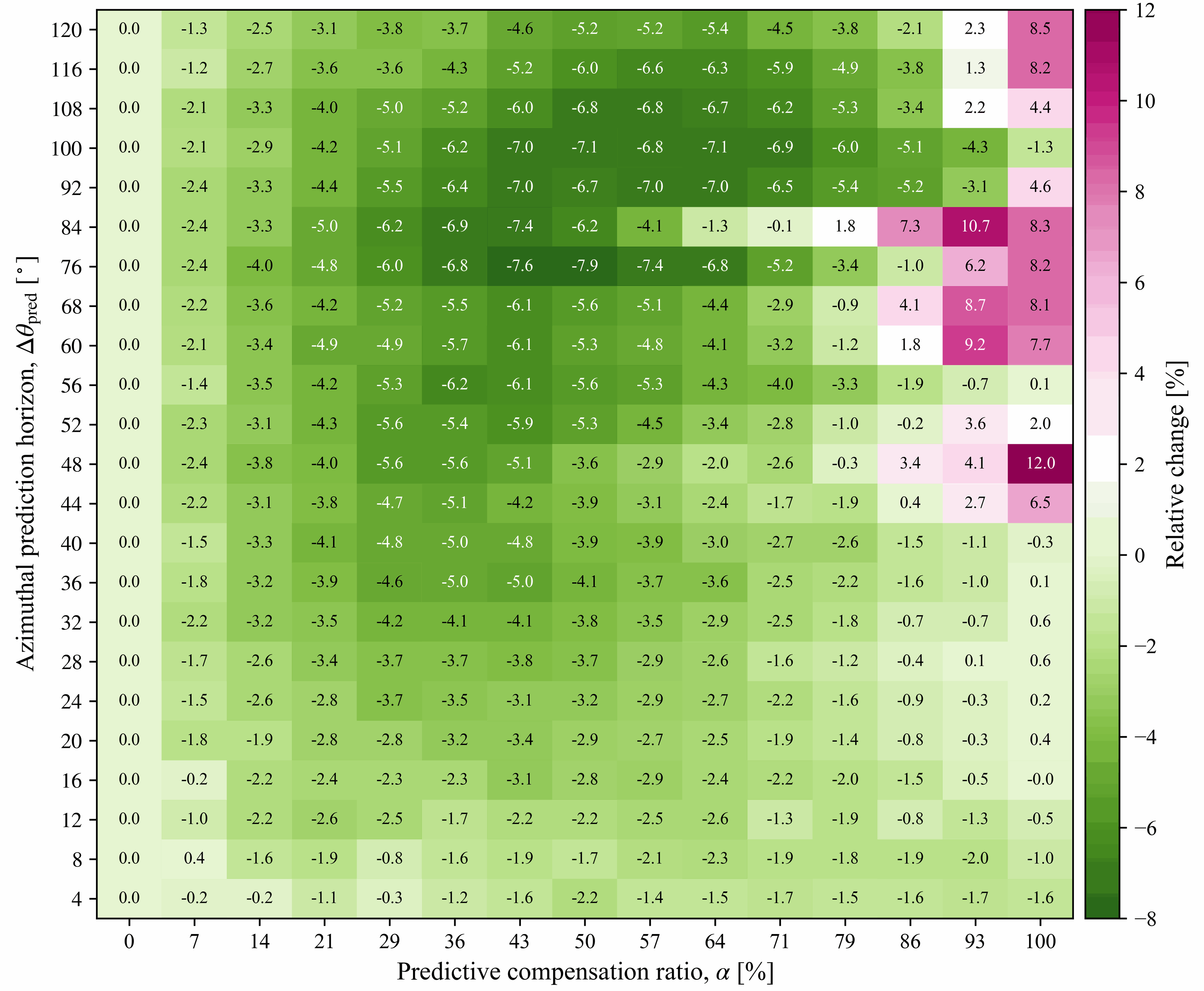}}\par\smallskip

\noindent \makebox[0.49\linewidth][c]{(a)}\hfill\makebox[0.49\linewidth][c]{(b)}\par

\textbf{Fig. A.3.} Relative changes in pitch actuation metrics under different azimuthal prediction horizons and predictive compensation ratios: (a) pitch rate RMS and (b) mean absolute pitch rate.
\end{minipage}\par\medskip

\section*{References}

\begin{enumerate}
\def\labelenumi{\arabic{enumi}.}
\item
  \protect\phantomsection\label{_Ref14837}{}Arredondo-Galeana A, Brennan F. Floating offshore vertical axis wind turbines: opportunities, challenges and way forward. Energies 2021;14:8000. \url{https://doi.org/10.3390/en14238000}.
\item
  \protect\phantomsection\label{_Ref14840}{}Hand B, Kelly G, Cashman A. Structural analysis of an offshore vertical axis wind turbine composite blade experiencing an extreme wind load. Mar Struct 2021;75:102858. \url{https://doi.org/10.1016/j.marstruc.2020.102858}.
\item
  \protect\phantomsection\label{_Ref14846}{}Boo SY, Shelley SA, Griffith DT, et al. Responses of a modular floating wind TLP of MarsVAWT supporting a 10 MW vertical axis wind turbine. Wind 2023;3:513-44. \url{https://doi.org/10.3390/wind3040029}.
\item
  \protect\phantomsection\label{_Ref14853}{}Cheng Z, Madsen HA, Gao Z, et al. A fully coupled method for numerical modeling and dynamic analysis of floating vertical axis wind turbines. Renew Energy 2017;107:604-19. \url{https://doi.org/10.1016/j.renene.2017.02.028}.
\item
  \protect\phantomsection\label{_Ref14863}{}Du L, Ingram G, Dominy RG. A review of H-Darrieus wind turbine aerodynamic research. Proc Inst Mech Eng Part C J Mech Eng Sci 2019;233:7590-616. \url{https://doi.org/10.1177/0954406219885962}.
\item
  \protect\phantomsection\label{_Ref14873}{}Ghigo A, Faraggiana E, Giorgi G, et al. Floating vertical axis wind turbines for offshore applications among potentialities and challenges: a review. Renew Sustain Energy Rev 2024;193:114302. \url{https://doi.org/10.1016/j.rser.2024.114302}.
\item
  McLean D, Goudarzi N. Start-up considerations for a small vertical-axis wind turbine. Energy Convers Manag 2022;261:115595. \url{https://doi.org/10.1016/j.enconman.2022.115595.}
\item
  \protect\phantomsection\label{_Ref14882}{}Rezaeiha A, Montazeri H, Blocken B. A framework for preliminary large-scale urban wind energy potential assessment: Roof-mounted wind turbines. Energy Convers Manag 2020;214:112770. \url{https://doi.org/10.1016/j.enconman.2020.112770.}
\item
  \protect\phantomsection\label{_Ref14889}{}Svendsen HG, Merz KO, Endegnanew AG. Control of floating vertical axis wind turbine. In: European Wind Energy Association Annual Event, Scientific Track, Copenhagen, Denmark; 2012. Available at: \url{https://www.researchgate.net/publication/259702616_Control_of_floating_vertical_axis_wind_turbine} {[}accessed 26 May 2026{]}.
\item
  \protect\phantomsection\label{_Ref14892}{}Karimpour M, Schmid R, Tan Y. Exact output regulation for wind turbine active power control. Control Eng Pract 2021;114:104862. \url{https://doi.org/10.1016/j.conengprac.2021.104862}.
\item
  \protect\phantomsection\label{_Ref15264}{}Ma K, Wang J, Lin K. A novel variable pitch control strategy to improve the aerodynamics of vertical axis wind turbine. Phys Fluids 2025;37:035125. \url{https://doi.org/10.1063/5.0254998}.
\item
  \protect\phantomsection\label{_Ref25263}{}Gupta A, Abderrahmane HA, Janajreh I. Flow analysis and sensitivity study of vertical-axis wind turbine under variable pitching. Appl Energy 2024;358:122648. \url{https://doi.org/10.1016/j.apenergy.2024.122648}.
\item
  \protect\phantomsection\label{_Ref31686}{}Li C, Xiao Y, Xu Y, Peng Y, Hu G, Zhu S. Optimization of blade pitch in H-rotor vertical axis wind turbines through computational fluid dynamics simulations. Appl Energy 2018;212:1107-25. \url{https://doi.org/10.1016/j.apenergy.2017.12.035}.
\item
  \protect\phantomsection\label{_Ref15307}{}Xu Y, Peng Y, Zhan S. Optimal blade pitch function and control device for high-solidity straight-bladed vertical axis wind turbines. Appl Energy 2019;242:1613-25. \url{https://doi.org/10.1016/j.apenergy.2019.03.151}.
\item
  \protect\phantomsection\label{_Ref437}{}Abdalrahman G, Daoud MA, Melek WW, Lien FS, Yee E. Design and implementation of an intelligent blade pitch control system and stability analysis for a small Darrieus vertical-axis wind turbine. Energies 2022;15(1):235. \url{https://doi.org/10.3390/en15010235}.
\item
  \protect\phantomsection\label{_Ref29976}{}Le Fouest S, Mulleners K. Optimal blade pitch control for enhanced vertical-axis wind turbine performance. Nat Commun 2024;15:2770. \url{https://doi.org/10.1038/s41467-024-46988-0}.
\item
  \protect\phantomsection\label{_Ref15320}{}Hao W, Abdi A, Zhang L, Li C, Wu F, Mao Q. Performance and mechanism of adaptive pitch control in a floating vertical axis wind turbine with a surge motion. Energy 2024;308:132896. \url{https://doi.org/10.1016/j.energy.2024.132896}.
\item
  \protect\phantomsection\label{_Ref15297}{}Huijs F, Vlasveld E, Gormand M, et al. Integrated design of a semi-submersible floating vertical axis wind turbine with active blade pitch control. J Phys Conf Ser 2018;1104:012022. \url{https://doi.org/10.1088/1742-6596/1104/1/012022}.
\item
  \protect\phantomsection\label{_Ref30110}{}He F, Lien FS, Melek W. Global variable-speed variable-pitch coordinated control for VAWTs. Renew Energy 2026;269:125847. \url{https://doi.org/10.1016/j.renene.2026.125847}.
\item
  \protect\phantomsection\label{_Ref28118}{}Muljadi E, Butterfield CP. Pitch-controlled variable-speed wind turbine generation. Golden, CO: National Renewable Energy Laboratory; 1999. Available at: \url{https://www.nrel.gov/docs/fy00osti/27143.pdf} {[}accessed 26 May 2026{]}.
\item
  \protect\phantomsection\label{_Ref28147}{}Castillo OC, Andrade VR, Rivas JJR, González RO. Comparison of power coefficients in wind turbines considering the tip speed ratio and blade pitch angle. Energies 2023;16:2774. \url{https://doi.org/10.3390/en16062774}.
\item
  \protect\phantomsection\label{_Ref28128}{}NREL. ROSCO. Version 2.0.0 {[}software{]}. GitHub; 2020. Available at: \url{https://github.com/NREL/ROSCO} {[}accessed 26 May 2026{]}.
\item
  \protect\phantomsection\label{_Ref28160}{}Fu W, Guo F, Schlipf D, Peña A. Feedforward pitch control for a 15 MW wind turbine using a spinner-mounted single-beam lidar. Wind Energy Sci 2023;8:1893-907. \url{https://doi.org/10.5194/wes-8-1893-2023}.
\item
  \protect\phantomsection\label{_Ref28163}{}Guo F, Schlipf D. Assessing lidar-assisted feedforward and multivariable feedback controls for floating wind turbines. Wind Energy Sci 2023;8:1299-322. \url{https://doi.org/10.5194/wes-8-1299-2023}.
\item
  \protect\phantomsection\label{_Ref28173}{}Li T, Yang J, Ioannou A. Wind forecasting-based model predictive control of generator, pitch, and yaw for output stabilisation: a 15-megawatt offshore wind turbine case study. Energy Convers Manag 2024;302:118155. \url{https://doi.org/10.1016/j.enconman.2024.118155}.
\item
  \protect\phantomsection\label{_Ref3956}{}Lu P, et al. Advances in model predictive control for large-scale wind power integration in power systems. Adv Appl Energy 2024;13:100158. \url{https://doi.org/10.1016/j.adapen.2024.100158}.
\item
  \protect\phantomsection\label{_Ref28183}{}Rezaeiha A, Montazeri H, Blocken B. Characterization of aerodynamic performance of vertical axis wind turbines: impact of operational parameters. Energy Convers Manag 2018;169:45-77. \url{https://doi.org/10.1016/j.enconman.2018.05.042}.
\item
  Karthik Vel E, Nadaraja Pillai S. Vibration control of the straight bladed vertical axis wind turbine structure using the leading-edge protuberanced blades. Eng Struct 2024;319:118806. \url{https://doi.org/10.1016/j.engstruct.2024.118806}.
\item
  \protect\phantomsection\label{_Ref28193}{}Kouaissah O, Franchina N, Siddiqui M, et al. A computational study on the performance and wake development of a tilted H-shaped VAWT rotor. Renew Energy 2024;222:119932. \url{https://doi.org/10.1016/j.renene.2023.119932}.
\item
  \protect\phantomsection\label{_Ref8558}{}Lao Y, Rotea MA, Koeln JP, Sakib MS, Griffith DT. Economic nonlinear model predictive control of offshore vertical-axis wind turbines. In: 2022 American Control Conference, Atlanta, GA, USA; 2022. p. 3518--25. \url{https://doi.org/10.23919/ACC53348.2022.9867846.}
\item
  \protect\phantomsection\label{_Ref8565}{}Kheshti M, Mohammadi H, Azadi Yazdi E. Dynamic modeling and control of blade and tower of a vertical axis wind turbine as an urban power generator unit. J Braz Soc Mech Sci Eng 2025;47:342. \url{https://doi.org/10.1007/s40430-025-05639-1}.
\item
  \protect\phantomsection\label{_Ref8539}{}Kumar V, Savenije FJ, van Wingerden JW. Repetitive pitch control for vertical axis wind turbine. J Phys Conf Ser 2018;1037:032030. \url{https://doi.org/10.1088/1742-6596/1037/3/032030}.
\item
  \protect\phantomsection\label{_Ref4362}{}He F, Lüdtke DO, Zhang B, Lien FS, Melek W. Control co-design of floating vertical-axis wind turbines. Appl Energy 2026 (in press).
\end{enumerate}

\end{document}